\documentclass[a4paper,11pt]{article}
\usepackage{jheppub}
\usepackage{xspace}
\usepackage{orcidlink}
\usepackage{xcolor}
\usepackage{float}
\usepackage{array}
\usepackage{booktabs}
\usepackage{cleveref}
\newenvironment{newtext}{}{}
\newcommand{\newinline}[1]{#1}

\newcommand{\kkmc}{KK\protect\scalebox{0.8}{MC}\xspace}

\newcommand{\ACRAIC}{A\protect\scalebox{0.8}{CRAIC}\xspace}

\newcommand{\Collier}{C\protect\scalebox{0.8}{OLLIER}\xspace}

\newcommand{\LoopTools}{L\protect\scalebox{0.8}{OOP}T\protect\scalebox{0.8}{OOLS}\xspace}

\newcommand{\Sherpa}{S\protect\scalebox{0.8}{HERPA}\xspace}
\newcommand{\Comix}{C\protect\scalebox{0.8}{OMIX}\xspace}

\newcommand{\Hadrons}{H\protect\scalebox{0.8}{ADRONS}\xspace}
\newcommand{\Photons}{P\protect\scalebox{0.8}{HOTONS}\xspace}

\newcommand{\Rivet}{R\protect\scalebox{0.8}{IVET}\xspace}

\newcommand{\FeynArts}{F\protect\scalebox{0.8}{EYN}A\protect\scalebox{0.8}{RTS}\xspace}
\newcommand{\FeynCalc}{F\protect\scalebox{0.8}{EYN}C\protect\scalebox{0.8}{ALC}\xspace}
\newcommand{\Mathematica}{M\protect\scalebox{0.8}{ATHEMATICA}\xspace}

\newcommand{\McMule}{M\protect\scalebox{0.8}{c}M\protect\scalebox{0.8}{ule}\xspace}
\newcommand{\Mesmer}{M\protect\scalebox{0.8}{ESMER}\xspace}
\newcommand{\BabaYaga}{B\protect\scalebox{0.8}{aba}Y\protect\scalebox{0.8}{aga}@NLO\xspace}
\newcommand{\Phokhara}{P\protect\scalebox{0.8}{HOKHARA}\xspace}
\newcommand{\MCGPJ}{MC\protect\scalebox{0.8}{GPJ}\xspace}
\newcommand{\AfkQed}{A\protect\scalebox{0.8}{fk}Q\protect\scalebox{0.8}{ed}\xspace}
\newcommand{\PHOKHARA}{P\protect\scalebox{0.8}{HOKHARA}\xspace}

\newcommand{\sla}[1]{\ensuremath{{#1\kern-0.45em/}}}

\newcommand{\CMDthree}{CMD-3\xspace}

\newcommand{\GVMD}{GVMD\xspace}

\newcommand{\FxsQED}{F$\times$sQED\xspace}
\newcommand{\sQED}{sQED\xspace}

\usepackage[compat=1.1.0]{tikz-feynman}
\usepackage{placeins}
\tikzset{
  wzw/.style={dot, minimum size=4pt},
  seagull/.style={crossed dot, minimum size=6pt},
  vmeson/.style={very thick},
  ffvertex/.style={circle, draw, fill=gray!45, minimum size=6pt, inner sep=0pt},
}
\newcommand{\eeToGammaStar}[1][b]{
  \vertex (i1) at (-3.0, 1.1) {\(e^-\)};
  \vertex (i2) at (-3.0,-1.1) {\(e^+\)};
  \vertex (a) at (-1.8, 0);
  \diagram* {
    (i1) -- [fermion] (a) -- [fermion] (i2),
    (a) -- [photon, edge label=\(\gamma^*\)] (#1),
  };
}

\usepackage{jheppub}

\preprint{IPPP/26/94, MCNET-26-40}

\begin{document}

\title{Low Energies, High Precision: Exclusive Hadron Production in \protect\Sherpa}
\abstract{
\newinline{
We extend \Sherpa to the exclusive production of light mesons in electron-positron annihilation in the low-energy regime.
The simulation is based on hadronic currents and form factors that are fitted to available data and combined with QED radiation resummed at the amplitude level with \ACRAIC, matched to exact first-order corrections and, for initial-state radiation, to second-order ones.
In particular, we include the complete one-loop correction for the three-pion final state, where the effect of form factors inside the loop integrals  guarantees their ultraviolet-\-finiteness, and we detail its effect on the hadronic contribution to the anomalous
magnetic moment of the muon.}
}

\author[a]{Charles~Earnshaw\orcidlink{0009-0004-7653-3943},}
\emailAdd{charlie.earnshaw@durham.ac.uk}
\author[a]{Frank~Krauss\orcidlink{0000-0001-5043-3099},}
\emailAdd{frank.krauss@durham.ac.uk}
\author[b]{Alan~Price\orcidlink{0000-0002-0372-1060}}
\emailAdd{alan.price@uj.edu.pl}
\affiliation[a]{
    Institute for Particle Physics Phenomenology and Department of Physics, Durham University,\\
    Durham DH1~3LE, UK
}
\affiliation[b]{
    Jagiellonian University, ul.\ prof.\ Stanis\l{}awa \L{}ojasiewicza 11,\\
    30-348 Krak\'{o}w, Poland
}

\maketitle
\flushbottom

\section{Introduction}

The production of hadrons in electron--positron annihilation at low centre-of-mass energies provides an important laboratory for the study of strong interactions in the non-perturbative regime of QCD~\cite{Actis2010,Bruch:2004py,Hoferichter:2019gzf}.
Besides providing information on the properties of light hadrons and their interactions, measurements of exclusive hadronic cross sections constitute an essential input to precision tests of the Standard Model, most notably through the hadronic vacuum polarisation contribution to the anomalous magnetic moment of the muon and the running of the electromagnetic coupling~\cite{Aoyama2020,\newinline{Aliberti:2025beg,}Keshavarzi:2018mgv,Davier2020,Keshavarzi2020}.
\newinline{The data-driven evaluation of the hadronic vacuum polarisation is in tension with its determinations in lattice QCD~\cite{RBC:2018dos,Giusti:2019xct,Borsanyi:2020mff,Lehner:2020crt,Wang:2022lkq,Aubin:2022hgm,Ce:2022kxy,ExtendedTwistedMass:2022jpw,RBC:2023pvn,Kuberski:2024bcj,Boccaletti:2024guq,Spiegel:2024dec,RBC:2024fic,Djukanovic:2024cmq,ExtendedTwistedMass:2024nyi,MILC:2024ryz,FermilabLatticeHPQCD:2024ppc,ExtendedTwistedMass:2026nbv} and with the recent measurement of CMD-3~\cite{CMD-3:2023alj}, which led to the adoption of the lattice average in Ref.~\cite{Aliberti:2025beg}. \newinline{BaBar has since presented new measurements~\cite{BaBar:2026pic,BaBar:2026jzp}.}
Resolving this tension requires the radiative corrections to the measured cross sections, including isospin-breaking effects such as final-state radiation, at the per-mille level.}
The precision of these measurements, obtained both in direct energy scans and through the radiative-return method\newinline{, first studied by Baier and Khoze~\cite{Baier:1965skb,Baier:1965jz} and proposed for measurements of the hadronic cross section in Refs.~\cite{Arbuzov:1998te,Binner:1999bt},} at higher-energy colliders~\cite{BESIII:2024okl,Achasov:2020van,Kozyrev:2016raz,Kozyrev:2017agm,BaBar:2021wch,Ablikim:2019sjw,Belle-II:2024msd,Lees:2012cr,TheBaBar:2017vzo\newinline{,CMD-3:2023alj,BaBar:2026pic,BaBar:2026jzp}}, places increasingly stringent requirements on the theoretical description of the underlying processes and their radiative corrections~\cite{Actis2010,\newinline{Aliberti:2024fpq,}Campanario:2019mjh,Hoferichter:2023bjm}.

In hadron production at high energies the combination of perturbative matrix elements, parton showers and phenomenological models of hadronisation provides the basis for the simulation of exclusive final states~\cite{Buckley:2011ms,Campbell:2022qmc}, see also~\cite{Sherpa22,Sherpa:2024mfk} for a realisation within \Sherpa.
In contrast, the description of hadron production at energies of a few GeV and below relies directly on hadronic degrees of freedom.
In this regime, the production amplitudes are conveniently expressed in terms of hadronic currents and electromagnetic form factors, which encode the non-perturbative dynamics and, in particular, the rich resonance structure of the cross sections~\cite{Gounaris:1968mw,Bruch:2004py,Czyz:2005as,Czyz:2000wh,Czyz:2008kw,Czyz:2017veo}.
The parameters of these models can be constrained by the wealth of experimental data accumulated over the past decades~\cite{Akhmetshin:2000ca,SND:2026svo,Achasov:2016bfr}.

An additional complication arises from the emission of photons from both the incoming leptons and the outgoing charged hadrons.
The smallness of the electron mass gives rise to large logarithmic enhancements of the initial-state radiative corrections, while the rapid variation of the hadronic cross sections in the vicinity of resonances renders their interplay with photon radiation particularly important~\cite{Kuraev:1985hb,Czyz:2010hj}.
Furthermore, the composite nature of the hadrons introduces a model dependence into the description of final-state radiation and initial--final interference~\cite{Budassi:2024whw,Hoferichter:2023bjm\newinline{,Colangelo:2022lzg,Ignatov:2022iou,Fang:2026naz}}.
A reliable simulation of these processes therefore requires both an accurate modelling of the hadronic currents and a systematic treatment of QED radiation, including its resummation to all orders~\cite{Yennie:1961ad,Krauss:2022ajk}.

Traditionally, the simulation of low-energy hadron production has largely been the domain of dedicated Monte Carlo event generators, such as \Phokhara~\cite{Rodrigo:2001kf,Campanario:2019mjh}\newinline{, \AfkQed~\cite{Czyz:2000wh,BaBar:2012bdw}, \MCGPJ~\cite{Arbuzov:2005pt}, \BabaYaga~\cite{Balossini:2006wc,Budassi:2024whw}, \kkmc~\cite{Jadach:1999vf,Jadach:2022mbe} and \McMule~\cite{Banerjee:2020rww}, compared in detail in~\cite{Aliberti:2024fpq}}.
In this work, we pursue a complementary approach within the framework of the general-purpose event generator \Sherpa~\cite{Sherpa:2024mfk}.
By exploiting its existing infrastructure for automated matrix-element generation and the simulation of QED radiation, we aim to provide a common and systematically improvable description of a range of exclusive hadronic final states.

Building on our previous study of charged pion-pair production~\cite{Delorme:2026qbm}, we extend this framework here to a number of further hadronic final states, concentrating on the production of light mesons.
We revisit the parametrisations of the corresponding hadronic currents and form factors and constrain their parameters using available experimental measurements.
QED radiation is incorporated through amplitude-level Yennie--Frautschi--Suura resummation~\cite{Yennie:1961ad} as implemented in \ACRAIC~\cite{Price:2026qop}, supplemented with fixed-order corrections.
The process independence of the initial-state corrections for annihilation through a single virtual photon, together with the automated generation of real-emission amplitudes in \Comix~\cite{Gleisberg:2008fv}, allows much of the computational infrastructure to be shared between different hadronic final states.
For final-state and initial--final interference corrections, we employ scalar QED supplemented, where appropriate, by models of the electromagnetic structure of the hadrons~\cite{Budassi:2024whw,Delorme:2026qbm}.

Particular attention is devoted to the three-pion final state, for which we construct the radiative corrections on the basis of the gauged Wess--Zumino--Witten Lagrangian~\cite{Wess:1971yu,Witten:1983tw}\newinline{, extending earlier studies of radiative corrections in this channel~\cite{Ametller:2001yk,Ahmedov:2002tg,Bakmaev:2005sg,Hoferichter:2019gzf,Hoferichter:2023bjm}}.
We further establish an automated procedure for the calculation and implementation of the process-dependent virtual corrections based on publicly available libraries~\cite{Hahn:2000kx,Mertig:1990an,Shtabovenko:2023idz,Denner:1991kt,Passarino:1978jh}.
We validate our implementation through comparisons with \PHOKHARA~\cite{Rodrigo:2001kf,Czyz:2002np,Campanario:2019mjh} and with the radiative correction factors employed in experimental analyses~\cite{SND:2026svo,Akhmetshin:2000ca,Kozyrev:2016raz,Kozyrev:2017agm}.
We also investigate the impact of higher-order corrections and their resummation to all orders.

The outline of this paper is as follows.
In \cref{sec:ff} we introduce the hadronic currents and form factors used in the simulation.
\Cref{sec:qed} describes the calculation and implementation of the QED corrections, their validation and the perturbative accuracy achieved for the different final states.
\newinline{\Cref{sec:results} presents the final-state correction to three-pion production and its contribution to the anomalous magnetic moment of the muon, four-pion production by radiative return and two processes beyond $e^+e^-$ annihilation, and \cref{sec:summary} summarises.}
The appendices provide details of the calculation of the one-loop corrections to three-pion production and of the fits of the hadronic currents to experimental data.

\section{Hadronic form factors}
\label{sec:ff}

In annihilation through a single photon of momentum $q=p_1+p_2$, $q^2=s$, the hadronic final state $X$ enters only through the matrix element of the electromagnetic current, $J^\mu=\langle X|\,j^\mu_\mathrm{em}(0)\,|0\rangle$.
Lorentz invariance, current conservation, $q_\mu J^\mu=0$, and the quantum numbers of $X$ reduce it to a few Lorentz structures multiplied by scalar form factors, which depend on $s$ and, for three or more hadrons, on their various invariant masses.
For the final states considered here
\begin{equation}\label{eq:ff-currents}
	\begin{aligned}
		J^\mu_{P\bar P} & = (p_P-p_{\bar P})^\mu\,F_P(s)\,,                                                                            \\
		J^\mu_{P\gamma} & = e\,\epsilon^{\mu\nu\rho\sigma}q_\nu k_\rho\,\varepsilon^*_\sigma(k)\,F_{P\gamma^*\gamma}(s,0)\,,           \\
		J^\mu_{3\pi}    & = \epsilon^{\mu\nu\rho\sigma}p_{+\nu}\,p_{-\rho}\,p_{0\sigma}\,\mathcal{F}_{3\pi}(s;s_{+-},s_{+0},s_{-0})\,,      \\
		J^\mu_{\eta\pi\pi} & = \epsilon^{\mu\nu\rho\sigma}p_{+\nu}\,p_{-\rho}\,p_{\eta\sigma}\,A(s,s_{+-})\,,
	\end{aligned}
\end{equation}
and the four-pion currents sum such products of form factors and Lorentz structures over their intermediate states, \cref{sec:ff-4pi}.
Low-energy theorems give the normalisation at $s=0$: the charge for pseudoscalar pairs, $F_{\pi^+}(0)=F_{K^+}(0)=1$ and $F_{K^0}(0)=0$, and the chiral anomaly~\cite{Wess:1971yu,Witten:1983tw} for three pions and $\eta\pi^+\pi^-$, which the fitted three-pion current
meets only approximately, \cref{sec:ff-3pi}.
For \newinline{$\pi^0\gamma$,} $\eta\gamma$ and $\eta'\gamma$ the measured two-photon widths fix it.
For a pair of pseudoscalars of velocity $\beta$ the Born cross section is $\sigma=\pi\alpha^2\beta^3|F_P(s)|^2/(3s)$.

Over most of the energy range the form factors cannot be computed from first principles.
Models for their description typically rest on vector-meson dominance, in which the photon couples to hadrons through the neutral vector mesons~\cite{Gell-Mann:1961jim,Sakurai:1960ju}, made consistent with chiral symmetry at low energies in resonance chiral theory~\cite{Ecker:1988te}.
Below about $1$~GeV the isovector channel is dominated by the $\rho(770)$ and the isoscalar one by the narrow $\omega(782)$ and
$\phi(1020)$\newinline{, and above it} by their broad excitations, whose masses, widths and couplings are poorly known and in practice serve as a flexible parametrisation of the data.
Sums of such resonances are the hadronic models of the dedicated Monte Carlo generators for these processes~\cite{Actis2010,Bruch:2004py,Czyz:2005as,Czyz:2008kw,Czyz:2017veo}.

Recent measurements have sharpened both the data and the demands on these models.
The muon anomalous magnetic moment is now measured to $127$~ppb~\cite{Muong-2:2025xyk}, while the data-driven evaluation of its leading hadronic contribution is limited by tensions between measured cross sections: the \CMDthree measurement of $e^+e^-\to\pi^+\pi^-$~\cite{CMD-3:2023alj} lies several per cent above the earlier ones in the $\rho$ region, and the Standard Model prediction of Ref.~\cite{Aliberti:2025beg} takes this contribution from lattice QCD instead.
For three pions, Belle~II~\cite{Belle-II:2024msd} finds a contribution $2.5$ standard deviations above the previous determination, and the BESIII energy scan~\cite{BESIII:2024okl} separates the cross section above $2$~GeV into its $\rho(770)\pi$ and $\rho(1450)\pi$ parts.
The charge asymmetry in $e^+e^-\to\pi^+\pi^-$ measured by \CMDthree~\cite{CMD-3:2023alj} has also shown that the radiative corrections depend on the hadronic structure.
It disagrees with the factorised scalar-QED prediction and agrees with those in which the form factor enters the loops, in the \newinline{generalised vector-meson-dominance} (\GVMD)~\cite{Ignatov:2022iou} and dispersive~\cite{Colangelo:2022lzg} approaches.
The treatment and effects of these corrections in current generators are compared in Ref.~\cite{Aliberti:2024fpq}.
Dispersion theory now describes the two- and three-pion form factors at low energies with high precision~\cite{Colangelo:2018mtw,Hoferichter:2019gzf,Hoferichter:2023bjm}.
We use resonance sums throughout, since they extend to the highest energies of the data and, written as sums of poles,
enter the loops of \cref{sec:qed-fsr-ifi} directly in the \GVMD form.

The form factors of this section share one structure.
In the photon virtuality, and for three pions and $\eta\pi^+\pi^-$ also in the two-pion masses, they are sums over vector-meson propagators,
\begin{equation}\label{eq:ff-vmd}
	F(s)=\sum_V c_V\,\mathrm{BW}_V(s)\,,
\end{equation}
with couplings $c_V$ normalised by the low-energy theorems where these are imposed, and with isospin and SU(3) fixing the relative weights of the $\rho$, $\omega$ and $\phi$ families where the data do not.
\newinline{Most form factors give the narrow isoscalars constant widths,}
\begin{equation}\label{eq:ff-bw}
	\mathrm{BW}_V(s)=\frac{M_V^2}{M_V^2-s-iM_V\Gamma_V}\,,
\end{equation}
\newinline{and the broad states energy-dependent widths, in several form factors in the Gounaris--Sakurai
form~\cite{Gounaris:1968mw}, which keeps the propagator analytic and normalised at $s=0$. Each subsection gives the
line shapes of its form factor, and the transition form factors use the widths of \cref{eq:ff-tff-bw} for all
states.}
Where loop photons carry the form factor, in the \GVMD form of \cref{sec:qed-fsr-ifi},
it must be a sum of poles,
\cref{eq:qed-poles}, and the three-pion current therefore keeps constant widths in the photon virtuality.
\newinline{In the \GVMD loops of $\pi^+\pi^-$ and $K^+K^-$ the constant-width states enter as they stand, with their
complex couplings. Each state with an energy-dependent width, the Gounaris--Sakurai $\rho$ states of the pion form
factor and the $P$-wave $\rho$ and $\phi$ states of the kaon form factors, is replaced by a complex-mass pole of the
form of \cref{eq:qed-poles}, fitted to its line shape for space-like and time-like virtualities up to $4$~GeV$^2$.}
The measurements that fix the form factor parameters are cross sections, from which the experiments have removed
the initial-state radiation and, depending on the measurement, the vacuum polarisation or the final-state
radiation.
The results are then compared with Born-level cross sections.
We parametrise the bare form factors and compare them with each measurement in its own convention, so that the
vacuum polarisation and the QED corrections of \cref{sec:qed} enter only once, in the simulation.
For $\pi^+\pi^-$ we use a published parametrisation. The kaon form factors, the
three-pion, four-pion and $\eta\pi^+\pi^-$ currents and the transition form factors
are fitted to data in \cref{app:fits}.
In \Sherpa the form factors are vertex functions of a low-energy model in
which the photon couples to the hadrons,
evaluated at the virtuality of the photon at each vertex.
\Comix builds from them the amplitudes with any number of additional photons,
so the same hadronic model enters
the Born and the real emission.
The following subsections give the form factor of each final state.

\subsection{Pseudoscalar pairs}
\label{sec:ff-pairs}

\subsubsection*{Pions}
\label{sec:ff-pion}

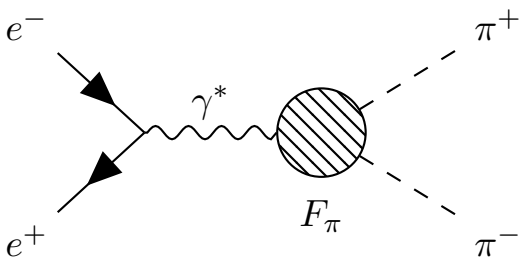
\begin{figure}[H]
	\centering
	\begin{tikzpicture}[scale=0.65, transform shape]
		\begin{feynman}
			\vertex [blob, minimum size=0.9cm] (b) at (0,0) {};
			\vertex (bl) at (0,-0.85) {\(F_\pi\)};
			\eeToGammaStar
			\vertex (f1) at (1.8, 1.1) {\(\pi^+\)};
			\vertex (f2) at (1.8,-1.1) {\(\pi^-\)};
			\diagram* { (b) -- [scalar] (f1), (b) -- [scalar] (f2) };
		\end{feynman}
	\end{tikzpicture}
	\caption{$e^+e^-\to\pi^+\pi^-$ with the pion form factor.}
	\label{fig:ff-pion}
\end{figure}

The pion form factor\newinline{ of \cref{fig:ff-pion}} is the parametrisation agreed by the RadioMonteCarLow~2 Working Group for the
comparison of Monte Carlo generators~\cite{Aliberti:2024fpq}, which we also used for
$e^+e^-\to\pi^+\pi^-(\gamma)$ in Ref.~\cite{Delorme:2026qbm}.
Here and in the following, $\rho$, $\omega$ and $\phi$ denote $\rho(770)$, $\omega(782)$ and $\phi(1020)$, and primes their excitations in order of mass. Their masses and widths, those of the ground states included, are parameters of each form factor. The pion
form factor is a sum of the $\rho$ and three excitations, with $\rho$--$\omega$ and $\rho$--$\phi$
mixing on the $\rho$,
\begin{align}\label{eq:ff-pion}
	F_\pi(s)=\frac{1}{1+c_{\rho'}+c_{\rho''}+c_{\rho'''}}\bigg\{ & \mathrm{BW}^\mathrm{GS}_\rho(s)\Big[1+c_\omega\,\frac{s}{M_\omega^2}\,\mathrm{BW}_\omega(s)
	+c_\phi\,\frac{s}{M_\phi^2}\,\mathrm{BW}_\phi(s)\Big]\nonumber                                                                                             \\
	                                                             & +\sum_{V=\rho',\rho'',\rho'''}c_V\,\mathrm{BW}^\mathrm{GS}_V(s)\bigg\}\,,
\end{align}
so that $F_\pi(0)=1$ by construction. The narrow $\omega$ and $\phi$ have the constant-width
propagators of \cref{eq:ff-bw}, and the $\rho$ states the Gounaris--Sakurai
form~\cite{Gounaris:1968mw},
\begin{align}\label{eq:ff-gs}
	\mathrm{BW}^\mathrm{GS}_V(s) & =\frac{M_V^2+d(M_V)\,M_V\Gamma_V}{M_V^2-s+f(s,M_V,\Gamma_V)-i\,M_V\Gamma_V(s)}\,,\nonumber \\
	\Gamma_V(s)                  & =\Gamma_V\,\frac{M_V}{\sqrt{s}}\left[\frac{p_\pi(s)}{p_\pi(M_V^2)}\right]^3\,,
\end{align}
with $p_\pi(s)=\frac12\sqrt{s-4m_\pi^2}$, $m_\pi$ the charged-pion mass, and the functions $d$ and
$f$ of Ref.~\cite{Gounaris:1968mw}, given explicitly in Ref.~\cite{Aliberti:2024fpq}. They keep the
propagator analytic below threshold and normalise it to $\mathrm{BW}^\mathrm{GS}_V(0)=1$.
\Cref{tab:ff-pion} lists the parameters. They are not a fit to the data but were inspired by the
BaBar, BESIII, CMD-2, DM2, KLOE and SND measurements, with the \CMDthree data used only for the
$\phi\to\pi^+\pi^-$ parameters, and chosen to satisfy the dispersive sum rule for $F_\pi(0)$ and
$\mathrm{Im}\,F_\pi(s)=0$ below the two-pion threshold to per-mille
accuracy~\cite{Aliberti:2024fpq}. Keeping them unchanged allows the radiative corrections of
\cref{sec:qed} to be compared directly with those of the other generators that use the same
form factor.

\begin{table}[t]
	\centering
	\renewcommand{\arraystretch}{1.25}
	\begin{tabular}{l r r r r r r}
		\hline
		                 & $\rho$               & $\rho'$               & $\rho''$              & $\rho'''$             & $\omega$             & $\phi$                \\[-3pt]
		                 & {\footnotesize(770)} & {\footnotesize(1450)} & {\footnotesize(1700)} & {\footnotesize(2150)} & {\footnotesize(782)} & {\footnotesize(1020)} \\
		\hline
		$M_V$ [MeV]      & $774.56$             & $1485.9$              & $1866.8$              & $2264.5$              & $782.48$             & $1019.47$             \\
		$\Gamma_V$ [MeV] & $148.32$             & $373.60$              & $303.34$              & $113.27$              & $8.55$               & $4.25$                \\
		$|c_V|$          & --                   & $0.14104$             & $0.0614$              & $0.0047$              & $0.00158$            & $0.00045$             \\
		$\arg c_V$ [rad] & --                   & $3.7797$              & $1.429$               & $0.921$               & $0.075$              & $2.888$               \\
		\hline
	\end{tabular}
	\caption{Parameters of the pion form factor of \cref{eq:ff-pion}, from Ref.~\cite{Aliberti:2024fpq}.}
	\label{tab:ff-pion}
\end{table}

\subsubsection*{Kaons}
\label{sec:ff-kaon}

\begin{figure}[H]
	\centering
	\begin{tikzpicture}[scale=0.65, transform shape]
		\begin{feynman}
			\vertex [blob, minimum size=0.9cm] (b) at (0,0) {};
			\vertex (bl) at (0,-0.85) {\(F_K\)};
			\eeToGammaStar
			\vertex (f1) at (1.8, 1.1) {\(K\)};
			\vertex (f2) at (1.8,-1.1) {\(\bar K\)};
			\diagram* { (b) -- [scalar] (f1), (b) -- [scalar] (f2) };
		\end{feynman}
	\end{tikzpicture}
	\caption{$e^+e^-\to K^+K^-$ and $K_SK_L$ with the kaon form factors.}
	\label{fig:ff-kaon}
\end{figure}
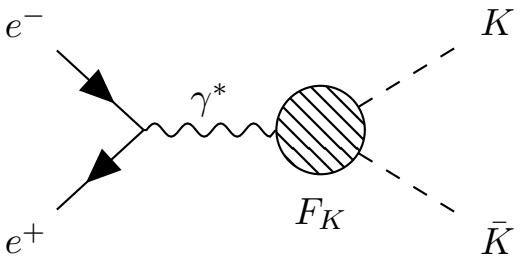

The kaon form factors\newinline{ of \cref{fig:ff-kaon}} have the form of Ref.~\cite{Bruch:2004py}, in which isospin and the valence-quark
content of the vector mesons fix the relative weights of the $\rho$, $\omega$ and $\phi$ families,
\begin{equation}\label{eq:ff-kaon}
	\begin{aligned}
		F_{K^+}(s) & =\frac12\,S_\rho(s)+\frac16\,S_\omega(s)+\frac13\,S_\phi(s)\,,                                                      \\
		F_{K^0}(s) & =-\frac12\,S_\rho(s)+\frac16\,S_\omega(s)+\frac13\,S_\phi(s)+\frac13\,(\eta_\phi-1)\,a_\phi\,\mathrm{BW}_\phi(s)\,,
	\end{aligned}
\end{equation}
where $S_\rho=\sum_Va_V\,\mathrm{BW}_V$ runs over the $\rho$ states,
and $S_\omega$ and $S_\phi$ are the same sums over the $\omega$ and $\phi$ states.
The factor $\eta_\phi$ is the ratio of the couplings of the $\phi$ to neutral
and to charged kaons. If the couplings of each family add up
to one, $F_{K^+}(0)=1$ and, for $\eta_\phi=1$, $F_{K^0}(0)=0$. Ref.~\cite{Bruch:2004py} preserves
the latter by applying $\eta_\phi$ only within $M_\phi\pm\Gamma_\phi$. There the $\omega$ states
have constant widths and the $\rho$ and $\phi$ states the $P$-wave form
$\mathrm{BW}^P_V(s)=M_V^2/[M_V^2-s-iM_V\Gamma_V(s)]$, with the width of \cref{eq:ff-gs}, zero
below threshold and with the kaon momentum in place of the pion one for the $\phi$ states.
\Cref{tab:ff-kaon} lists the parameters of the constrained fit of Ref.~\cite{Bruch:2004py},
which has real couplings, two excited states of the $\rho$ and the $\omega$ and one
of the $\phi$, and sets the $\omega$ couplings equal to the $\rho$ ones, as the quark model suggests.

\begin{table}[t]
	\centering
	\renewcommand{\arraystretch}{1.25}
	\begin{tabular}{l r r r r r r r r}
		\hline
		                 & $\rho$               & $\rho'$               & $\rho''$              & $\omega$             & $\omega'$             & $\omega''$            & $\phi$                & $\phi'$               \\[-3pt]
		                 & {\footnotesize(770)} & {\footnotesize(1450)} & {\footnotesize(1700)} & {\footnotesize(782)} & {\footnotesize(1420)} & {\footnotesize(1650)} & {\footnotesize(1020)} & {\footnotesize(1680)} \\
		\hline
		$M_V$ [MeV]      & $775$                & $1465$                & $1720$                & $783.0$              & $1425$                & $1670$                & $1019.372$            & $1680$                \\
		$\Gamma_V$ [MeV] & $150$                & $400$                 & $250$                 & $8.4$                & $215$                 & $315$                 & $4.36$                & $150$                 \\
		$a_V$            & $1.195$              & $-0.112$              & $-0.083$              & $1.195$              & $-0.112$              & $-0.083$              & $1.018$               & $-0.018$              \\
		\hline
	\end{tabular}
	\caption{Parameters of the kaon form factors of \cref{eq:ff-kaon} in the constrained fit of Ref.~\cite{Bruch:2004py}, with $\eta_\phi=1.011$.
		The mass and width of the $\phi$ are fitted there and those of the other states are inputs\newinline{, and} $a_{\rho''}$, $a_{\omega''}$ and $a_{\phi'}$ follow from the normalisation.}
	\label{tab:ff-kaon}
\end{table}

\begin{figure}[t]
	\centering
	\includegraphics[width=0.46\textwidth]{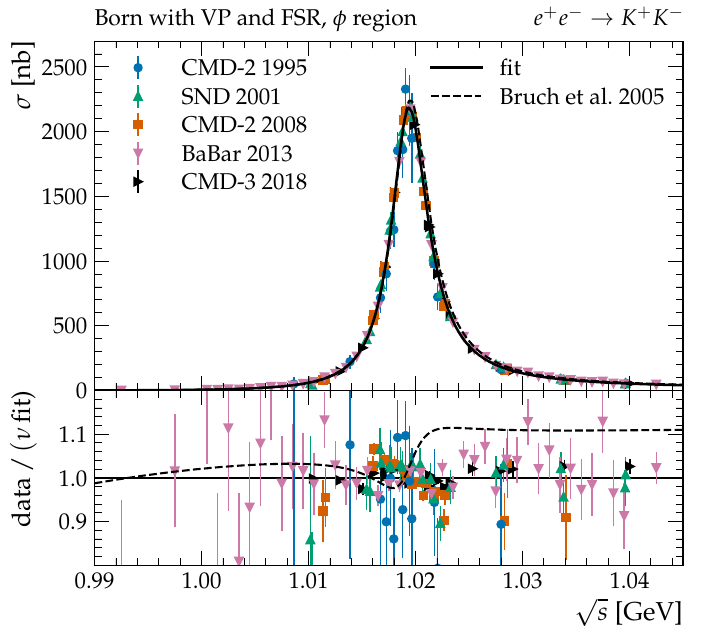}\hfill
	\includegraphics[width=0.46\textwidth]{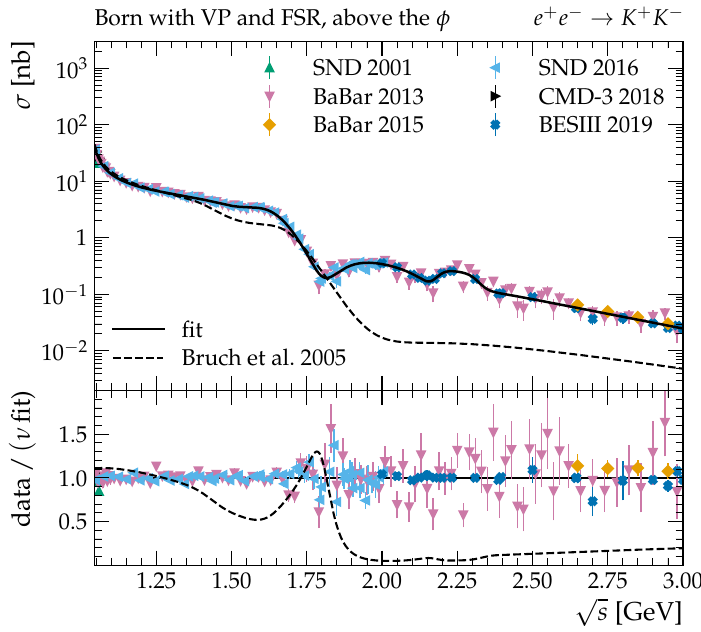}\\[1ex]
	\includegraphics[width=0.46\textwidth]{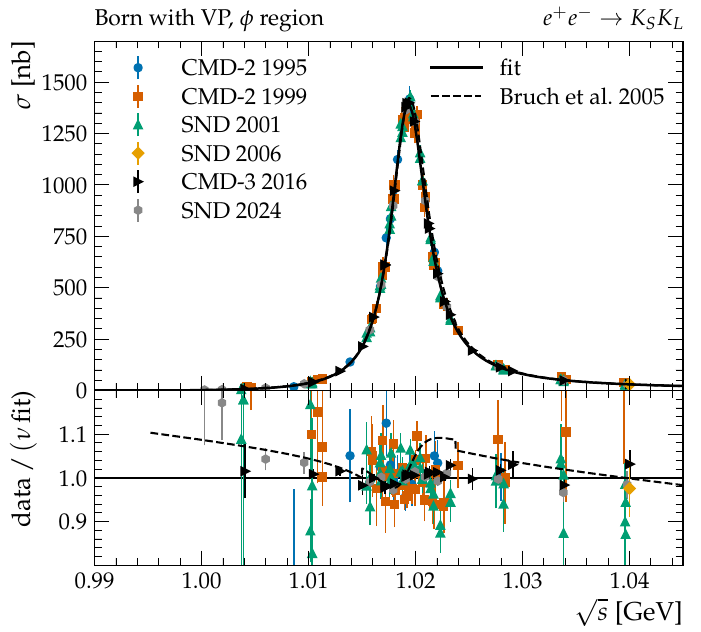}\hfill
	\includegraphics[width=0.46\textwidth]{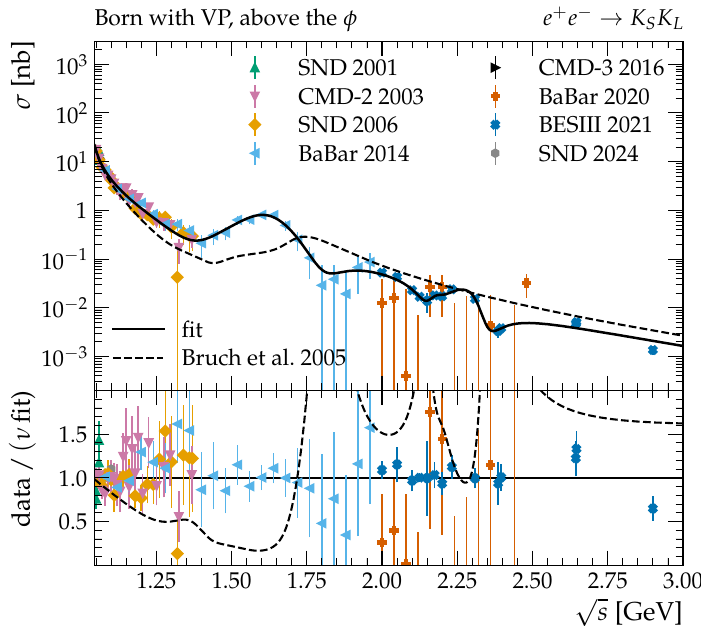}
	\caption{Born cross sections of $e^+e^-\to K^+K^-$ (top) and $K_SK_L$ (bottom) at the $\phi$ (left) and above it (right) with vacuum polarisation and, for $K^+K^-$, the final-state radiation factor, from the fitted form factors (solid) and with the parameters of Ref.~\cite{Bruch:2004py} (dashed), compared with the data divided by their fitted normalisations, those published without vacuum polarisation multiplied by it.
	The lower panels show the data over the model of each set, which includes its normalisation, its conventions, its beam-energy spread and its bin average, and the dashed curve over the fitted one.
	The error bars are statistical.}
	\label{fig:kaon-fit}
\end{figure}

\Sherpa uses instead a joint fit of both form factors to the $K^+K^-$ and $K_SK_L$ measurements between $0.99$ and $3$~GeV, \cref{app:kaon-fit}.
It keeps the line shapes of Ref.~\cite{Bruch:2004py}, applies $\eta_\phi$ at all energies, has complex couplings except for the $\phi$, and adds \newinline{one more} excited state to each family, $\rho'''$, $\omega'''$ and $\phi''$, near $2.2$~GeV.
It imposes $F_{K^+}(0)=1$ and $F_{K^0}(0)=0$ exactly, with the values of the line shapes at $s=0$, which differ from one for the constant-width $\omega$ states.
\Cref{tab:kaon-par} lists the parameters, and \cref{fig:kaon-fit} compares the result with the measurements and with the parameters of \cref{tab:ff-kaon}.

\subsection{Multi-pion currents}
\label{sec:ff-multipion}

\subsubsection*{Three pions}
\label{sec:ff-3pi}

\begin{figure}[H]
	\centering
	\begin{tikzpicture}[scale=0.65, transform shape]
		\begin{feynman}
			\vertex (m1) at (-0.4,0);
			\eeToGammaStar[m1]
			\vertex (v) at (0.9,0);
			\vertex (r) at (2.0,-0.7);
			\vertex (f0) at (2.4, 1.0) {\(\pi^0\)};
			\vertex (fp) at (3.3,-0.1) {\(\pi^+\)};
			\vertex (fm) at (3.3,-1.4) {\(\pi^-\)};
			\diagram* { (v) -- [scalar] (f0), (r) -- [scalar] (fp), (r) -- [scalar] (fm) };
		\end{feynman}
		\draw[vmeson] (m1) -- (v) node[midway, below=3pt] {\(\omega,\phi\)};
		\draw[vmeson] (v) -- (r) node[midway, below left=1pt] {\(\rho\)};
	\end{tikzpicture}
	\caption{$e^+e^-\to\pi^+\pi^-\pi^0$ through the $\rho\pi$ chain.}
	\label{fig:ff-3pi}
\end{figure}
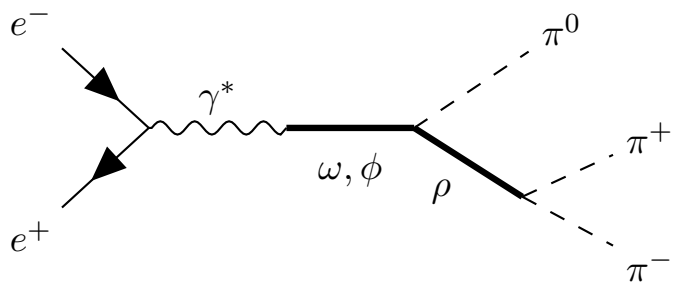

The three-pion form factor\newinline{ of \cref{fig:ff-3pi}} is that of Ref.~\cite{Czyz:2005as}, in which the photon couples to the $\omega$, the $\phi$ and their excitations, and these decay through the $\rho(\to\pi\pi)\pi$ chain.
We extend its isospin-zero part, Eq.~(10) of Ref.~\cite{Czyz:2005as}, by terms that describe the cross section above $1.6$~GeV, and replace its isospin-one part by $\rho$--$\omega$ mixing,
\begin{equation}\label{eq:ff-3pi}
	\begin{aligned}
		\mathcal{F}_{3\pi}&=\sum_{V=\rho,\rho',\rho''}I_V(s)\,\big[\mathcal{B}_V(s_{+-})+\mathcal{B}_V(s_{+0})+\mathcal{B}_V(s_{-0})\big]\,,\\
		I_\rho&=A\,R_{\rho\omega}\,\mathrm{BW}_\omega+B\,\mathrm{BW}_\phi+C\,\mathrm{BW}_{\omega'}+D\,\mathrm{BW}_{\omega''}+X_x\,\mathrm{BW}_x+X_y\,\mathrm{BW}_y\,,\\
		I_{\rho'}&=E\,\mathrm{BW}_\phi+G\,\mathrm{BW}_{\omega''}+X'_x\,\mathrm{BW}_x+X'_y\,\mathrm{BW}_y\,,\\
		I_{\rho''}&=F\,\mathrm{BW}_{\omega''}\,,
	\end{aligned}
\end{equation}
where $s_{ij}=(p_i+p_j)^2$, $\mathcal{B}_V$ is the line shape of the neutral $\rho$ state at $s_{+-}$ and of the charged ones at $s_{+0}$ and $s_{-0}$, and $\omega'$ and $\omega''$ are the $\omega(1420)$ and $\omega(1650)$.
The couplings $A$ to $F$ are real, as in Ref.~\cite{Czyz:2005as}.
The coupling $G$ places the $\omega''$ also on the $\rho'$ term, and the poles $\omega_x$ and $\omega_y$, near $2.07$ and $1.65$~GeV, with complex couplings $X$ on the $\rho$ term and $X'$ on the $\rho'$ term, parametrise the cross section between $1.6$ and $2.3$~GeV. They are not resonance determinations.
The $V=\rho$ and $V=\rho'$ terms of \cref{eq:ff-3pi} are the $\rho(770)\pi$ and $\rho(1450)\pi$ final states, whose cross sections BESIII has separated between $2.0$ and $3.0$~GeV~\cite{BESIII:2024okl}.
We set $E=0$, so that the $\phi$ decays through $\rho(770)\pi$ alone, which dominates its measured Dalitz distribution~\cite{Akhmetshin:1998se}. \Cref{app:3pi-fit} gives the reasons.

The $\omega$ term carries $\rho$--$\omega$ mixing in the narrow-width form of Ref.~\cite{Hoferichter:2023bjm},
\begin{equation}\label{eq:ff-3pi-mixing}
	R_{\rho\omega}(s)=1+\epsilon_\omega\Big(\frac{g_{\omega\gamma}}{g_{\rho\gamma}}\Big)^2\frac{s}{\tilde M_\rho^2-s-i\tilde M_\rho\tilde\Gamma_\rho}\,,
\end{equation}
with $|g_{\omega\gamma}|=16.2$, $|g_{\rho\gamma}|=4.9$, $\tilde M_\rho=775.26$~MeV and $\tilde\Gamma_\rho=149.1$~MeV.
All isoscalar propagators, $\omega_x$ and $\omega_y$ included, have the constant widths of \cref{eq:ff-bw}, and with the constant-width $\rho$ of \cref{eq:ff-3pi-mixing} each $I_V$ is a sum of poles, as the \GVMD loops require.
The $\rho$ has the Gounaris--Sakurai form of \cref{eq:ff-gs}, $\mathcal{B}_\rho=\mathrm{BW}^\mathrm{GS}_\rho$, with $M_\rho=770$~MeV, $\Gamma_\rho=150.7$~MeV and the charged-pion mass for all three pairs.
The $\rho'=\rho(1450)$ and $\rho''=\rho(1700)$ have
\begin{equation}\label{eq:ff-3pi-rhop}
	\mathcal{B}_V(s)=\frac{M_V^2}{M_V^2-s-i\sqrt{s}\,\Gamma_V(s)}\,,
\end{equation}
with $M_{\rho'}=1465$~MeV and $M_{\rho''}=1700$~MeV.
Their widths $\Gamma_V(s)$ sum the partial widths into $\pi\pi$, $K\bar K$, $\omega\pi$, $a_1(1260)\pi$, $h_1(1170)\pi$ and $\pi(1300)\pi$, each computed over its phase space, for the four-pion channels with the propagator of their intermediate resonance, and normalised at $s=M_V^2$ to its branching fraction times a nominal width, separately for the neutral and the charged state.
For the $\rho'$ these channels exhaust the nominal $310$~MeV, while for the $\rho''$ they carry $70\%$ and $78\%$ of the nominal $240$~MeV, so that $\Gamma_{\rho''}(M_{\rho''}^2)=167$~MeV for the neutral and $187$~MeV for the charged state.
The masses and widths of the $\rho$ states are not fitted.
With $E^\mu=\epsilon^{\mu\nu\rho\sigma}p_{+\nu}\,p_{-\rho}\,p_{0\sigma}$, the Lorentz structure of \cref{eq:ff-currents}, the Born cross section without vacuum polarisation is
\begin{equation}\label{eq:ff-3pi-sigma}
	\sigma(s)=\frac{\alpha^2}{48\pi s^3}\int\mathrm{d}s_{+-}\,\mathrm{d}s_{-0}\,\big(-E^2\big)\,\big|\mathcal{F}_{3\pi}\big|^2\,,
\end{equation}
over the Dalitz region, with $\alpha=\alpha(0)$ and the couplings in GeV$^{-3}$.

\begin{figure}[t]
	\centering
	\includegraphics[width=\textwidth]{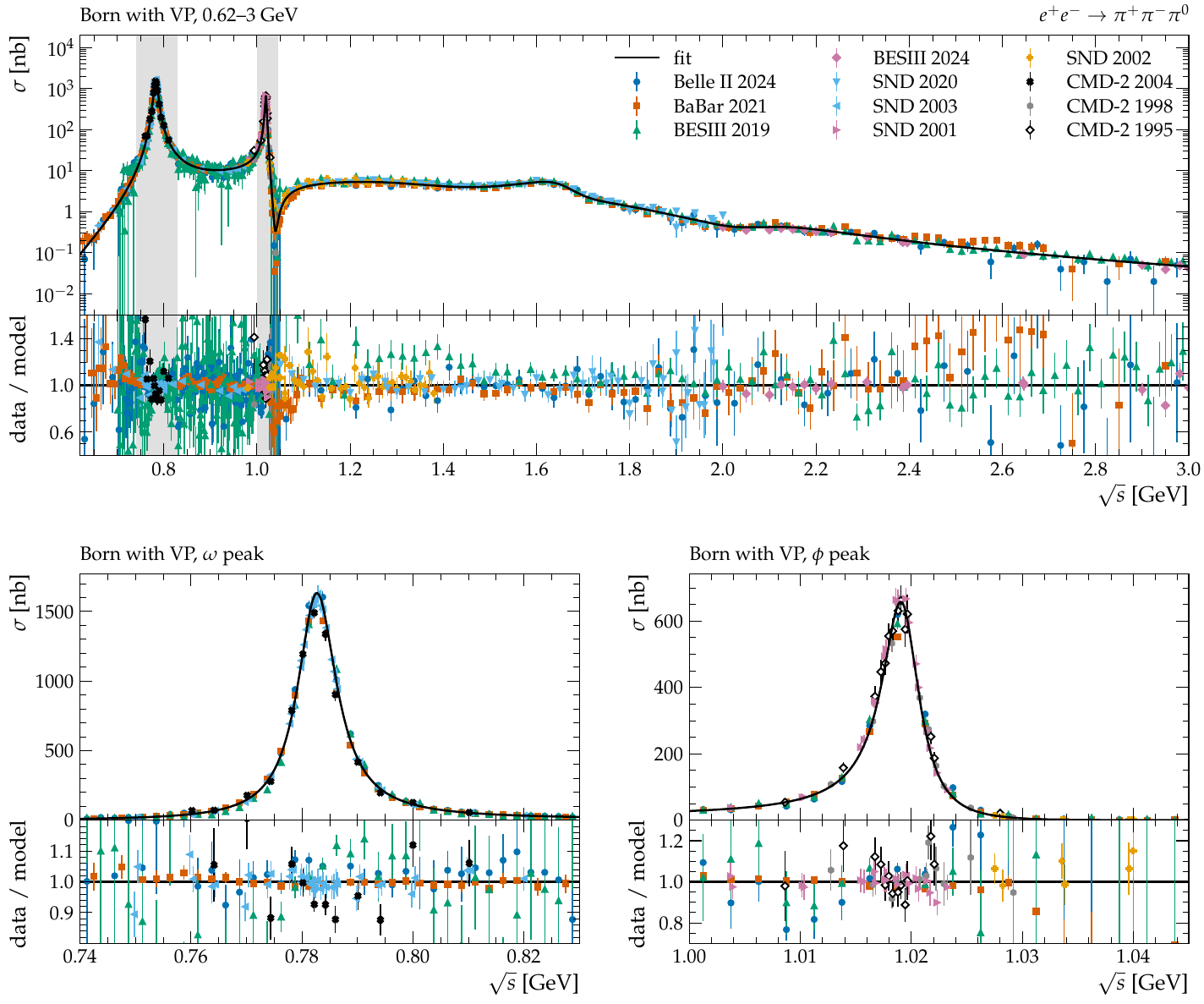}
	\caption{Born cross section of $e^+e^-\to\pi^+\pi^-\pi^0$ from the fitted three-pion current with vacuum polarisation, compared with all the total cross sections of the fit, \cref{tab:3pi-sets}: the energy scans of SND and CMD-2, the BaBar, BESIII and Belle~II radiative-return measurements, all with the initial-state radiation unfolded, and the BESIII energy scan above $2.0$~GeV.
	The upper plot shows the full range from $0.62$ to $3$~GeV, the two lower plots the $\omega$ and $\phi$ peaks, shaded in the upper plot, on linear scales.
	In each plot the lower panel shows the data over the model of each set, which includes its normalisation, its beam energy spread and the conventions of \cref{app:3pi-fit}.
	Binned measurements are compared with the cross section averaged over each bin.
	The error bars are the total errors before the scale factors of \cref{app:3pi-fit}.}
	\label{fig:ff-3pi-data}
\end{figure}

The couplings, the masses and widths of the isoscalar resonances and $\epsilon_\omega$ are fitted to the $e^+e^-\to\pi^+\pi^-\pi^0$ measurements between $0.62$ and $3.0$~GeV, including the $\rho(770)\pi$ and $\rho(1450)\pi$ cross sections of BESIII~\cite{BESIII:2024okl}, as described in \cref{app:3pi-fit}. \Cref{tab:3pi-par} lists the result.
The chiral anomaly is not imposed: at $s=s_{ij}=0$ the fitted form factor is $36.4$~GeV$^{-3}$, \newinline{a few $10^{-2}$} above the low-energy theorem $1.066(10)/(4\pi^2F_\pi^3)=34.6$~GeV$^{-3}$ for $F_\pi=92.1$~MeV, which includes the quark-mass corrections~\cite{Bijnens:1989ff,Hoferichter:2012pm} quoted in Ref.~\cite{Hoferichter:2023bjm}.
\Cref{fig:ff-3pi-data} compares the result with all the measurements of the fit, \cref{tab:3pi-sets}, from $0.62$ to $3$~GeV and in detail at the $\omega$ and $\phi$ peaks.

\subsubsection*{Four pions}
\label{sec:ff-4pi}

\begin{figure}[H]
	\centering
	\begin{tikzpicture}[scale=0.65, transform shape]
		\begin{feynman}
			\vertex [blob, minimum size=0.9cm] (b) at (0,0) {};
			\vertex (bl) at (0,-0.85) {\(J_{4\pi}\)};
			\eeToGammaStar
			\vertex (f1) at (1.9, 1.4) {\(\pi\)};
			\vertex (f2) at (2.1, 0.45) {\(\pi\)};
			\vertex (f3) at (2.1,-0.45) {\(\pi\)};
			\vertex (f4) at (1.9,-1.4) {\(\pi\)};
			\diagram* { (b) -- [scalar] (f1), (b) -- [scalar] (f2), (b) -- [scalar] (f3), (b) -- [scalar] (f4) };
		\end{feynman}
	\end{tikzpicture}
	\caption{$e^+e^-\to\pi^+\pi^-2\pi^0$ and $2\pi^+2\pi^-$ with the four-pion current.}
	\label{fig:ff-4pi}
\end{figure}
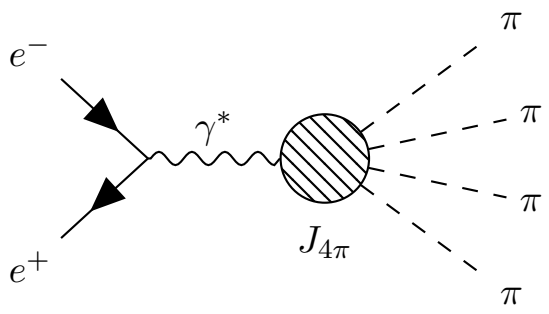

The four-pion current\newinline{ of \cref{fig:ff-4pi}} is that of Refs.~\cite{Czyz:2000wh,Czyz:2008kw}, which describes $e^+e^-\to\pi^+\pi^-2\pi^0$ and $2\pi^+2\pi^-$ with one set of couplings.
For $\pi^0(q_1)\,\pi^0(q_2)\,\pi^+(q_3)\,\pi^-(q_4)$ it is a sum of $a_1(1260)\pi$, $f_0(1370)\rho$, $\omega\pi^0$ and $\rho\rho$ terms,
\begin{equation}\label{eq:ff-4pi}
	J^\mu_{00}=\sum_kF_k(s)\,K_k^\mu(q_1,q_2,q_3,q_4)\,,\qquad k\in\{a_1,f_0,\omega,\rho\rho\}\,,
\end{equation}
and the current of $2\pi^+2\pi^-$ follows from isospin as a sum of four $J_{00}$ with permuted momenta~\cite{Czyz:2008kw}, in which the $\omega\pi^0$ term cancels.
The $K_k^\mu$ contain the propagators of the intermediate $a_1$, $f_0$, $\rho$ and $\omega$ and the couplings of their decays, all at the values of Ref.~\cite{Czyz:2008kw}.
The photon virtuality enters only through the $F_k$,
\begin{equation}\label{eq:ff-4pi-towers}
	\begin{aligned}
		F_k(s)&=c_k\,\frac{\mathrm{BW}^P_\rho(s)+\sum_{j=1}^3b_{k,j}\,\mathrm{BW}^P_j(s)}{1+\sum_{j=1}^3b_{k,j}}\,,\qquad k=a_1,f_0,\omega\,,\\
		F_{\rho\rho}(s)&=c_{\rho\rho}\,g_{\rho\gamma}\,g_{\rho\pi\pi}^3\bigg[\frac{\mathrm{BW}^P_\rho(s)}{M_\rho^2}-\frac{\mathrm{BW}^P_{\rho'}(s)}{M_{\rho'}^2}\bigg]\,,
	\end{aligned}
\end{equation}
with $g_{\rho\gamma}=0.1212$~GeV$^2$ and $g_{\rho\pi\pi}=5.997$~\cite{Czyz:2008kw}.
Here $\mathrm{BW}^P_V(s)=M_V^2/[M_V^2-s-iM_V\Gamma_V(s)]$, with the $P$-wave width of \cref{eq:ff-gs} and the charged-pion mass, $M_\rho=775.5$~MeV, $\Gamma_\rho=149.4$~MeV, $M_{\rho'}=1459$~MeV and $\Gamma_{\rho'}=400$~MeV.
The sums over $j$ run over three excited $\rho$ states, \newinline{called towers below}, whose masses $M_j$ and widths $\Gamma_j$ are common to the three channels.
The thirteen weights $c_k$, $b_{k,j}$ and $c_{\rho\rho}$ and the masses and widths of the towers are fitted to the BaBar, CMD-2 and SND measurements of both final states between $0.6$ and $2.5$~GeV, as described in \cref{app:4pi}. \Cref{tab:4pi-par} lists the result and \cref{fig:4pi-fit} compares it with the data.
The towers parametrise the cross section and are not resonance determinations: the second and the third lie at $1.90$ and $1.94$~GeV.

\subsubsection*{\texorpdfstring{$\eta\pi^+\pi^-$}{eta pi+ pi-}}
\label{sec:ff-etapipi}

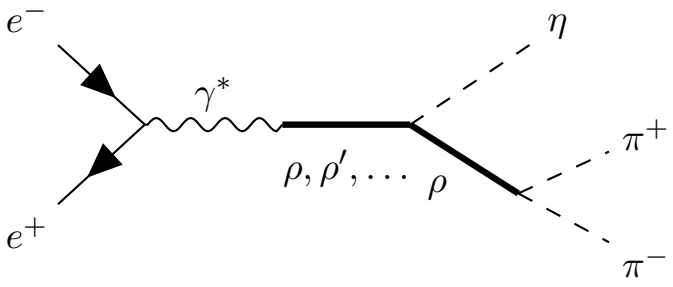
\begin{figure}[H]
	\centering
	\begin{tikzpicture}[scale=0.65, transform shape]
		\begin{feynman}
			\vertex (m1) at (-0.4,0);
			\eeToGammaStar[m1]
			\vertex (v) at (0.9,0);
			\vertex (r) at (2.0,-0.7);
			\vertex (f0) at (2.4, 1.0) {\(\eta\)};
			\vertex (fp) at (3.3,-0.1) {\(\pi^+\)};
			\vertex (fm) at (3.3,-1.4) {\(\pi^-\)};
			\diagram* { (v) -- [scalar] (f0), (r) -- [scalar] (fp), (r) -- [scalar] (fm) };
		\end{feynman}
		\draw[vmeson] (m1) -- (v) node[midway, below=3pt] {\(\rho,\rho',\ldots\)};
		\draw[vmeson] (v) -- (r) node[midway, below left=1pt] {\(\rho\)};
	\end{tikzpicture}
	\caption{$e^+e^-\to\eta\pi^+\pi^-$ through the $\rho\eta$ chain.}
	\label{fig:ff-etapipi}
\end{figure}

The current of $e^+e^-\to\eta\pi^+\pi^-$\newinline{, \cref{fig:ff-etapipi},} is $J^\mu_{\eta\pi\pi}$ of \cref{eq:ff-currents}, with the Lorentz structure of the three-pion current and $s_{+-}$ the invariant mass of the pion pair.
The photon couples to the isovector $\rho$ states, which decay to $\rho(770)\eta$, and the $\rho(770)$ to the pion pair.
We use the form of Ref.~\cite{Czyz:2013xga} (CGK),
\begin{equation}\label{eq:ff-etapipi-cgk}
	A(s,s_{+-})=A_\mathrm{WZW}\,\mathrm{BW}_\rho(s_{+-})\,N(s)\,,\qquad
	N(s)=\frac{\mathrm{BW}_\rho(s)+\sum_i w_i\,\mathrm{BW}_i(s)}{1+\sum_i w_i}\,,
\end{equation}
with $A_\mathrm{WZW}=1/(4\sqrt3\pi^2F_\pi^3)$\newinline{, the amplitude of the Wess--Zumino--Witten (WZW) term,} and $F_\pi=92.1$~MeV, as in \cref{sec:ff-3pi}.
The $\rho(770)$ has the line shape $\mathrm{BW}_\rho(s)=M_\rho^2/[M_\rho^2-s-iM_\rho\Gamma_\rho(s)]$ with the $P$-wave width of \cref{eq:ff-gs}, and the excited states $\mathrm{BW}_i(s)=M_i^2/[M_i^2-s-i\sqrt{s}\,\Gamma_i(s)]$ with $\Gamma_i(s)=\Gamma_i\,s/M_i^2$.
Since $N(0)=1$ and $\mathrm{BW}_\rho(0)=1$, the amplitude at $s=s_{+-}=0$ is that of the chiral anomaly~\cite{Wess:1971yu,Witten:1983tw}.
The complex weights $w_i$ and the masses and widths of four excited states are fitted to the BaBar, SND, CMD-3 and ND measurements between $1.0$ and $3.0$~GeV, as described in \cref{app:etapipi-fit}. \Cref{tab:etapipi-par} lists the result and \cref{fig:etapipi-fit} compares it with the data.
The third and the fourth state, near $1.87$ and $2.3$~GeV, parametrise structures in the cross section and are not resonance determinations.

\subsection{Transition form factors}
\label{sec:ff-pgamma}

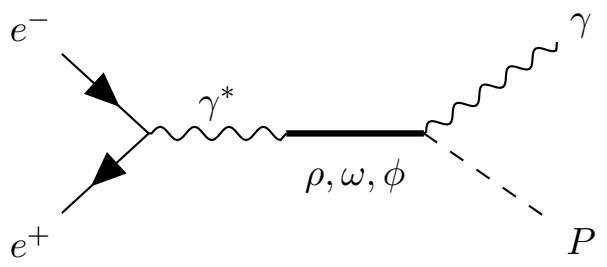
\begin{figure}[H]
	\centering
	\begin{tikzpicture}[scale=0.65, transform shape]
		\begin{feynman}
			\vertex (m1) at (-0.4,0);
			\eeToGammaStar[m1]
			\vertex (m2) at (1.0,0);
			\vertex (f1) at (2.6, 1.1) {\(\gamma\)};
			\vertex (f2) at (2.6,-1.1) {\(P\)};
			\diagram* { (m2) -- [photon] (f1), (m2) -- [scalar] (f2) };
		\end{feynman}
		\draw[vmeson] (m1) -- (m2) node[midway, below=3pt] {\(\rho,\omega,\phi\)};
	\end{tikzpicture}
	\caption{$e^+e^-\to P\gamma$, $P=\pi^0,\eta,\eta'$, through the transition form factor.}
	\label{fig:ff-pgamma}
\end{figure}

\begin{figure}[t]
	\centering
	\includegraphics[width=0.49\textwidth]{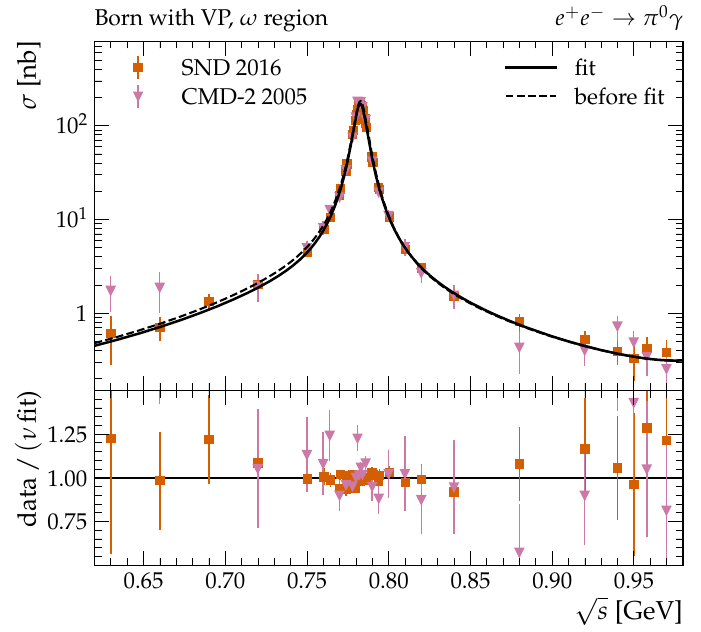}\hfill
	\includegraphics[width=0.49\textwidth]{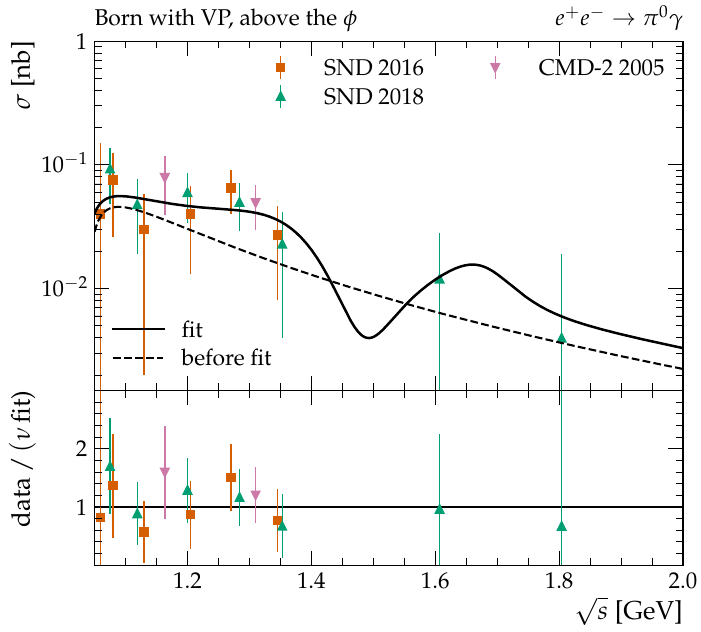}\\[1ex]
	\includegraphics[width=0.49\textwidth]{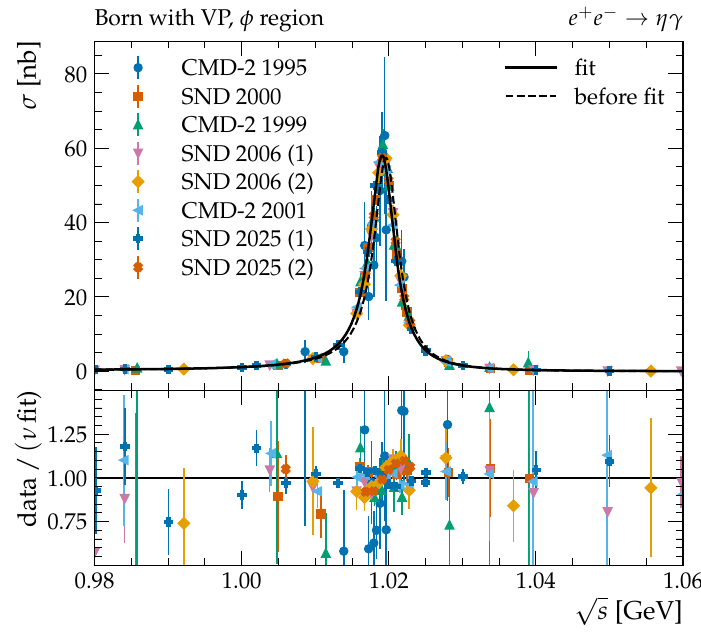}\hfill
	\includegraphics[width=0.49\textwidth]{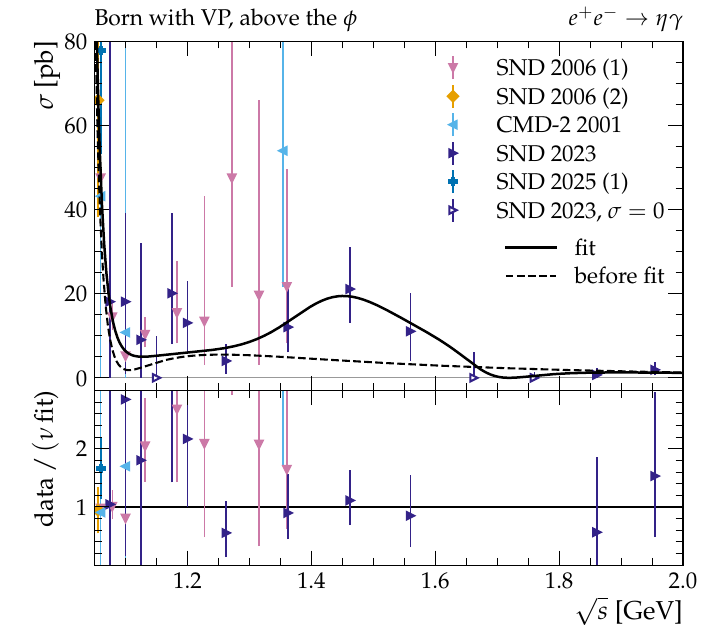}
	\caption{Born cross sections of $e^+e^-\to\pi^0\gamma$ at the $\omega$ and above the $\phi$ (top) and of
		$e^+e^-\to\eta\gamma$ at the $\phi$ and above it (bottom) with vacuum polarisation, from the fitted transition form
		factors (solid) and with the parameters before the fit (dashed), compared with the data divided by
        their fitted normalisations. The lower panels show the ratios to the fit.
		Above the $\phi$ the $\eta\gamma$ cross section is shown on a linear scale, with the published asymmetric
        errors and, as open markers, the points of zero cross section, which are not in the fit.}
	\label{fig:neutral-tff}
\end{figure}

The neutral pseudoscalars $P=\pi^0$, $\eta$ and $\eta'$ couple to two photons through the transition form
factor\newinline{ of \cref{fig:ff-pgamma}}, which \Sherpa factorises into one vector-meson sum for each photon,
\begin{equation}\label{eq:ff-tff}
	\begin{aligned}
		F_{P\gamma^*\gamma^*}(q_1^2,q_2^2)&=F_{P\gamma\gamma}(0,0)\,T_P(q_1^2)\,T_P(q_2^2)\,,\\
		T_P(s)&=\frac{\sum_Vw_V\,\mathrm{BW}_V(s)}{\sum_Vw_V}\,,\qquad w_V=a_V\,e^{i\varphi_V}\,,\quad w_\rho=1\,,
	\end{aligned}
\end{equation}
with the propagators of Ref.~\cite{Czyz:2017veo} for all states, the $\rho$ included,
\begin{equation}\label{eq:ff-tff-bw}
	\mathrm{BW}_V(s)=\frac{M_V^2}{M_V^2-s-i\sqrt{s}\,\Gamma_V}\quad(s>0)\,,\qquad
	\mathrm{BW}_V(s)=\frac{M_V^2}{M_V^2-s}\quad(s\le0)\,.
\end{equation}
A space-like photon opens no decay channel, so its propagators have no width.
The width term vanishes at $s=0$, so that $\mathrm{BW}_V(0)=1$ and $T_P(s)$ tends to $T_P(0)=1$ from both sides.
In $e^+e^-\to P\gamma$ only $F_{P\gamma^*\gamma}(s,0)=F_{P\gamma\gamma}(0,0)\,T_P(s)$ enters, and the Born
cross section is
\begin{equation}\label{eq:ff-tff-sigma}
	\sigma(s)=\frac{2\pi^2\alpha^3}{3}\left(1-\frac{m_P^2}{s}\right)^3|F_{P\gamma^*\gamma}(s,0)|^2\,.
\end{equation}
The normalisation $F_{P\gamma\gamma}(0,0)=1/(4\pi^2f_P)$ corresponds to the width
$\Gamma(P\to\gamma\gamma)=\alpha^2m_P^3/(64\pi^3f_P^2)$.
The values $f_{\pi^0}=92.4$~MeV, $f_\eta=92.5$~MeV and $f_{\eta'}=73.7$~MeV reproduce the
measured two-photon widths~\cite{ParticleDataGroup:2024cfk}.
The form factors of $\pi^0$ and $\eta$ are fitted to the $\pi^0\gamma$ and $\eta\gamma$
measurements, with the excited states $\rho(1450)$, $\omega(1420)$ and $\phi(1680)$ added and the
masses and widths of $\omega$ and $\phi$ free, as described in \cref{app:neutral-fit-tff}, and the
fits are the defaults of \Sherpa.
The $\rho$ keeps its PDG mass and width~\cite{ParticleDataGroup:2024cfk}.
The fits start from the PDG masses and widths of $\omega$ and
$\phi$~\cite{ParticleDataGroup:2024cfk} and, for the $\pi^0$, from their weights $1.011\,e^{0.397i}$
and $0.068\,e^{-2.906i}$ of an earlier tune of \Sherpa to the $\pi^0\gamma$ data.
For the $\eta$ the starting weights follow from the peak cross sections
$12\pi\,\mathcal{B}(V\to e^+e^-)\,\mathcal{B}(V\to\eta\gamma)/M_V^2$ of the $\omega$ and
$\phi$~\cite{ParticleDataGroup:2024cfk}, with the signs of the quark model~\cite{Czyz:2017veo}.
For the $\eta'$, whose form factor is not fitted, the $\rho$, $\omega$ and $\phi$ have their PDG
masses and widths and equal weights.
\Cref{fig:neutral-tff} compares the results with the measurements.

\section{QED corrections}
\label{sec:qed}

The hadronic final states receive QED corrections from photons radiated by the beams and by the
charged hadrons. \Sherpa includes them through the Yennie--Frautschi--Suura (YFS)
resummation~\cite{Yennie:1961ad,Schonherr:2008av,\newinline{Krauss:2018djz,}Krauss:2022ajk\newinline{,Jadach:2000ir}} at the amplitude level with
\ACRAIC~\cite{Price:2026qop}, as for $e^+e^-\to\pi^+\pi^-(\gamma)$~\cite{Delorme:2026qbm}. \newinline{Amplitude-level YFS resummation matched to exact NLO has recently also been applied to $e^+e^-\to\pi^+\pi^-(\gamma)$ in Ref.~\cite{Dave:2026cqi}.} Since
\Comix~\cite{Gleisberg:2008fv} generates the real emission from the model of the Born, a new final
state needs only its virtual corrections. The initial-state one is computed once for all final
states, and those of the charged hadrons by one automated chain\newinline{, except for four pions, which use a numerical
method}. \newinline{We first summarise the resummation and the
real emission, then give the virtual corrections and treat the three- and four-pion final states in detail, and finally validate
the initial-state corrections against \Phokhara, the radiative factors of scan experiments and radiative return.}

\label{sec:qed-yfs}

\begin{newtext}
The YFS form factor resums the soft photons of all charged pairs to all orders, and the hard photons enter through
infrared-finite residuals $\tilde\beta_n$ with $n$ real photons, each including its virtual
corrections~\cite{Jadach:2000ir,Price:2026qop}. At $\mathcal{O}(\alpha)$ the residuals need the one-loop virtual
correction and the one-photon tree amplitude, and at $\mathcal{O}(\alpha^2)$ in addition the two-loop virtual
correction, the one-loop correction to single-photon emission and the two-photon tree amplitude. In the initial-state
mode only the beams radiate, which is a gauge-invariant subset for any final state and the complete correction for a
neutral one. \newinline{For the initial state the $\mathcal{O}(\alpha^2)$ pieces do not depend on the hadronic current. The
residual without real photons takes the photonic two-loop electron form factor at leading power in
$m_e^2/s$~\cite{Penin:2005eh}, and the residual with one photon the one-loop correction to its emission from the electron
line, either in the leading and next-to-leading logarithmic approximation of Ref.~\cite{Jadach:2000ir} or exactly, from
the one-loop leptonic tensor of Refs.~\cite{Rodrigo:2001jr,Kuhn:2002xg} contracted with the hadronic tensor of the
Born. The initial-state correction is therefore available at $\mathcal{O}(\alpha^2)$ for every final state, and the
comparisons below use the logarithmic form.} The strict truncations $\sigma^{(1)}$ and $\sigma^{(2)}$ at fixed order in
$\alpha$ come from the same \newinline{sampling of the phase space}~\cite{Delorme:2026qbm} and serve to compare with
fixed-order generators.
\end{newtext}

Where the photons are soft the strict truncations fail, which is why the resummation is needed. With $v=1-M_X^2/s$ the resummed spectrum at small $v$ behaves as
$\gamma v^{\gamma-1}$, with $\gamma=\frac{2\alpha}{\pi}\big(\ln\frac{s}{m_e^2}-1\big)$, and the strict
truncations expand $e^{\alpha\hat L}$, $\alpha\hat L=\gamma\ln v$, in $\alpha$. Near the infrared cut
$|\alpha\hat L|$ is of order one, so the truncations miss the resummed spectrum by factors of order one,
alternating in sign\newinline{. For $\eta\gamma$ at the $\phi$, a neutral final state with a complete initial-state
correction, \Sherpa follows this leading-logarithmic expectation order by order (not shown).}

\label{sec:qed-real}

The residuals $\tilde\beta_1$ and $\tilde\beta_2$ are built from tree amplitudes with one and two
additional photons, generated by \Comix with every photon coupling of the model. Emission from the
electron line is gauge invariant for any conserved hadronic current, so initial-state real
corrections exist for every final state, and for emission from the hadrons \newinline{the Ward
identities are checked numerically before the integration}. For $\pi^+\pi^-\pi^0$ the radiating current is the point-like WZW current of
\cref{sec:qed-3pi}, with the $\gamma^*\pi^+\pi^-\pi^0$ and $\gamma\gamma^*\pi^+\pi^-\pi^0$ vertices
multiplied by the full current of the model at the photon virtuality of each vertex. This reproduces the
Born, satisfies the Ward identities and gives real and virtual final-state corrections the same current.
As in Ref.~\cite{Delorme:2026qbm} the two-photon residual uses the exact amplitude also for soft second
photons, down to an energy fraction of $10^{-3}$.

\subsection{Virtual corrections}
\label{sec:qed-virtual}

\label{sec:qed-isr}

The $s$-channel photon couples the lepton current to the hadronic current $J^\mu$ of the model,
\begin{equation}
	\mathcal{M}_0 = \frac{e^2}{s}\,\bar v(p_2)\gamma_\mu u(p_1)\,J^\mu\,,
	\qquad q_\mu J^\mu = 0\,,\quad q=p_1+p_2\,.
\end{equation}
The one-loop electron vertex between on-shell spinors is
\begin{equation}
	\Gamma^\mu = a(s)\,\gamma^\mu + c(s)\,(p_1-p_2)^\mu\,,
\end{equation}
with no term along $q^\mu$. We computed it with \FeynCalc~\cite{Mertig:1990an,Shtabovenko:2023idz}
in $D$ dimensions with the exact electron mass and the on-shell field renormalisation $\delta
	Z_e$~\cite{Denner:1991kt}. The Dirac term multiplies the Born, and the helicity-flipping Pauli term
depends on the current only through its orientation relative to the beam. In the rest frame of $q$,
where $J^0=0$,
\begin{equation}\label{eq:qed-isr-delta}
	\delta_{\rm ISR} = 2\Re a + 2\,\delta Z_e - 4\,m_e\Re c\;\frac{\beta^2 x}{1-\beta^2 x}\,,
	\qquad x = \frac{|\vec n\cdot\vec J|^2}{|\vec J|^2}\,,
\end{equation}
with $\vec n$ the beam direction and $\beta^2=1-4m_e^2/s$. For pseudoscalar pairs $x=\cos^2\theta$,
and \cref{eq:qed-isr-delta} reproduces the known result~\cite{Budassi:2024whw,Delorme:2026qbm}. The
Pauli term is of order $\alpha\,m_e^2/s$. Summed over final-state spins $x =
	H^{zz}/\mathrm{Tr}\,H$, with $H^{ij} = \sum J^iJ^{j*}$ in the rest frame of $q$ and $z$ along the
beam, and three Born evaluations with auxiliary lepton pairs give it \newinline{at every phase-space point}. \Cref{eq:qed-isr-delta}
is thus the complete one-loop initial-state correction for any final state of the model.

\label{sec:qed-fsr-ifi}

The photonic loops of charged hadrons are computed in scalar QED (\sQED), with the form factor of
the model dressing the hadronic vertices. In the \FxsQED approach the Born form factor factors out
and the final-state correction is the point-like one relative to the point-like Born,
\begin{equation}
	\delta_{\rm FSR} = \frac{2\Re\big(\mathcal{M}_1^{\rm FSR}\,\mathcal{M}_0^{*}\big)}{|\mathcal{M}_0|^2}\bigg|_{F\equiv1}\,.
\end{equation}
For charged pseudoscalar pairs it depends only on $s$ and the hadron mass.
\begin{newtext}
Near threshold the final-state virtual of a pair of charged particles $i$ and $j$ contains the Coulomb term
$\delta_{ij}=-Q_iQ_j\pi\alpha/\rho_{ij}$, with $\rho_{ij}$ their relative velocity, which the YFS form factor
exponentiates as $e^{\delta_{ij}}$. For pairs of hadrons \Sherpa replaces this exponential by the Sommerfeld factor
\begin{equation}\label{eq:qed-sommerfeld}
	S_{ij}=\frac{2\delta_{ij}}{1-e^{-2\delta_{ij}}}=e^{\delta_{ij}}\Big(1-\frac{\delta_{ij}^2}{6}+\mathcal{O}(\delta_{ij}^4)\Big)\,,
\end{equation}
the resummed Coulomb interaction of a slow pair of point-like charges~\cite{Sommerfeld:1931qaf,Sakharov:1948plh}, evaluated at the
momenta before final-state radiation. It replaces the exponential of the form factor rather than multiplying
it, so the Coulomb term is not counted twice, and the strict truncations are corrected accordingly. It matters for slow pairs such as $K^+K^-$ at the $\phi$ and the
$\pi^+\pi^-$ pair at small $s_{+-}$ in $\pi^+\pi^-\pi^0$. For lepton pairs the exponential is kept.
\end{newtext}

\newinline{The form factor can instead be carried by the loop photons, in the} generalised vector-meson dominance
(\GVMD) form\newinline{~\cite{Ignatov:2022iou,Colangelo:2022lzg}}. Written as a sum of poles,
\begin{equation}\label{eq:qed-poles}
	F(q^2) = c_0 + \sum_v c_v\,\frac{L_v}{L_v-q^2}\,,\qquad c_0+\sum_vc_v = 1\,,
\end{equation}
with complex $L_v$, the dressed photon propagator becomes a massless photon minus massive vectors,
\begin{equation}
	\frac{F(\ell^2)}{\ell^2} = \frac{1}{\ell^2} - \sum_v\frac{c_v}{\ell^2-L_v}\,.
\end{equation}
\newinline{For the final state of pseudoscalar pairs this is an alternative to \FxsQED}~\cite{Budassi:2024whw}\newinline{, as
is the dispersive representation of the form factor~\cite{Fang:2025mhn,Fang:2026naz}.} In the initial-final
interference (IFI) the loop photons connect the electron line with the hadrons at virtualities not fixed by the
external kinematics, so those attached to the hadrons can carry the form factor\newinline{. \GVMD is then optional for
pseudoscalar pairs, for which \FxsQED is also possible, and required for three pions.}

\begin{table}[t]
	\centering
	\begin{tabular}{lccc}
		\hline
		final state                           & ISR                              & FSR              & IFI              \\
		\hline
		$\pi^+\pi^-$, $K^+K^-$                & any $X$, $\mathcal{O}(\alpha^2)$ & \FxsQED or \GVMD & \FxsQED or \GVMD \\
		$\pi^+\pi^-\pi^0$                     & any $X$, $\mathcal{O}(\alpha^2)$ & \FxsQED or \GVMD, WZW & \GVMD per vertex \\
		$\pi^0\gamma$, $\eta\gamma$, $K_SK_L$ & any $X$, $\mathcal{O}(\alpha^2)$ & --               & --               \\
		$\pi^+\pi^-2\pi^0$, $2\pi^+2\pi^-$    & any $X$, $\mathcal{O}(\alpha^2)$ & \newinline{\FxsQED or \GVMD} & \newinline{\FxsQED or \GVMD} \\
		\newinline{$\eta\pi^+\pi^-$}            & \newinline{any $X$, $\mathcal{O}(\alpha^2)$} & \newinline{--} & \newinline{--} \\
		\hline
	\end{tabular}
	\caption{Virtual QED corrections for the final states of the model\newinline{, initial-state (ISR), final-state (FSR)
		and interference (IFI)}. The initial-state correction is that of
		\cref{sec:qed-isr}. Neutral final states need no final-state or interference correction. \newinline{For
		$\eta\pi^+\pi^-$ the fitted form factor contains the final-state radiation (\cref{app:etapipi-fit}), so only the
		initial-state correction is applied.}}
	\label{tab:qed-channels}
\end{table}

\label{sec:qed-pipeline}

\newinline{Every final-state and interference loop of two and three mesons in \cref{tab:qed-channels} comes from one automated chain, and those of four pions from the numerical method of \cref{sec:qed-4pi}.} A
channel is specified by the \FeynArts~\cite{Hahn:2000kx} model of its point-like hadrons, their
masses and charge, the tree-level current that projects the loops onto the Born, and the
renormalisation conditions. \FeynArts generates the amplitudes of each gauge-invariant subset,
\FeynCalc does the Dirac and Lorentz algebra, the tensor integrals are reduced to
Passarino--Veltman coefficients~\cite{Passarino:1978jh,Denner:1991kt}, and the coefficients become
\texttt{C++} headers with common subexpressions eliminated, used unchanged in \Sherpa. \newinline{\Cref{sec:qed-3pi}
applies the chain to three pions, whose anomalous coupling to the photon adds loop classes absent for pion pairs.}

\subsection{The three-pion final state}
\label{sec:qed-3pi}

The photon couples to $\pi^+\pi^-\pi^0$ through the gauged Wess--Zumino--Witten (WZW)
Lagrangian~\cite{Wess:1971yu,Witten:1983tw}, added to \sQED,
\begin{equation}
	\mathcal{L}_{3\pi} = ig\,\epsilon^{\mu\nu\rho\sigma}A_\mu\,D_\nu\pi^+D_\rho\pi^-\,\partial_\sigma\pi^0
	+ \frac{eg}{2}\,\epsilon^{\mu\nu\rho\sigma}F_{\mu\nu}A_\rho\,\pi^+\pi^-\,\partial_\sigma\pi^0\,,
\end{equation}
where the second term, required by gauge invariance, gives the seagull contribution. With
$\epsilon^\mu(a,b,c)=\epsilon^{\mu\nu\rho\sigma}a_\nu b_\rho c_\sigma$ the vertices are
\begin{equation}\label{eq:qed-3pi-vertices}
	\Gamma^\mu_{\gamma^*3\pi} = ig\,E^\mu\,,\quad E^\mu=\epsilon^\mu(p_+,p_-,p_0)\,,\qquad
	\Gamma^{\mu\alpha}_{\gamma^*\gamma3\pi} = -ieg\,\epsilon^{\mu\alpha\rho\sigma}(q+k)_\rho\,p_{0\sigma}\,,
\end{equation}
and $E^\mu$ is the Born current. In the centre-of-mass frame $\vec E$ is normal to the decay plane,
so $x=\cos^2\theta_n$ in \cref{eq:qed-isr-delta}, with $\theta_n$ the angle between the normal and
the beam. The loops use constant $g$, which \FxsQED replaces by the current of the model.

\begin{figure}[htbp]
  \centering
  \begin{minipage}{0.24\textwidth}\centering
    \begin{tikzpicture}[scale=0.65, transform shape]
      \begin{feynman}
        \vertex (q) at (-1.4,0);
        \vertex [wzw] (v) at (0,0) {};
        \vertex [ffvertex] (x1) at (0.9,0.25) {};
        \vertex [ffvertex] (x2) at (1.8,0.5) {};
        \vertex (fp) at (2.6,0.7) {\(\pi^+\)};
        \vertex (fm) at (2.6,-1.4) {\(\pi^-\)};
        \vertex (f0) at (1.6,1.8) {\(\pi^0\)};
        \diagram* {
          (q) -- [photon, edge label=\(\gamma^*\)] (v),
          (v) -- [scalar] (x1) -- [scalar] (x2) -- [scalar] (fp),
          (x1) -- [photon, half left] (x2),
          (v) -- [scalar] (fm), (v) -- [scalar] (f0),
        };
      \end{feynman}
    \end{tikzpicture}\\ F1
  \end{minipage}
  \begin{minipage}{0.24\textwidth}\centering
    \begin{tikzpicture}[scale=0.65, transform shape]
      \begin{feynman}
        \vertex (q) at (-1.4,0);
        \vertex [wzw] (v) at (0,0) {};
        \vertex [ffvertex] (x1) at (1.3,0.35) {};
        \vertex [ffvertex] (x2) at (1.3,-0.7) {};
        \vertex (fp) at (2.6,0.7) {\(\pi^+\)};
        \vertex (fm) at (2.6,-1.4) {\(\pi^-\)};
        \vertex (f0) at (1.6,1.8) {\(\pi^0\)};
        \diagram* {
          (q) -- [photon, edge label=\(\gamma^*\)] (v),
          (v) -- [scalar] (x1) -- [scalar] (fp),
          (v) -- [scalar] (x2) -- [scalar] (fm),
          (x1) -- [photon] (x2),
          (v) -- [scalar] (f0),
        };
      \end{feynman}
    \end{tikzpicture}\\ F2
  \end{minipage}
  \begin{minipage}{0.24\textwidth}\centering
    \begin{tikzpicture}[scale=0.65, transform shape]
      \begin{feynman}
        \vertex (q) at (-1.4,0);
        \vertex [seagull] (s) at (0,0) {};
        \vertex [ffvertex] (x1) at (1.6,0.45) {};
        \vertex (fp) at (2.6,0.7) {\(\pi^+\)};
        \vertex (fm) at (2.6,-1.4) {\(\pi^-\)};
        \vertex (f0) at (1.2,1.9) {\(\pi^0\)};
        \diagram* {
          (q) -- [photon, edge label=\(\gamma^*\)] (s),
          (s) -- [scalar, bend left=50] (x1) -- [scalar] (fp),
          (s) -- [photon] (x1),
          (s) -- [scalar] (fm), (s) -- [scalar] (f0),
        };
      \end{feynman}
    \end{tikzpicture}\\ F3
  \end{minipage}
  \begin{minipage}{0.24\textwidth}\centering
    \begin{tikzpicture}[scale=0.65, transform shape]
      \begin{feynman}
        \vertex (q) at (-1.4,0);
        \vertex [ffvertex] (x) at (0,0) {};
        \vertex [ffvertex] (y) at (1.2,0.9) {};
        \vertex [wzw] (w) at (1.2,-0.9) {};
        \vertex (fp) at (2.6,1.4) {\(\pi^+\)};
        \vertex (fm) at (2.6,-0.4) {\(\pi^-\)};
        \vertex (f0) at (2.6,-1.6) {\(\pi^0\)};
        \diagram* {
          (q) -- [photon, edge label=\(\gamma^*\)] (x),
          (x) -- [scalar] (y) -- [scalar] (fp),
          (x) -- [scalar] (w),
          (y) -- [photon] (w),
          (w) -- [scalar] (fm), (w) -- [scalar] (f0),
        };
      \end{feynman}
    \end{tikzpicture}\\ F4
  \end{minipage}
  \caption{Classes of the one-loop final-state correction to $\gamma^*\to\pi^+\pi^-\pi^0$, with the
  diagrams of $\pi^-$ obtained by charge conjugation. Dots mark the anomalous vertex, the crossed dot the
  seagull\newinline{, and shaded blobs the photon--pion vertices, which carry the pion form factor in the \GVMD loops}.}
  \label{fig:qed-3pi-fsr}
\end{figure}
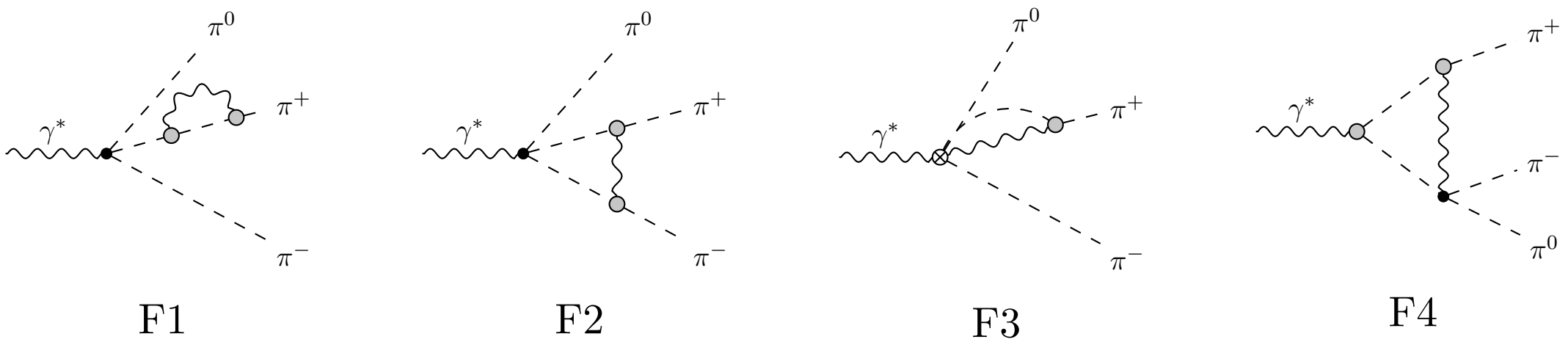

The one-loop final-state current is an axial vector of the pion momenta and hence proportional to
$E^\mu$,
\begin{equation}
	H_1^\mu = g\,f_1(s,s_{+-},s_{-0})\,E^\mu\,,\qquad \delta_{\rm FSR}=2\Re f_1\,.
\end{equation}
It receives the four classes of \cref{fig:qed-3pi-fsr,tab:qed-3pi-uv}, with no boxes.

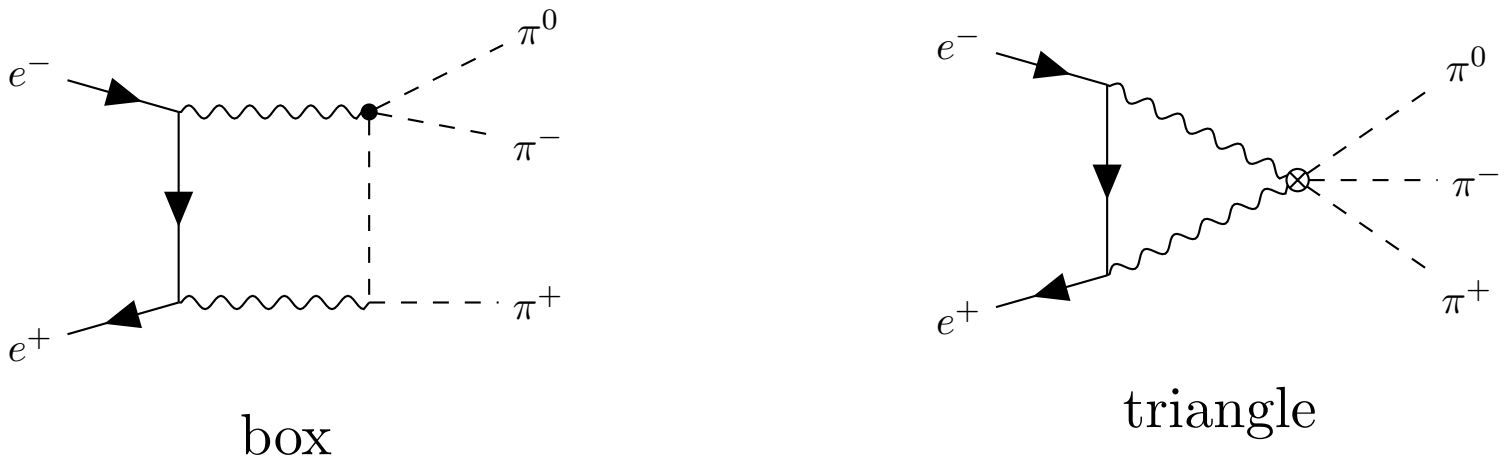
\begin{figure}[htbp]
  \centering
  \begin{minipage}{0.4\textwidth}\centering
    \begin{tikzpicture}[scale=0.7, transform shape]
      \begin{feynman}
        \vertex (i1) at (-2.6, 1.3) {\(e^-\)};
        \vertex (i2) at (-2.6,-1.3) {\(e^+\)};
        \vertex (a1) at (-1.2, 0.9);
        \vertex (a2) at (-1.2,-0.9);
        \vertex [wzw] (v) at (0.6,0.9) {};
        \vertex (p) at (0.6,-0.9);
        \vertex (f0) at (2.2,1.7) {\(\pi^0\)};
        \vertex (fm) at (2.2,0.6) {\(\pi^-\)};
        \vertex (fp) at (2.2,-0.9) {\(\pi^+\)};
        \diagram* {
          (i1) -- [fermion] (a1) -- [fermion] (a2) -- [fermion] (i2),
          (a1) -- [photon] (v), (a2) -- [photon] (p),
          (v) -- [scalar] (p) -- [scalar] (fp),
          (v) -- [scalar] (f0), (v) -- [scalar] (fm),
        };
      \end{feynman}
    \end{tikzpicture}\\ box
  \end{minipage}
  \begin{minipage}{0.4\textwidth}\centering
    \begin{tikzpicture}[scale=0.7, transform shape]
      \begin{feynman}
        \vertex (i1) at (-2.6, 1.3) {\(e^-\)};
        \vertex (i2) at (-2.6,-1.3) {\(e^+\)};
        \vertex (a1) at (-1.2, 0.9);
        \vertex (a2) at (-1.2,-0.9);
        \vertex [seagull] (s) at (0.6,0) {};
        \vertex (f0) at (2.2,1.1) {\(\pi^0\)};
        \vertex (fm) at (2.3,0) {\(\pi^-\)};
        \vertex (fp) at (2.2,-1.1) {\(\pi^+\)};
        \diagram* {
          (i1) -- [fermion] (a1) -- [fermion] (a2) -- [fermion] (i2),
          (a1) -- [photon] (s), (a2) -- [photon] (s),
          (s) -- [scalar] (f0), (s) -- [scalar] (fm), (s) -- [scalar] (fp),
        };
      \end{feynman}
    \end{tikzpicture}\\ triangle
  \end{minipage}
  \caption{The initial-final interference of $e^+e^-\to\pi^+\pi^-\pi^0$. The four boxes follow from the one
  shown by the pion charge and the order of the photons on the electron line.}
  \label{fig:qed-3pi-ifi}
\end{figure}

\begin{table}[htbp]
	\centering
	\begin{tabular}{llc}
		\hline
		class & diagrams                                                                  & UV pole \\
		\hline
		F1    & $\pi^\pm$ field renormalisation                                           & $3-\xi$ \\
		F2    & photon between $\pi^+$ and $\pi^-$                                        & $\xi$   \\
		F3    & photon from the seagull to $\pi^\pm$                                      & $-3$    \\
		F4    & rescattering, $\gamma^*\to\pi^+\pi^-$ then $\gamma\pi^\mp\to\pi^\mp\pi^0$ & $-2$    \\
		\hline
		sum   &                                                                           & $-2$    \\
		\hline
	\end{tabular}
	\caption{Ultraviolet poles of the final-state correction to $\gamma^*\to\pi^+\pi^-\pi^0$ relative
		to the Born, in units of $(\alpha/4\pi)\Delta_{\rm UV}$, in $R_\xi$ gauge. \newinline{The gauge dependence cancels
		between F1 and F2, the first three classes are ultraviolet finite together, and the residual pole comes from F4,
		\cref{eq:qed-3pi-kf4}.}}
	\label{tab:qed-3pi-uv}
\end{table}

\begin{newtext}
\Cref{tab:qed-3pi-uv} sorts the diagrams of \cref{fig:qed-3pi-fsr} by where the loop photon attaches. In F1 it
starts and ends on the same charged pion, in F2 it is exchanged between $\pi^+$ and $\pi^-$, and in F3 it joins the
seagull vertex of \cref{eq:qed-3pi-vertices} to a charged pion. In F4 the virtual photon produces a $\pi^+\pi^-$ pair,
one pion emits the loop photon and the other absorbs it at the WZW vertex, turning into $\pi^\mp\pi^0$. The poles of F1
and F2 depend on the gauge parameter $\xi$, their sum does not, and the first three classes together have none.
With a loop photon of squared mass $L$ in Feynman gauge, $\xi=1$, each class contributes $(\alpha/4\pi)K_{Fc}(L)\,gE^\mu$
to $H_1^\mu$, with the kernels listed and the integrals normalised in \cref{app:3pi}. The first three add up to the kernel of a pion pair at
$s_{+-}$,
\begin{align}\label{eq:qed-3pi-kpp}
	K_{F1}+K_{F2}+K_{F3}&=K_{\pi\pi}(s_{+-})\,,\nonumber\\
	K_{\pi\pi}(S)&=(4m_\pi^2-2S-L)\,(C_0+2C_1)(S,m_\pi^2,m_\pi^2,m_\pi^2,m_\pi^2,L)
	\nonumber\\
	&\quad+(4m_\pi^2-L)\,B_0'(m_\pi^2,L,m_\pi^2)\,,
\end{align}
which is ultraviolet finite by the Ward identity and at $L=0$ gives the final-state correction of
$e^+e^-\to\pi^+\pi^-$, $\delta^{\pi\pi}_{\rm FSR}(S)=(\alpha/2\pi)\Re K_{\pi\pi}(S)$~\cite{Delorme:2026qbm}. The
residual pole lies entirely in the rescattering class,
\begin{equation}\label{eq:qed-3pi-kf4}
	K_{F4}=-4\big[C_{00}(s,m_\pi^2,s_{+0},m_\pi^2,m_\pi^2,L)+C_{00}(s,m_\pi^2,s_{-0},m_\pi^2,m_\pi^2,L)\big]\,,
\end{equation}
with the photon as the last propagator, as each $C_{00}$ carries the pole $\Delta_{\rm UV}/4$. It is proportional to
the Born. With point-like loops a counterterm of $g$ in the $\overline{\rm MS}$ scheme at $\mu=m_\pi$ removes it, and
its finite part is a renormalisation condition that the fit of the current to data absorbs. With \GVMD loops the pion
form factor at one end of the loop photon falls off at large virtuality, so F4 is ultraviolet finite and no
counterterm is needed.

We verify the ultraviolet finiteness numerically at a phase-space point at the $\phi$, varying the scale $\mu$ of
dimensional regularisation over more than five orders of magnitude in $\mu^2$. A pole left in the virtual correction
appears as a slope of $\delta$ in $\ln\mu^2$ once the infrared pole, which depends only on the charges, is taken out.
With point-like loops the slope of the final-state correction is twice the residual pole of \cref{tab:qed-3pi-uv}, it
comes entirely from F4, and the $\overline{\rm MS}$ counterterm of $g$ removes it. The point-like interference keeps
a pole from the triangle in which the loop photon joins the electron line to the seagull vertex\newinline{ of
\cref{fig:qed-3pi-ifi}}, and the model has no counterterm for it. With the \GVMD loops that \Sherpa uses by default, the final-state and the interference
corrections are independent of $\mu$, with slopes below $10^{-6}$ in units of $\alpha/4\pi$. For these loops
\Sherpa therefore requires a form factor without a point-like piece at one end of every loop photon and stops
otherwise.

\newinline{Three parts of the final-state correction are not fixed by gauge invariance, and varying them gives the model
range of \cref{sec:res-3pi}. The F4 factor is the form factor of the $\gamma^*\to\pi^+\pi^-$ vertex of F4 relative to
the three-pion form factor of the Born. By default it is the pion form factor $F_\pi(s)$ times
$\mathcal{F}_{3\pi}$ at $s=0$ over $\mathcal{F}_{3\pi}$ at $s$, the weight that the tree amplitude of
$e^+e^-\to\pi^+\pi^-\pi^0\gamma$ gives the same topology, and setting it to one gives F4 the form factor of the Born.
The seagull form factor is the one at the seagull end of the loop photon in F3, by default the pion form factor, so
that F1, F2 and F3 together are the \GVMD loop of a pion pair, and otherwise the form factor of the anomalous vertex.
The photon-pole term is the $\mathcal{O}(\alpha)$ tree amplitude in which the virtual photon turns into a $\pi^0$ and a
second virtual photon through the transition form factor of \cref{sec:ff-pgamma}, and the second photon into the
$\pi^+\pi^-$ pair. Only its pole at $s_{+-}=0$ is kept, since the rest of this route is part of the fitted three-pion
current. At lowest order it is the term of Ref.~\cite{Ametller:2001yk}.}
\end{newtext}

\begin{newtext}
\subsection{The four-pion final states}
\label{sec:qed-4pi}

The four-pion current of \cref{sec:ff-4pi} is linear in the pion momenta, $J^\mu=\sum_iG_i\,p_i^\mu$, with
coefficients $G_i$ that depend on the pion momenta and on the photon virtuality. The loops treat the pions as point-like
charges in \sQED with the $G_i$ frozen at the external pions, as the real emission of \cref{sec:qed-real} does. The
contact vertex gives a two-photon term proportional to $\sum_iQ_iG_i$. Once its part along \newinline{the photon momentum} $Q$ is dropped the current is
not conserved by itself, so only a photon from the lepton line can end alone on the contact vertex.

For two and three pions the one-loop final-state current is proportional to the Born current, and the correction is a
factor that depends on the hadronic invariants alone. With four pions the current lies in the three-dimensional space of
pion momenta transverse to $Q$, and a photon exchanged between the charged legs $a$ and $b$ changes the coefficients of
$p_a$, $p_b$ and the other pions by different functions of $s_{ab}=(p_a+p_b)^2$. The one-loop current is therefore
\begin{equation}\label{eq:qed-4pi-map}
	H_1^\mu=\sum_{i,j}M_{ij}\,G_j\,p_i^\mu\,,
\end{equation}
with a matrix $M_{ij}$ of the pion invariants that is not a multiple of the identity. Its interference with the Born,
\begin{equation}
	\delta_{\rm FSR}=\frac{2\Re\big(L_{\mu\nu}H_1^\mu J^{\nu*}\big)}{L_{\mu\nu}J^\mu J^{\nu*}}\,,
\end{equation}
with the lepton tensor $L_{\mu\nu}$, depends on the orientation of the pions relative to the beams, so it cannot be
applied as a factor to the Born. \newinline{We therefore evaluate} the complete amplitude, as the complete
$\mathcal{O}(\alpha)$ calculations of $e^+e^-\to4f$~\cite{Denner:2005fg} and
$H\to4\ell$~\cite{Bredenstein:2006rh} do. The ultraviolet pole of the point-like loops is proportional to
$J^\mu-(S/N_Q)\,j_Q^\mu$, with $j_Q^\mu=\sum_iQ_i\,p_i^\mu$, $S=\sum_iQ_iG_i$ and $N_Q=\sum_iQ_i^2$. The part along the
charge current is protected by the Ward identity and the rest renormalises the contact operator, with a share of the
Born that changes \newinline{over the phase space}. We remove the pole in $\overline{\rm MS}$ at $\mu=m_\pi$.

The final-state and interference loops, with and without an additional photon, are computed by numerical tensor
contraction. Every diagram is built as a polynomial in the loop momentum, diagrams with the same propagators are
combined, and the coefficients are contracted with the tensor integrals of \Collier~\cite{Denner:2016kdg}, up to
five-point integrals of rank four. No decomposition of the loop current into structures is needed, so
\cref{eq:qed-4pi-map} is never written out. In the \GVMD form a photon on a pion line carries the pion form factor, and
in the interference the photon on the contact vertex carries the virtuality dependence of each term of the current,
written in the pole form of \cref{eq:qed-poles}. All loops are then finite. The $\omega\pi^0$ term of
$\pi^+\pi^-2\pi^0$ is treated as part of the contact current.

The infrared poles cancel against the YFS form factor point by point. Without an additional photon the loops agree with
an independent symbolic reduction to $\sim10^{-12}$, and for $G_i=Q_i$ those with an additional photon reproduce the
\sQED one-loop amplitude of $\pi^+\pi^-\gamma$~\cite{Delorme:2026qbm} to $\sim10^{-10}$. The real-virtual correction at
$\mathcal{O}(\alpha^2)$ then uses the complete one-loop amplitude of $e^+e^-\to4\pi\gamma$ instead of its initial-state
part of \cref{sec:qed-isr}. \end{newtext}

\subsection{Validation and accuracy}
\label{sec:qed-validation}

\Cref{tab:qed-phokhara} compares the inclusive initial-state corrections with
\Phokhara~10~\cite{Rodrigo:2001kf,Czyz:2002np,Campanario:2019mjh} for every channel with a
\Phokhara
counterpart~\cite{Bruch:2004py,Czyz:2010hj,Czyz:2005as,Czyz:2000wh,Czyz:2008kw,Czyz:2017veo}, at
the $\phi$, at the $\omega$ and above the resonances, without cuts or vacuum polarisation and with
common \ACRAIC settings. Each cross section is normalised to its generator's Born, so the ratios
compare radiative corrections. \newinline{\Sherpa is run twice, (a) with the hadronic models of \Phokhara and (b) with the
form factors of \cref{sec:ff}.}
\begin{newtext}
With the models of \Phokhara the Born cross sections agree to about $10^{-3}$, and \Sherpa's strict
$\mathcal{O}(\alpha)$ and $\mathcal{O}(\alpha^2)$ truncations agree with the next-to-leading and
next-to-next-to-leading order of \Phokhara within two standard deviations at every point. The resummed result lies a
few $10^{-3}$ below the next-to-next-to-leading order on the narrow $\omega$ and $\phi$ peaks, the size of the
corrections beyond $\mathcal{O}(\alpha^2)$ there, and agrees with it for the broad four-pion states. With our form
factors the Born cross sections differ from those of \Phokhara by up to several $10^{-2}$ at the $\omega$ and $\phi$ and
by more for the four-pion states. The ratios to the Born then differ by up to several $10^{-2}$, on the narrow peaks
because the ratio depends on the Born line shape just below $\sqrt s$, and for the four pions because it follows the
energy dependence of the fitted cross section. The radiative corrections are therefore the same in both programs, and
the differences in column (b) come from the hadronic models.
\end{newtext}

\begin{table}[t]
	\centering
	\small
	\setlength{\tabcolsep}{3pt}
	\begin{tabular}{llrrrrrr}
		\toprule
		& & \multicolumn{3}{c}{$\sigma_{\rm Born}$ [nb]} & \multicolumn{3}{c}{$\sigma^{(1)}/\sigma_{\rm Born}$} \\
		\cmidrule(lr){3-5}\cmidrule(lr){6-8}
		final state & $\sqrt s$ [GeV] & \Phokhara & (a) & (b) & \Phokhara & (a) & (b) \\
		\midrule
		$\pi^+\pi^-\pi^0$ & 0.782 & 1552.72(31) & $+0.29(24)$ & $-12.86(59)$ & 0.75356(23) & $+0.44(69)$ & $-1.90(77)$ \\
		$\pi^0\gamma$ &  & 167.2139(58) & $+0.02(7)$ & $-32.31(6)$ & 0.75526(20) & $+0.08(66)$ & $+5.97(67)$ \\
		\addlinespace
		$K_SK_L$ & 1.0195 & 1334.19(11) & $-0.09(22)$ & $+2.22(22)$ & 0.70556(25) & $+0.09(74)$ & $+6.09(60)$ \\
		$K^+K^-$ &  & 2021.08(18) & $-0.15(23)$ & $+24.33(23)$ & 0.70112(31) & $-0.55(65)$ & $-22.59(56)$ \\
		$\eta\gamma$ &  & 54.3944(23) & $-0.06(7)$ & $-36.75(7)$ & 0.702636(78) & $+0.73(63)$ & $+49.50(66)$ \\
		$\pi^+\pi^-\pi^0$ &  & 634.02(15) & $+0.14(27)$ & $-63.30(65)$ & 0.73612(41) & $+0.39(84)$ & $+25.92(99)$ \\
		\addlinespace
		$\pi^+\pi^-2\pi^0$ & 1.5 & 36.167(12) & $+0.38(78)$ & $-169.6(19)$ & 0.96015(56) & $-0.6(22)$ & $+2.3(27)$ \\
		$2\pi^+2\pi^-$ &  & 25.7760(87) & $-1.36(78)$ & $+166.4(29)$ & 0.95447(45) & $+2.5(22)$ & $-15.5(27)$ \\
		\addlinespace
		$\pi^+\pi^-2\pi^0$ & 2.0 & 8.4858(37) & $-0.47(83)$ & $-12.1(23)$ & 1.16459(76) & $-2.4(23)$ & $-31.8(26)$ \\
		$2\pi^+2\pi^-$ &  & 5.4920(17) & $-0.73(77)$ & $+82.2(23)$ & 1.16275(71) & $+2.9(23)$ & $-5.2(26)$ \\
		\bottomrule
	\end{tabular}

	\vspace{3ex}
	\begin{tabular}{llrrrrr}
		\toprule
		& & \multicolumn{3}{c}{$\sigma^{(2)}/\sigma_{\rm Born}$} & \multicolumn{2}{c}{$\sigma^{(\infty)}/\sigma_{\rm Born}$} \\
		\cmidrule(lr){3-5}\cmidrule(lr){6-7}
		final state & $\sqrt s$ [GeV] & \Phokhara & (a) & (b) & (a) & (b) \\
		\midrule
		$\pi^+\pi^-\pi^0$ & 0.782 & 0.78310(27) & $-0.40(64)$ & $-1.48(76)$ & $-2.94(62)$ & $-4.26(75)$ \\
		\addlinespace
		$K_SK_L$ & 1.0195 & 0.74609(16) & $-0.40(61)$ & $+3.26(48)$ & $-4.53(58)$ & $-0.42(46)$ \\
		$K^+K^-$ &  & 0.74300(11) & $-0.09(45)$ & $-13.43(36)$ & $-4.64(43)$ & $-19.17(35)$ \\
		$\pi^+\pi^-\pi^0$ &  & 0.76957(36) & $+0.28(72)$ & $+15.79(90)$ & $-2.69(70)$ & $+14.38(89)$ \\
		\addlinespace
		$\pi^+\pi^-2\pi^0$ & 1.5 & 0.95874(41) & $-2.3(20)$ & $+3.4(26)$ & $-1.4(18)$ & $+3.4(25)$ \\
		$2\pi^+2\pi^-$ &  & 0.95242(47) & $+3.7(20)$ & $-12.7(27)$ & $+3.4(18)$ & $-13.2(26)$ \\
		\addlinespace
		$\pi^+\pi^-2\pi^0$ & 2.0 & 1.15973(75) & $-1.0(21)$ & $-27.3(26)$ & $-2.5(18)$ & $-28.6(25)$ \\
		$2\pi^+2\pi^-$ &  & 1.16016(68) & $+1.0(21)$ & $-6.4(25)$ & $+1.0(18)$ & $-6.3(24)$ \\
		\bottomrule
	\end{tabular}
	\caption{Inclusive initial-state corrections in \Sherpa (\ACRAIC, initial-state mode) and \Phokhara~10, without
		cuts or vacuum polarisation, each normalised to the generator's own Born. \newinline{Each quantity is given
		by its \Phokhara value and by \Sherpa/\Phokhara$\,-\,1$ in units of $10^{-3}$, with \Sherpa run (a) with the hadronic models of
		\Phokhara and (b) with the form factors of \cref{sec:ff}.} For \Sherpa $\sigma^{(1)}$ and $\sigma^{(2)}$ are
		the strict truncations and $\sigma^{(\infty)}$ the resummed result, \newinline{taken relative to the
		next-to-next-to-leading order of \Phokhara.} For \Phokhara \newinline{$\sigma^{(1)}$ and $\sigma^{(2)}$ are} its
		next-to-leading and next-to-next-to-leading order, the latter unavailable for $P\gamma$.}
	\label{tab:qed-phokhara}
\end{table}

\begin{figure}[t]
	\centering
	\includegraphics[width=\textwidth]{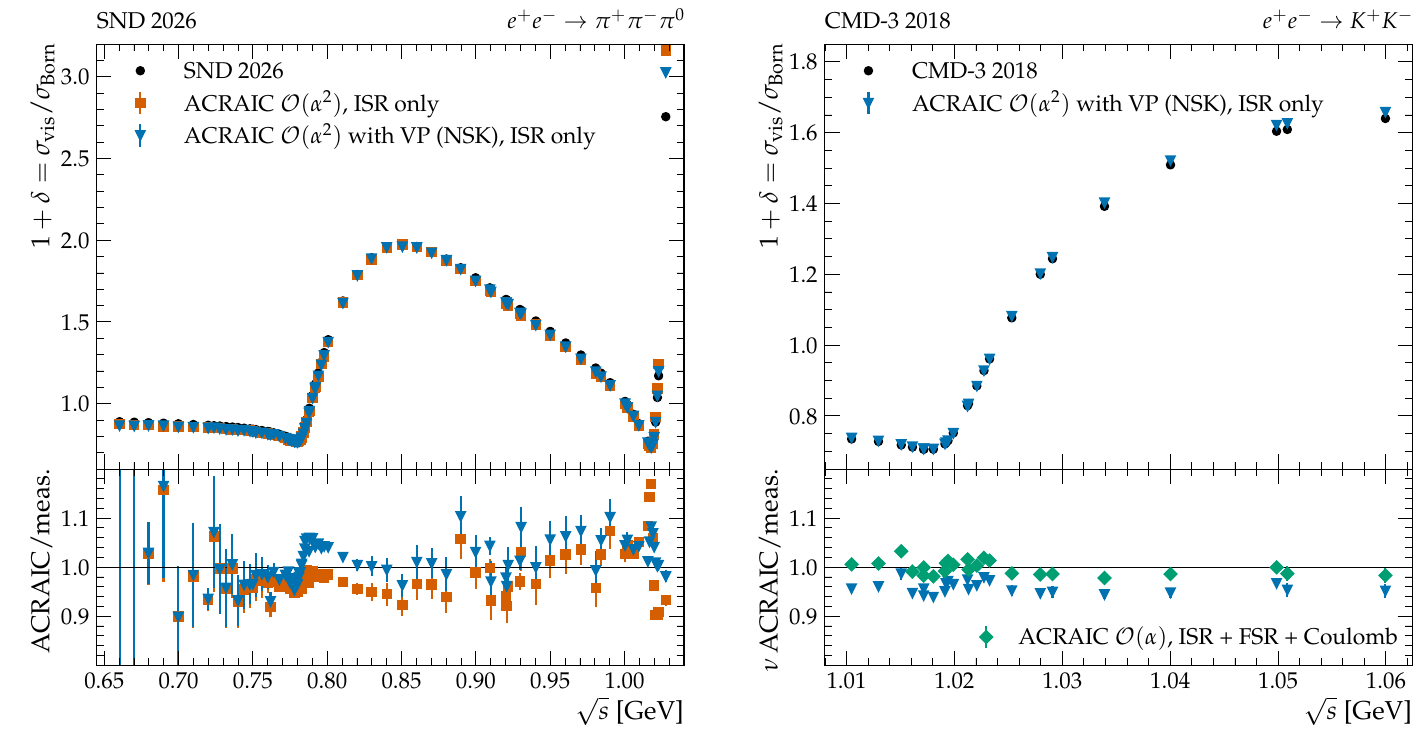}
	\caption{Initial-state radiative factor $1+\delta=\sigma_{\rm vis}/\sigma_{\rm Born}$ for $e^+e^-\to\pi^+\pi^-\pi^0$ against
		SND (left) and \newinline{$e^+e^-\to K^+K^-$} against CMD-3 (right), with the experiments' printed factors and the \ACRAIC
		initial-state cross section over the Born one, with vacuum polarisation\newinline{ (NSK)} \newinline{and, for
		$\pi^+\pi^-\pi^0$, also without}. The lower panels show the \ACRAIC
		visible cross section over the measured one, with the beam energy spread removed\newinline{, and for $K^+K^-$ also
		the \ACRAIC $\mathcal{O}(\alpha)$ cross section with initial- and final-state radiation and the Coulomb factor}\newinline{.
		The $K^+K^-$ ratios are multiplied by the normalisation $\nu$ that the joint kaon fit of \cref{app:kaon-fit} assigns to
		these data}.}
	\label{fig:qed-isr-factor}
\end{figure}

Scan experiments publish the radiative factor $1+\delta=\sigma_{\rm vis}/\sigma_{\rm Born}$ at each energy, computed
with the Kuraev--Fadin radiator~\cite{Kuraev:1985hb} on their fitted Born line shape. \newinline{\Cref{fig:qed-isr-factor}
compares it with the \ACRAIC initial-state cross section over the Born one, without cuts, for $\pi^+\pi^-\pi^0$ of
SND~\cite{SND:2026svo} and $K^+K^-$ of CMD-3~\cite{Kozyrev:2017agm}, and the same comparison for $\pi^+\pi^-\pi^0$ of
CMD-2~\cite{Akhmetshin:2000ca} near the $\omega$ and $K_SK_L$ of CMD-3~\cite{Kozyrev:2016raz} leads to the same
conclusions.} The beam energy spread is left out, as it is a separate factor in the experiments, and the
vacuum polarisation is either off or on in the Born and radiative runs alike\newinline{, from the \newinline{Novosibirsk (NSK)}
compilation~\cite{Ignatov:2008bfz,Ignatov:hvp} that undresses the data of the fits in \cref{sec:ff}}. With the same Born line shape \ACRAIC
reproduces the Kuraev--Fadin integral to a few $10^{-3}$ at every energy of the SND and CMD-3 scans\newinline{ (not shown)}. The remaining
differences come from the Born line shape, since the factor divides by the Born cross section just below $\sqrt s$.
\begin{newtext}
With the vacuum polarisation, which the measured cross sections include, the visible $\pi^+\pi^-\pi^0$ cross section
agrees with SND and CMD-2 to a few $10^{-2}$ away from the $\phi$, where the measured Born differs most from our fitted
one. For both kaon final states the ratio is almost independent of $\sqrt s$. \newinline{The joint kaon fit of
\cref{app:kaon-fit} assigns the CMD-3 data normalisations a few $10^{-2}$ above one, and for $K_SK_L$ the ratio equals the
inverse of that normalisation. For $K^+K^-$ the measured cross section also contains the final-state radiation and the
Coulomb factor, which raise the visible cross section by a few $10^{-2}$. \newinline{The $K^+K^-$ panel of
\cref{fig:qed-isr-factor} therefore multiplies the ratio by the fitted normalisation $\nu$, so that it tests the radiation
alone. With initial-state radiation alone it lies a few $10^{-2}$ below one, and with the final-state radiation and the
Coulomb factor it equals one to $\sim10^{-3}$ on average.}}
\end{newtext}

\begin{figure}[t]
  \centering
  \includegraphics[width=0.6\textwidth]{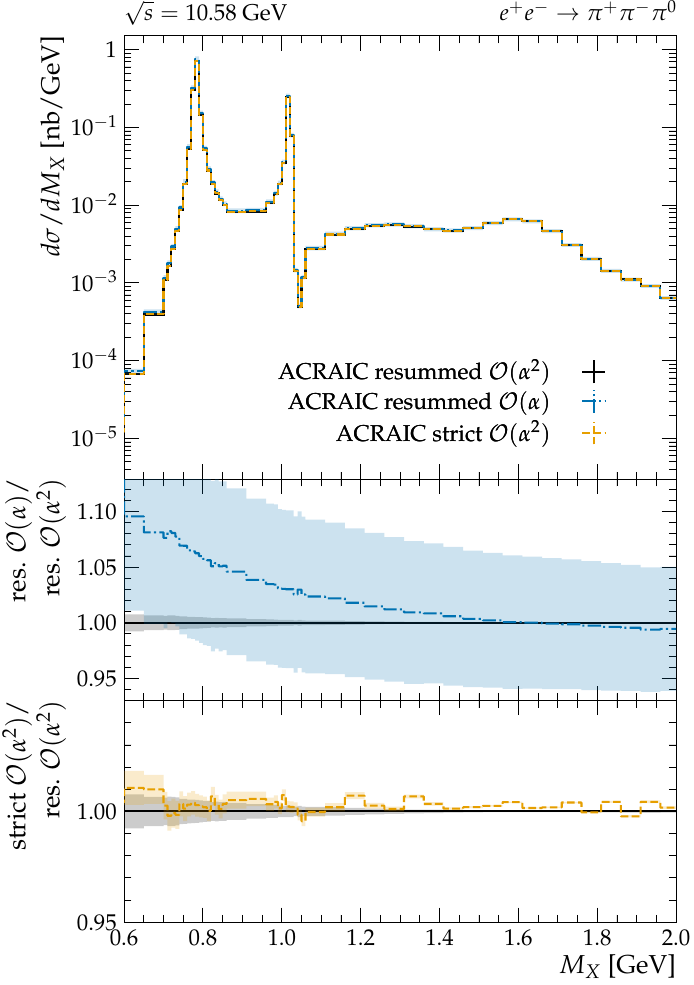}
  \caption{Hadronic mass of $e^+e^-\to\pi^+\pi^-\pi^0$ by radiative return at $\sqrt s=10.58$~GeV\newinline{,}
  untagged, with $\sqrt{s'}\le2$~GeV and initial-state corrections. The ratio panels show the resummed $\mathcal{O}(\alpha)$ over the
  resummed $\mathcal{O}(\alpha^2)$ result, and the strict \newinline{$\mathcal{O}(\alpha^2)$
  truncation} over the resummed result, with theory-nuisance-parameter bands.}
  \label{fig:qed-rr-3pi}
\end{figure}

\newinline{At the $B$ factories $\pi^+\pi^-\pi^0$ is measured by radiative return. \Cref{fig:qed-rr-3pi} shows its hadronic mass at $\sqrt s=10.58$~GeV without a photon tag and with initial-state
corrections. The strict $\mathcal{O}(\alpha^2)$ truncation agrees
with the resummed result to better than $10^{-2}$ over the whole mass range. The resummed $\mathcal{O}(\alpha)$ result departs from the
$\mathcal{O}(\alpha^2)$ one towards low masses, where the photons carry most of the energy, by several
$10^{-2}$ at the $\omega$, and its theory-nuisance-parameter band covers the difference where the cross section
is sizeable. \newinline{The band varies the missing higher orders of a resummed result through nuisance parameters of
natural size~\cite{Price:2026qop}.}}

\label{sec:qed-status}

\Cref{tab:qed-status} lists for every final state the most complete QED corrections in \Sherpa and
the additions within reach. The initial-state correction is \newinline{available} at $\mathcal{O}(\alpha^2)$ for
every final state and is the full QED correction of a neutral one. For a charged channel the
final-state and interference corrections follow from the automated chain of
\cref{sec:qed-pipeline}\newinline{ or, for four pions, from the numerical method of \cref{sec:qed-4pi}}, so most additions are applications rather than new methods.

\begin{table}[t]
	\centering
	\small
	\begin{tabular}{>{\raggedright\arraybackslash}p{0.22\textwidth}>{\raggedright\arraybackslash}p{0.4\textwidth}
		>{\raggedright\arraybackslash}p{0.3\textwidth}}
		\hline
		final state                    & in \Sherpa                                                          & within reach                        \\
		\hline
		$\pi^+\pi^-$, $K^+K^-$         & FSR and IFI $\mathcal{O}(\alpha)$ in \FxsQED or \GVMD\newinline{, and at
		$\mathcal{O}(\alpha^2)$ all but the two-loop virtual: exact one-loop real-virtual and double real emission},
		Sommerfeld Coulomb term                                                                               & \newinline{two-loop FSR and IFI} \\[2pt]
		$\pi^+\pi^-\pi^0$              & \newinline{FSR and IFI $\mathcal{O}(\alpha)$ in \GVMD with the WZW contact and
		photon-pole terms, exact real-virtual from the one-loop $\pi^+\pi^-\pi^0\gamma$ amplitude, Sommerfeld Coulomb
		term}                                                                                                 & \newinline{two-loop FSR and IFI} \\[2pt]
		$\pi^+\pi^-2\pi^0$, $2\pi^+2\pi^-$ & \newinline{FSR and IFI $\mathcal{O}(\alpha)$ in \FxsQED or \GVMD, complete one-loop $4\pi\gamma$ real-virtual,} real FSR & \newinline{loops of the $\omega\pi^0$ chain, radiation from the intermediate $a_1$ and $\rho$} \\[2pt]
		\newinline{$\pi^+\pi^-\gamma$, $\pi^+\pi^-\pi^0\gamma$, $4\pi\gamma$ with a tagged photon} & \newinline{complete
		$\mathcal{O}(\alpha)$ from the one-loop amplitudes of the real-virtual corrections above}             & \newinline{$\mathcal{O}(\alpha^2)$} \\[2pt]
		\newinline{$\pi^0\gamma$, $\eta\gamma$, $\eta'\gamma$, $K_SK_L$} & complete\newinline{, with the QED radiation of
		the decays from {\Photons}++}                                                                         & light pairs from the beams          \\
		\hline
	\end{tabular}
	\caption{QED corrections beyond the initial-state one, which is $\mathcal{O}(\alpha^2)$ for every final
		state. ISR, FSR and IFI are the initial-state, final-state and interference corrections, and
		$\mathcal{O}(\alpha^n)$ is the order of the residuals, with soft and collinear logarithms resummed beyond it.
		\newinline{The radiative final states with a tagged photon have it in the Born, so the real-virtual amplitudes of
		the other rows are their virtual corrections.}}
	\label{tab:qed-status}
\end{table}

\section{Results}
\label{sec:results}

\begin{newtext}
This section applies the corrections of \cref{sec:qed}. It gives the final-state correction to three-pion production
and its contribution to the anomalous magnetic moment of the muon, \newinline{four-pion production by radiative return}
with the complete one-loop corrections, and two processes beyond $e^+e^-$ annihilation that use the same hadronic input.
The vertices and form factors of the model are Feynman rules of the matrix-element generators of \Sherpa and are not
tied to $e^+e^-$ annihilation. Any process that contains them \newinline{is computed} with the same hadronic input and the same QED
corrections. The same holds for the hadron decays of \Sherpa, which turn the \newinline{produced} final states into those
that the experiments select. The last two subsections give one example of each.
\end{newtext}

\subsection{Three pions and the anomalous magnetic moment of the muon}
\label{sec:res-3pi}

\begin{figure}[t]
	\centering
	\includegraphics[width=\textwidth]{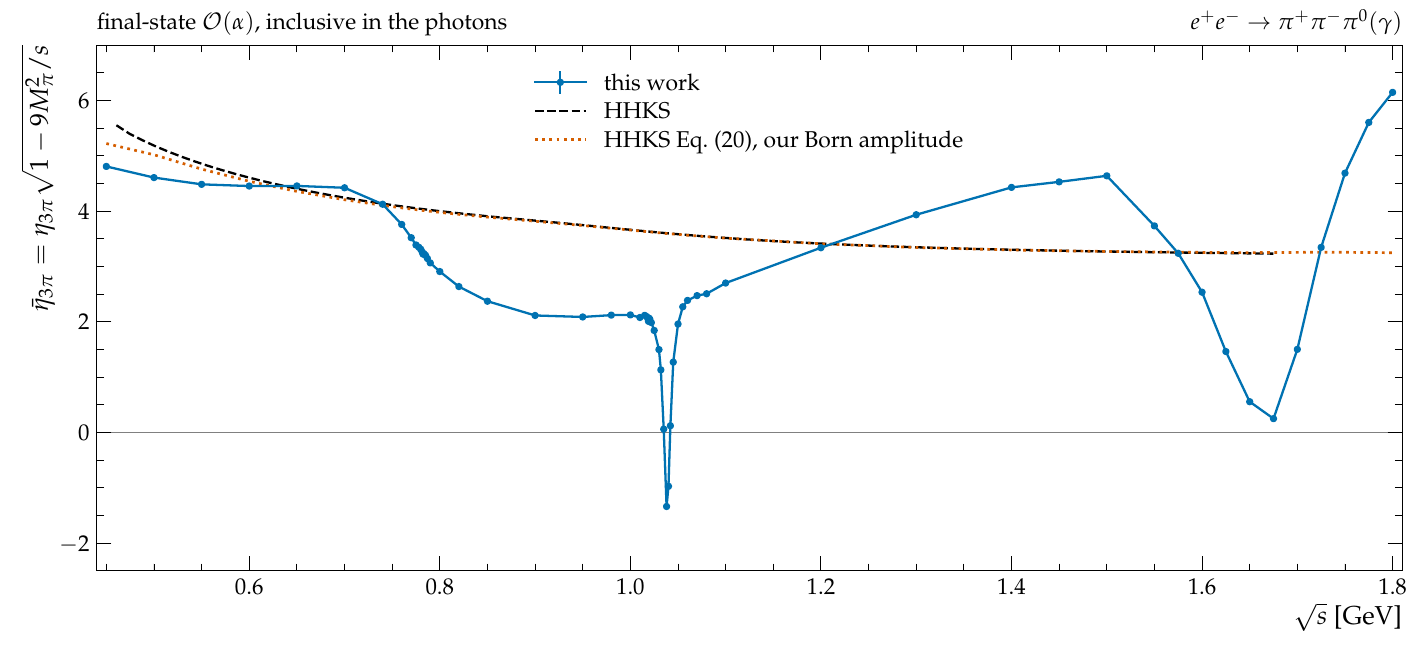}
	\caption{\newinline{Final-state correction $\bar\eta_{3\pi}=\eta_{3\pi}\sqrt{1-9M_\pi^2/s}$ to
		$e^+e^-\to\pi^+\pi^-\pi^0(\gamma)$, inclusive in the photons, at $\mathcal{O}(\alpha)$ with \GVMD loops,
		against Ref.~\cite{Hoferichter:2023bjm} (HHKS).
		The dotted line is Eq.~(20) of Ref.~\cite{Hoferichter:2023bjm} evaluated with our Born amplitude.}}
	\label{fig:qed-3pi-eta}
\end{figure}

\begin{newtext}
\Cref{fig:qed-3pi-eta} shows the final-state correction to the total cross section, inclusive in the photons,
\begin{equation}\label{eq:qed-3pi-eta}
	\sigma(s)=\sigma_0(s)\Big(1+\frac{\alpha}{\pi}\,\eta_{3\pi}(s)\Big)\,,\qquad
	\frac{\alpha}{\pi}\,\eta_{3\pi}=\frac{1}{\sigma_0}\Big[\int\mathrm{d}\Phi_3\,\frac{\mathrm{d}\sigma_0}{\mathrm{d}\Phi_3}
	\big(\delta_{\rm FSR}+\delta_{\rm soft}(\omega_c)\big)+\sigma_{\rm hard}(\omega_c)\Big]\,.
\end{equation}
Here $\delta_{\rm FSR}=2\Re f_1$ is the virtual correction of \cref{sec:qed-3pi}, with \GVMD loops and a photon mass
$\lambda$, and $\delta_{\rm soft}$ the YFS soft factor of the charged pions for photons below $\omega_c$ in the
centre-of-mass frame, with the same $\lambda$. The hard part $\sigma_{\rm hard}$ is the cross section of
$\gamma^*\to\pi^+\pi^-\pi^0\gamma$ with $E_\gamma>\omega_c$ from the final-state tree amplitude of the model, in which
the photon couples through the three-pion current and, in the emission that goes with class F4, through the pion form
factor. The Born and virtual terms are integrated over the Dalitz plot on a grid and the hard emission over the
four-body phase space by sampling. The sum does not depend on $\lambda$ and, for $\omega_c\sim10^{-4}\sqrt s$, not on
$\omega_c$ within its \newinline{integration} error. We evaluate $\eta_{3\pi}$ at energies between the three-pion threshold region
and $1.8$~GeV, densely across the $\omega$ and the $\phi$, and interpolate linearly in $\sqrt s$.

The result follows from the full one-loop amplitude of the
three-pion final state with its hadronic structure, while the estimate of Ref.~\cite{Hoferichter:2023bjm}
applies the correction of a point-like $\pi^+\pi^-$ pair over the Dalitz plot. That estimate
contains the soft and Coulomb terms, which our result reproduces, and the two agree below the $\omega$, where these
terms dominate. \newinline{Between the $\omega$ and $1.2$~GeV our correction lies well below the estimate.} The three-body terms that
the estimate leaves out, above all the rescattering class F4, and the form factors in the loops lower it at the
$\omega$ and $\phi$ and raise it between $1.2$ and $1.5$~GeV\newinline{. Near $1.67$~GeV it falls below the estimate
again, and above $1.75$~GeV it rises above it}.
\begin{newtext}
The sharp drop at $1.04$~GeV lies at the interference minimum of the Born cross section above the $\phi$. It comes
from the rescattering class F4 alone. Its $\gamma^*\to\pi^+\pi^-$ vertex carries the pion form factor, so its
contribution to the cross section is linear in the three-pion amplitude and passes smoothly through the minimum, while
$\sigma_0$ nearly vanishes. The ratio $\eta_{3\pi}$ turns negative there, but the correction to the cross section
stays smooth and of order $10^{-3}$~nb, the cross section stays positive, and the effect on $a_\mu$ is negligible.
With the F4 factor \newinline{of \cref{sec:qed-3pi}} set to one $\eta_{3\pi}$ stays smooth through the minimum. The depth of the drop follows the depth
of the fitted minimum. The shallower minimum near $1.67$~GeV comes from the hard emission. There the Born amplitude
is dominated by its $\rho(1450)\pi$ component, and a hard photon, which lowers the two-pion masses, removes more of it
than of the $\rho(770)\pi$ one. Its depth follows the $\rho(1450)\pi$ share of the fit, which the total cross section
does not determine. A correction built from a point-like pair produces neither structure.
\end{newtext}

The contributions to the anomalous magnetic moment of the muon follow from the dispersion integrals
\begin{equation}\label{eq:qed-3pi-amu-def}
	a_\mu^{3\pi}=\frac{1}{4\pi^3}\int_{s_{\rm th}}^{s_{\rm max}}\mathrm{d}s\,K(s)\,\sigma(s)\,,\qquad
	a_\mu^{\rm FSR}[3\pi]=\frac{\alpha}{4\pi^4}\int_{s_{\rm th}}^{s_{\rm max}}\mathrm{d}s\,K(s)\,\sigma_0(s)\,\eta_{3\pi}(s)\,,
\end{equation}
with the kernel $K(s)=\int_0^1\mathrm{d}x\,x^2(1-x)/[x^2+(1-x)s/m_\mu^2]$, $s_{\rm th}=9M_\pi^2$ and
$s_{\rm max}=(1.8~{\rm GeV})^2$ as in Ref.~\cite{Hoferichter:2023bjm}. \newinline{As there, $\sigma$ is the bare cross
section inclusive of final-state radiation, here the fitted three-pion current of \cref{sec:ff-3pi} without vacuum
polarisation times the final-state radiation factor of the fit, \cref{app:3pi-fit}.} The Born cross section $\sigma_0$ \newinline{in
$a_\mu^{\rm FSR}[3\pi]$} is computed on the Dalitz plot and normalised to the integrated Born cross section of \Sherpa. We find
\begin{equation}\label{eq:qed-3pi-amu}
	a_\mu^{3\pi}\big|_{\le1.8\,{\rm GeV}}=47.40(37)\times10^{-10}\,,\qquad
	a_\mu^{\rm FSR}[3\pi]=\big(0.386(1)(3)^{+0.069}_{-0.125}\big)\times10^{-10}\,,
\end{equation}
where \newinline{the error of $a_\mu^{3\pi}$ follows from the covariance of the fit, and for $a_\mu^{\rm FSR}[3\pi]$} the first error is \newinline{that of the integration, the second that of the fit,} and the \newinline{third} the range of the model choices of \newinline{\cref{sec:qed-3pi}}, the
F4 factor, the seagull form factor and the photon-pole term. The three-pion contribution lies about two
standard deviations above the $45.91(53)\times10^{-10}$ of Ref.~\cite{Hoferichter:2023bjm}. \newinline{\Cref{tab:qed-3pi-amu}
compares the two. Refitted to the data sets of Ref.~\cite{Hoferichter:2023bjm} over their energy range, our current
reproduces their value and its three window contributions well within the errors, so the difference comes from the data
base and not from the model.} Our fit includes the
measurement of Belle~II~\cite{Belle-II:2024msd}, which appeared later and lies above the earlier data. \newinline{On the
same data the treatment of the discrepant measurements alone, with or without scale factors of the errors or with one
normalisation per data set, \newinline{spans more than twice the fit error}. The $\rho$--$\omega$ parts are not
comparable, since our mixing has the narrow-width form of \cref{app:3pi-fit}, while Ref.~\cite{Hoferichter:2023bjm}
uses a dispersive line shape on which this part depends.}

\begin{table}[t]
	\centering
	\begin{tabular}{lccc}
		\hline
		                                              & main fit    & data sets of Ref.~\cite{Hoferichter:2023bjm} & Ref.~\cite{Hoferichter:2023bjm} \\
		\hline
		fitted range [GeV]                            & 0.62--3.0   & 0.62--1.8   & $\le1.8$    \\
		$\chi^2/{\rm ndf}$                            & 604.0/826   & 330.0/358   & 494.7/367   \\
		$a_\mu^{3\pi}$                                & 47.40(37)   & 45.99(38)   & 45.91(53)   \\
		\quad short-distance window                   & 2.590(20)   & 2.519(22)   & 2.51        \\
		\quad intermediate window                     & 18.86(15)   & 18.31(15)   & 18.27       \\
		\quad long-distance window                    & 25.95(21)   & 25.16(21)   & 25.13       \\
		$a_\mu^{\rm FSR}[3\pi]$                       & 0.386(3)    & 0.482(4)    & 0.509(9)    \\
		\newinline{\quad approximation of Ref.~\cite{Hoferichter:2023bjm}} & \newinline{0.499} & & \\
		$a_\mu^{\rho\text{--}\omega}[3\pi]$           & $-0.87(5)$  & $-0.77(44)$ & $-2.68(70)$ \\
		\hline
		$a_\mu^{3\pi}$, no scale factors              &             & 47.03(36)   &             \\
		$a_\mu^{3\pi}$, one normalisation per set     &             & 45.65(41)   &             \\
		\hline
	\end{tabular}
	\caption{\newinline{Three-pion contribution to $a_\mu$ below $1.8$~GeV, in units of $10^{-10}$, from the main fit of
		\cref{app:3pi-fit} and from the same current refitted to the data sets of Ref.~\cite{Hoferichter:2023bjm} over
		their energy range, compared with Ref.~\cite{Hoferichter:2023bjm}. The windows are those of
		Ref.~\cite{RBC:2018dos}. \newinline{The row of the approximation applies it to the Born cross section of the main fit.} The final-state part uses our $\eta_{3\pi}$ for the main fit and that of
		Ref.~\cite{Hoferichter:2023bjm} for the refit, and the $\rho$--$\omega$ part is the change when the mixing is
		switched off. Our errors are those of the fit, and the $\chi^2$ of Ref.~\cite{Hoferichter:2023bjm} is before its
		scale factor. The last two rows treat the errors of the same data differently.}}
	\label{tab:qed-3pi-amu}
\end{table}

The approximation of Ref.~\cite{Hoferichter:2023bjm}, applied to the same Born cross section, gives
\newinline{the larger value of \cref{tab:qed-3pi-amu}, close to the one they quote} on their own Born cross section
\newinline{without $\rho$--$\omega$ mixing, defining each isospin-breaking correction at first order for the comparison
with lattice QCD in the isospin limit. Without the mixing the approximation on our Born cross section moves towards
their value, and the remaining difference reflects the normalisation of the two Born cross sections.} Our result is lower by about a
\newinline{quarter}, and the approximation lies above the whole range of our model choices. The difference sits mostly at the
$\omega$, which dominates both integrals and where our $\eta_{3\pi}$ is lower by a similar fraction. It comes from the
terms beyond the infrared-enhanced ones, which the approximation leaves out by construction. Ref.~\cite{Hoferichter:2023bjm}
\newinline{estimates their size by scaling that for two pions, a few per cent of the final-state contribution, but does
not include it in its error}. For three pions they are several times larger, because the photon couples to the
resonant three-body structure and not to a point-like pion pair. The photon-pole term, absent from the approximation,
lowers our result further and dominates the model range. Relative to $a_\mu^{3\pi}$ the whole difference is of
$\mathcal{O}(10^{-3})$, well inside its present uncertainty, but it shows that the final-state correction for three
pions is not described by its infrared-enhanced part alone.
\end{newtext}

\subsection{Four pions by radiative return}
\label{sec:res-4pi}

\begin{newtext}
At the $B$ factories the four-pion cross sections are measured by radiative return with a tagged photon, and the
process is then $e^+e^-\to4\pi\gamma$ with the photon in the Born. \ACRAIC describes it at $\mathcal{O}(\alpha)$ with
initial- and final-state radiation and the one-loop $4\pi\gamma$ amplitude of \cref{sec:qed-4pi}, with the \GVMD loops
and the current of \cref{app:4pi}. \Cref{fig:qed-4pi} shows the hadronic mass for both charge states at
$\sqrt s=10.58$~GeV. The $\mathcal{O}(\alpha)$ residuals, which contain this one-loop amplitude and a second hard
photon, raise the cross section by a few $10^{-2}$. For $\pi^+\pi^-2\pi^0$ the step is almost independent of
$M_{4\pi}$, while for $2\pi^+2\pi^-$ it grows from $\sim10^{-2}$ below $1.5$~GeV to several $10^{-2}$ at the highest
masses. The theory-nuisance-parameter band of the resummation without the residuals covers the step\newinline{ for
$\pi^+\pi^-2\pi^0$, and for $2\pi^+2\pi^-$ only marginally at the highest masses}, and the band of
the $\mathcal{O}(\alpha)$ result is a few $10^{-3}$, so a measurement at the per-cent level needs the residuals. In
the untagged spectrum at $\sqrt s=1.5$~GeV the step from $\mathcal{O}(\alpha)$ to $\mathcal{O}(\alpha^2)$ is a few
$10^{-4}$, and the complete real-virtual raises the spectrum of hard photons by up to $\sim10^{-3}$ over its
initial-state part\newinline{ (not shown)}.

\begin{figure}[t]
	\centering
	\includegraphics[width=0.49\textwidth]{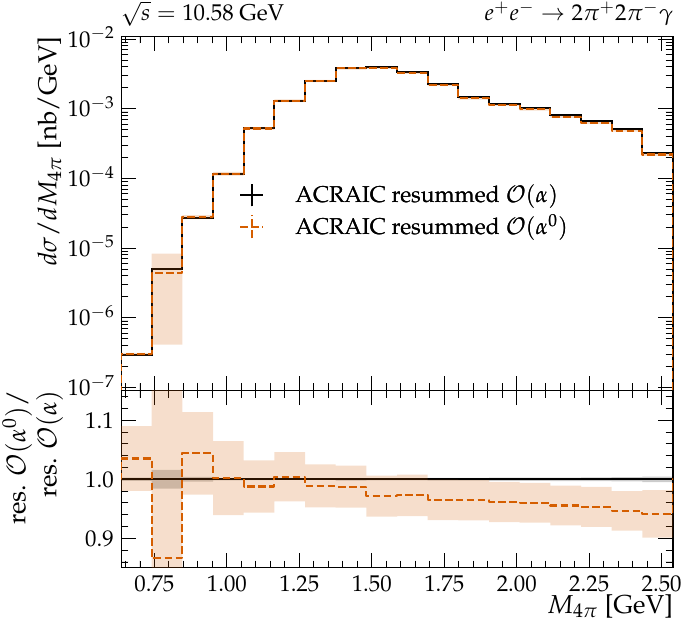}\hfill
	\includegraphics[width=0.49\textwidth]{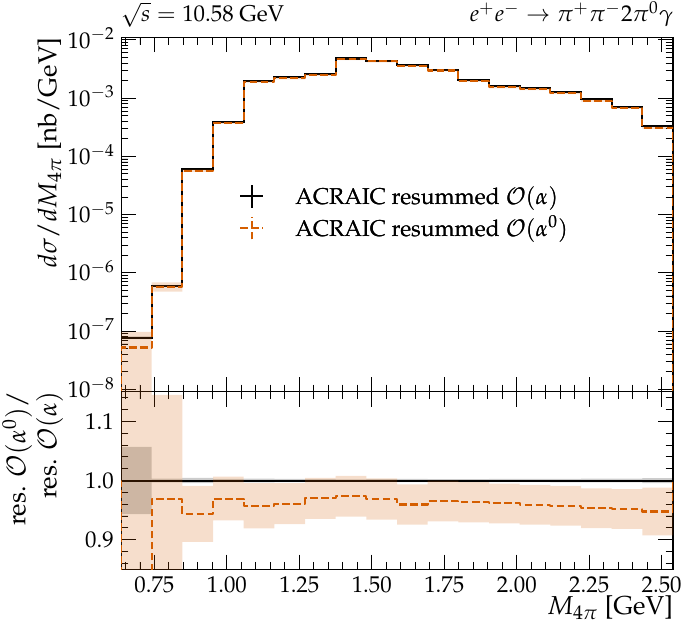}
	\caption{Hadronic mass of $e^+e^-\to2\pi^+2\pi^-\gamma$ (left) and $e^+e^-\to\pi^+\pi^-2\pi^0\gamma$ (right) at
		$\sqrt s=10.58$~GeV with a tagged photon of $E_\gamma>4.99$~GeV at $20^\circ<\theta_\gamma<160^\circ$, at
		$\mathcal{O}(\alpha)$ with initial- and final-state radiation, the one-loop $4\pi\gamma$ amplitude and the \GVMD
		loops. The ratio panels show the resummation without the $\mathcal{O}(\alpha)$ residuals (resummed
		$\mathcal{O}(\alpha^0)$) over the resummed $\mathcal{O}(\alpha)$ result. The bands are the
		theory-nuisance-parameter bands of the two resummed results.}
	\label{fig:qed-4pi}
\end{figure}
\end{newtext}

\begin{figure}[t]
	\centering
	\begin{tikzpicture}[scale=0.65, transform shape]
		\begin{feynman}
			\vertex (mi) at (-2.2, 1.6) {\(\mu^-\)};
			\vertex (a)  at ( 0.0, 1.6);
			\vertex (mo) at ( 2.2, 1.6) {\(\mu^-\)};
			\vertex (ei) at (-2.2,-1.6) {\(e^-\)};
			\vertex (b)  at ( 0.0,-1.6);
			\vertex (eo) at ( 2.2,-1.6) {\(e^-\)};
			\vertex [blob, minimum size=0.9cm] (c) at (0,0) {};
			\vertex (cl) at (-1.2,0) {\(F_{\pi^0\gamma^*\gamma^*}\)};
			\vertex (p) at (2.2,0) {\(\pi^0\)};
			\diagram* {
				(mi) -- [fermion] (a) -- [fermion] (mo),
				(ei) -- [fermion] (b) -- [fermion] (eo),
				(a) -- [photon, edge label=\(\gamma^*\)] (c),
				(b) -- [photon, edge label'=\(\gamma^*\)] (c),
				(c) -- [scalar] (p),
			};
		\end{feynman}
	\end{tikzpicture}
	\hspace{1.5cm}
	\begin{tikzpicture}[scale=0.65, transform shape]
		\begin{feynman}
			\vertex (mi) at (-2.2, 1.6) {\(\mu^-\)};
			\vertex (a)  at ( 0.0, 1.6);
			\vertex (a2) at ( 0.9, 1.6);
			\vertex (mo) at ( 2.2, 1.6) {\(\mu^-\)};
			\vertex (g)  at ( 1.6, 2.7) {\(\gamma\)};
			\vertex (ei) at (-2.2,-1.6) {\(e^-\)};
			\vertex (b)  at ( 0.0,-1.6);
			\vertex (eo) at ( 2.2,-1.6) {\(e^-\)};
			\vertex [blob, minimum size=0.9cm] (c) at (0,0) {};
			\vertex (cl) at (-1.2,0) {\(F_{\pi^0\gamma^*\gamma^*}\)};
			\vertex (p) at (2.2,0) {\(\pi^0\)};
			\diagram* {
				(mi) -- [fermion] (a) -- [fermion] (a2) -- [fermion] (mo),
				(a2) -- [photon] (g),
				(ei) -- [fermion] (b) -- [fermion] (eo),
				(a) -- [photon, edge label=\(\gamma^*\)] (c),
				(b) -- [photon, edge label'=\(\gamma^*\)] (c),
				(c) -- [scalar] (p),
			};
		\end{feynman}
	\end{tikzpicture}
	\caption{\newinline{The pion background $\mu e\to\mu e\,\pi^0$ at MUonE (left), with the pion from the fusion of
		two space-like photons through the transition form factor, and one of the diagrams of
		$\mu e\to\mu e\,\pi^0\gamma$ (right), in which the real photon is emitted from any of the four lepton legs.}}
	\label{fig:other-muone}
\end{figure}
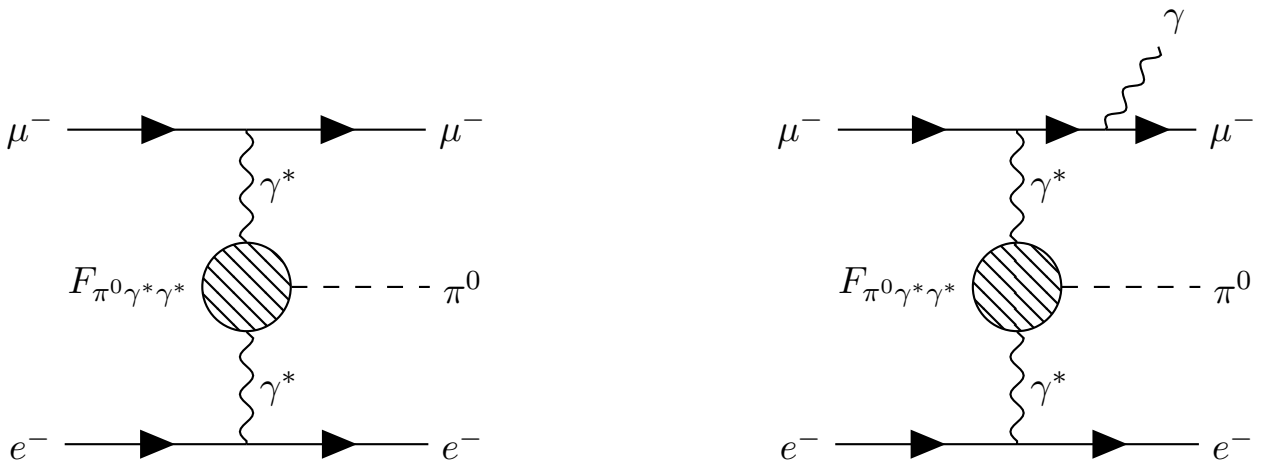

\begin{newtext}

\subsection{Neutral-pion production in muon-electron scattering}
\label{sec:other-muone}

We consider single neutral-pion production in muon-electron scattering,
$\mu e\to\mu e\,\pi^0$, a background to the measurement of the hadronic vacuum polarisation in the space-like region
planned by MUonE~\cite{CarloniCalame:2015obs,MUonE:2016hru}. The pion is produced by the fusion of two space-like
photons, one from each lepton line, through the anomalous $\gamma\gamma\pi^0$ vertex with \newinline{a} transition form factor at two space-like
virtualities, as shown in \cref{fig:other-muone}\newinline{, the resonance-chiral one of Ref.~\cite{Czyz:2017veo} or the
factorised one of \cref{sec:ff-pgamma}}.

\Mesmer has computed this process at tree level with the resonance-chiral transition form factor
of Ref.~\cite{Czyz:2017veo} and found it negligible for MUonE~\cite{Budassi:2022kqs}. \Comix generates it from the vertices
of the model with the full lepton masses, for a muon beam of $150\,$GeV on electrons at rest. With the same form factor
and selections our cross sections agree with those of \Mesmer at the per-mille level in all four selections
of Ref.~\cite{Budassi:2022kqs}. The
factorised vector-meson-dominance form factor of \cref{sec:ff-pgamma} \newinline{gives cross sections within ${\sim}10^{-3}$ of
these}, which measures the model dependence of the doubly space-like form factor in this region.

In \Sherpa the YFS form factor of
\cref{sec:qed} resums the soft photons of the four charged legs, and the hard photon comes from the exact
$\mu e\to\mu e\,\pi^0\gamma$ tree. The one-loop amplitude with the anomalous vertex inside the loop is not available,
so the finite virtual remainder is left out, and its size, of order $\alpha/\pi$, is the uncertainty of the radiative
result. \Cref{tab:other-muone} collects the cross sections. The radiation lowers the pion background by a few
$10^{-2}$, more in the tighter selections, with a shape in the electron angle that is flat within this size, and
leaves it well below the elastic cross section in every selection.
\end{newtext}

\begin{table}[t]
	\centering
	\begin{tabular}{lcccc}
		\hline
		selection        & \Mesmer & \Sherpa      & \Sherpa, VMD & \Sherpa with radiation \\
		\hline
		total            & 6.53589 & 6.5325(33)   & 6.5342(32)   & --                 \\
		basic, $E_e>0.2$ & 2.69836 & 2.6960(13)   & 2.6968(13)   & 2.633(6)           \\
		basic, $E_e>1$   & 1.61597 & 1.6149(8)    & 1.6155(8)    & 1.565(4)           \\
		new physics      & 0.19210 & 0.19222(10)  & 0.19238(10)  & 0.1835(4)          \\
		\hline
	\end{tabular}
	\caption{\newinline{Cross sections in pb of $\mu e\to\mu e\,\pi^0$ for a $150\,$GeV muon beam in the selections
		of Ref.~\cite{Budassi:2022kqs}, with $E_e$ in GeV. \Mesmer and the second and last columns use the transition form factor
		of Ref.~\cite{Czyz:2017veo}, the third the factorised vector-meson-dominance form factor of \cref{sec:ff-pgamma}. The
		last column adds the YFS-resummed radiation of the leptons with the exact one-photon emission.}}
	\label{tab:other-muone}
\end{table}

\subsection{Decays of the pseudoscalar in \texorpdfstring{$e^+e^-\to P\gamma$}{e+e- -> P gamma}}
\label{sec:other-decays}

\begin{figure}[t]
	\centering
	\includegraphics[width=0.49\textwidth]{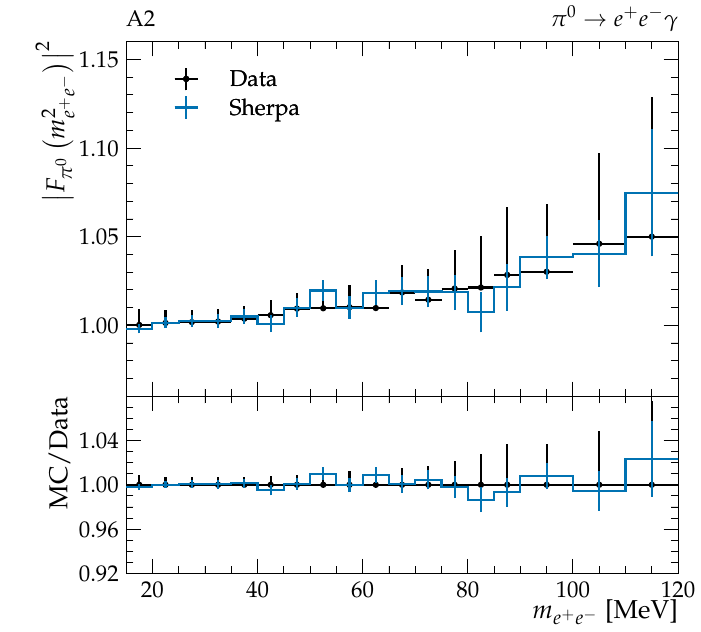}\hfill
	\includegraphics[width=0.49\textwidth]{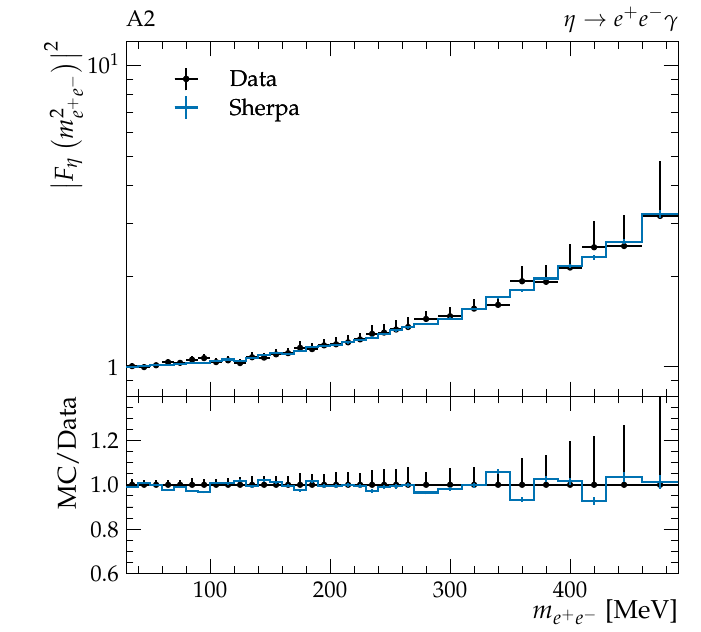}\\[1ex]
	\includegraphics[width=0.49\textwidth]{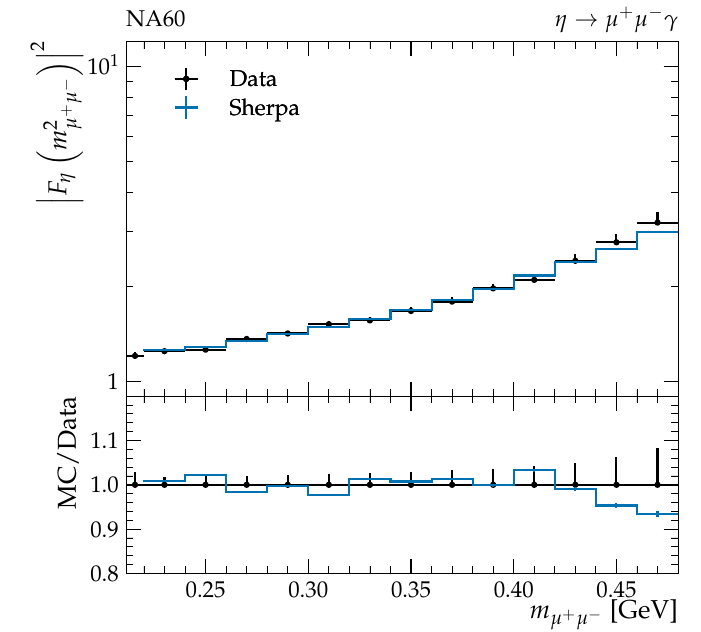}
	\caption{\newinline{Transition form factors from the Dalitz decays of the pseudoscalar in $e^+e^-\to\pi^0\gamma$ at
		$\sqrt{s}=0.782\,$GeV and $e^+e^-\to\eta\gamma$ at $\sqrt{s}=1.0195\,$GeV, with initial-state radiation and without
		QED radiation in the decays, compared with the measurements of $\pi^0\to\gamma e^+e^-$ (A2~\cite{A2:2016sjm}, top
		left), $\eta\to\gamma e^+e^-$ (A2~\cite{Adlarson:2016hpp}, top right) and $\eta\to\gamma\mu^+\mu^-$
		(NA60~\cite{NA60:2016nad}, bottom). The \Hadrons channels with Dalitz decays are treated together with the
		two-photon decay, whose rate normalises the form factors.}}
	\label{fig:pgamma-decay-tff}
\end{figure}

\begin{figure}[t]
	\centering
	\includegraphics[width=0.49\textwidth]{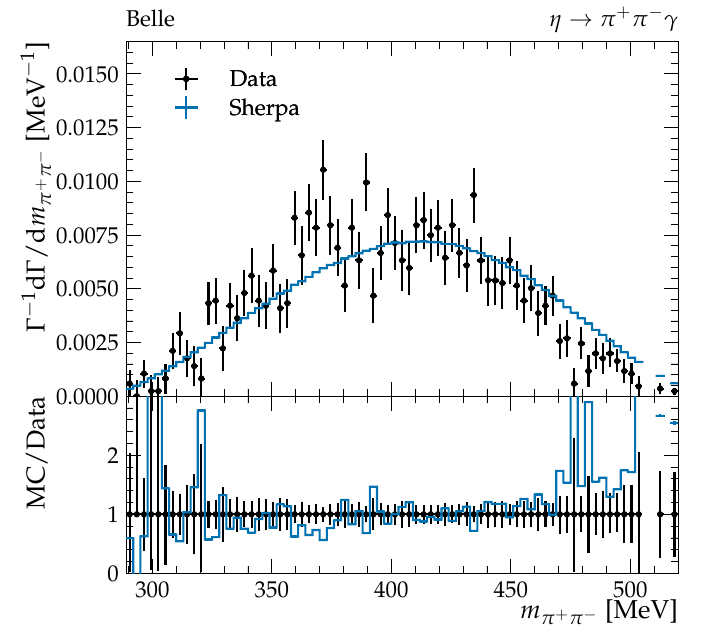}\\[1ex]
	\includegraphics[width=0.49\textwidth]{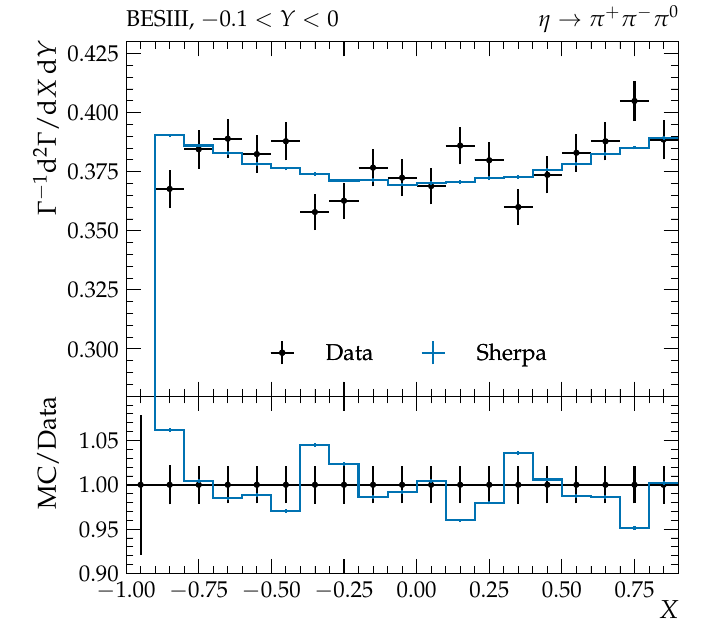}\hfill
	\includegraphics[width=0.49\textwidth]{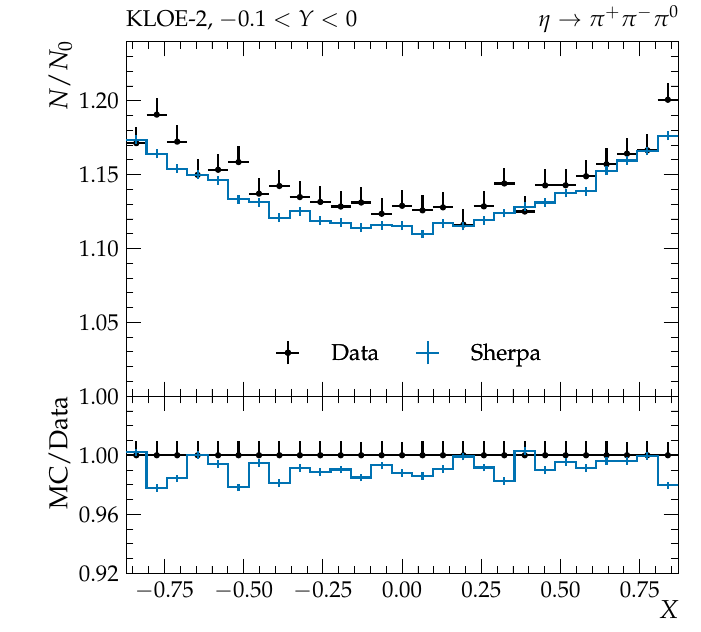}
	\caption{\newinline{Hadronic decays of the $\eta$ in $e^+e^-\to\eta\gamma$ at $\sqrt{s}=1.0195\,$GeV, with
		initial-state radiation and without QED radiation in the decays, compared with the measurements. Top: the
		$\pi^+\pi^-$ mass in $\eta\to\pi^+\pi^-\gamma$ (Belle~\cite{Belle:2016uaq}). Bottom: slices of the
		$\eta\to\pi^+\pi^-\pi^0$ Dalitz plot in $X$ at $-0.1<Y<0$ (BESIII~\cite{BESIII:2023edk}, left, and
		KLOE-2~\cite{KLOE-2:2016zfv}, right).}}
	\label{fig:pgamma-decay-had}
\end{figure}

\begin{figure}[t]
	\centering
	\includegraphics[width=\textwidth]{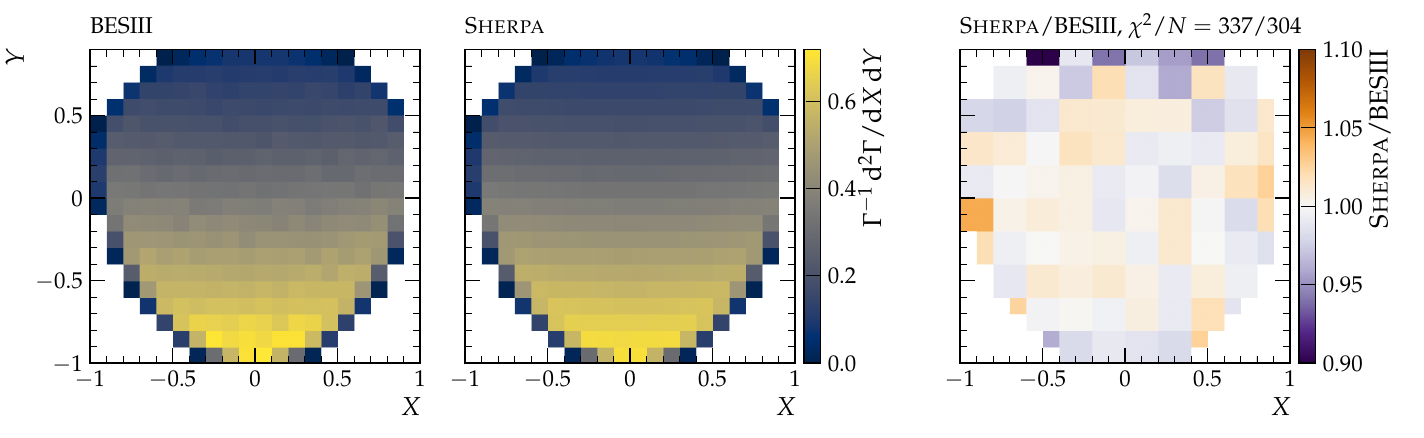}
	\caption{\newinline{The $\eta\to\pi^+\pi^-\pi^0$ Dalitz plot from $e^+e^-\to\eta\gamma$ at $\sqrt{s}=1.0195\,$GeV,
		in the bins of the $19$ slices in $Y$ of BESIII~\cite{BESIII:2023edk}. Left: the measurement. Middle: the predicted
		density on the same scale. Right: their ratio in cells of twice the size in $X$ and $Y$, with the $\chi^2$ of the
		measurement over the bins of the left panel. Cells at the edge of the phase space whose ratio has an error above
		ten per cent are grey.}}
	\label{fig:pgamma-dalitz2d}
\end{figure}

\begin{newtext}
With the hadron decays of \Sherpa switched on, the pseudoscalar of $e^+e^-\to P\gamma$ decays together with the
initial-state radiation. For the $\pi^0$ and the $\eta$ the decays use measured models in {\Hadrons}++. The
$\eta\to\pi^+\pi^-\pi^0$ decay follows the Dalitz-plot density of KLOE-2~\cite{KLOE-2:2016zfv}. The Dalitz decays
$P\to\gamma\ell^+\ell^-$ use the amplitude of~\cite{Kroll:1955zu} with a single-pole transition form factor, with the
slopes measured for the $\eta$~\cite{Adlarson:2016hpp,NA60:2016nad} and the average slope of the
$\pi^0$~\cite{ParticleDataGroup:2024cfk}. The $\eta\to\pi^+\pi^-\gamma$ amplitude is the product of a linear polynomial
and the vector form factor of the pion~\cite{Stollenwerk:2011zz}, with the slope measured by KLOE~\cite{KLOE:2012rfx}.

\Cref{fig:pgamma-decay-tff,fig:pgamma-decay-had} compare the decay distributions of $e^+e^-\to\pi^0\gamma$ at the
$\omega$ peak and of $e^+e^-\to\eta\gamma$ at the $\phi$ peak, with initial-state radiation, with the measurements of the
decays through their \Rivet analyses~\cite{Bierlich:2024vqo}. Here the decays carry no QED radiation from
{\Photons}++~\cite{Schonherr:2008av}, since the measurements are corrected for it. The transition form factor of the
$\pi^0$ measured by A2~\cite{A2:2016sjm} is described within its errors. The analyses of the Dalitz decays divide the spectrum by the two-photon rate.
\newinline{As the measurements fix $F(0)=1$, the predicted spectra are normalised with the ratio of the Dalitz and
two-photon widths that the form factor of the decay implies, from which the rounded branching fractions of \Hadrons
differ by a few $10^{-2}$ for the $\eta$. The A2 form factor of the $\eta$ is then reproduced within its errors.}
For $\eta\to\gamma\mu^+\mu^-$ the predicted spectrum is the single pole fitted by NA60\newinline{, which agrees with the
data except at the largest masses, where} the extracted points rise faster than it.

The $\eta\to\pi^+\pi^-\gamma$ spectrum of Belle~\cite{Belle:2016uaq} and the $\eta\to\pi^+\pi^-\pi^0$ Dalitz plot of
BESIII~\cite{BESIII:2023edk} are described within their errors. \Cref{fig:pgamma-dalitz2d} shows the whole Dalitz plot
of BESIII, assembled from its slices in $Y$. It agrees with the predicted density over the whole plot, with a
$\chi^2$ per bin close to one and deviations that show no structure along $X$ or $Y$. \newinline{The Dalitz plot of KLOE-2 is normalised to its central bin, and with that normalisation it is described to
${\sim}10^{-2}$, within the errors of most points.}
\end{newtext}

\FloatBarrier
\section{Summary}
\label{sec:summary}

\begin{newtext}
We have extended \Sherpa to the exclusive production of light mesons in electron-positron annihilation, for hadronic masses up to a few GeV, reached directly in energy scans or by radiative return at higher energies.
Pion and kaon pairs, three and four pions, $\eta\pi^+\pi^-$ and a neutral pseudoscalar with a photon each come with a hadronic current or form factor fitted to the available data, \cref{app:fits}.
QED radiation is resummed at the amplitude level with \ACRAIC and matched to the one-loop corrections.
Corrections due to initial-state radiation are available at $\mathcal{O}(\alpha^2)$ for every meson final state.
It agrees with \Phokhara wherever the two generators share the hadronic input, and with the radiative factors of the scan experiments once the Born line shapes and the normalisations of the data agree.

For three pions we computed the complete one-loop final-state and interference corrections from the gauged Wess--Zumino--Witten Lagrangian with form factors in the loops.
The classes that also appear for a pion pair add up to its ultraviolet-finite correction, the rescattering class carries the remaining pole, and the pion form factor in the loop removes it.
Between the $\omega$ pole and $1.2$~GeV the final-state correction lies well below the infrared-enhanced approximation, and its contribution to the anomalous magnetic moment of the muon is lower by about a quarter.
This difference is small compared with the present uncertainty of the three-pion contribution.
Its value obtained from our fit lies about two standard deviations above the earlier evaluation because of the additional data it includes and their treatment.
For four pions produced by radiative return with a tagged photon, the $\mathcal{O}(\alpha)$ residuals with the complete one-loop amplitude raise the cross section by a few per cent.

Since the vertices and form factors are Feynman rules of the matrix-element generators, processes beyond $e^+e^-$ annihilation come with the same hadronic input.
For the neutral-pion background of MUonE in muon-electron scattering, \Sherpa reproduces \Mesmer at the per-mille level when using the same transition form factor.
The factorised form factor of this paper changes the cross section by ${\sim}10^{-3}$, and the radiation of the leptons lowers it by a few $10^{-2}$.
The hadron decays of \Sherpa turn the produced pseudoscalars into the final states that the experiments select, and the predicted Dalitz-decay spectra and three-pion Dalitz plots agree with the measurements.

The additions within reach, listed in \cref{tab:qed-status}, are the two-loop final-state and interference corrections for pion pairs and three pions, and the next order for final states with a tagged photon.
\end{newtext}

\acknowledgments
\begin{newtext}
The work of A.P.\ is supported by grant No.\ 2023/50/A/ST2/00224 of the National Science Centre (NCN), Poland.
We gratefully acknowledge Polish high-performance computing infrastructure PLGrid (HPC Center: ACK Cyfronet AGH) for
providing computer facilities and support within computational grant no.\ PLG/2026/019132.

The work of C.E. and F.K. is supported by STFC under grant agreement ST/P006744/1.
\end{newtext}

\appendix
\providecommand{\sla}[1]{\mathord{\hbox{\ooalign{$#1$\cr\hidewidth$/$\hidewidth\cr}}}}

\section{One-loop corrections to $e^+e^-\to\pi^+\pi^-\pi^0$}
\label{app:3pi}

\newinline{All expressions of this appendix are taken directly from the \Mathematica output of the chain of
\cref{sec:qed-pipeline}.} For $e^-(p_1)\,e^+(p_2)\to\pi^+(p_+)\,\pi^-(p_-)\,\pi^0(p_0)$, with $q=p_1+p_2$, $s=q^2$ and
$s_{ij}=(p_i+p_j)^2$, the Born amplitude of point-like pions is
\begin{equation}\label{eq:app-born}
	\mathcal{M}_0=\frac{eg}{s}\,\bar v(p_2)\gamma_\mu u(p_1)\,E^\mu\,,\qquad
	\sum_{\rm spins}|\mathcal{M}_0|^2=\frac{e^2g^2}{s^2}\,T_0\,,
\end{equation}
with $T_0=\mathrm{Tr}[(\sla{p}_2-m_e)\sla{E}(\sla{p}_1+m_e)\sla{E}]
=4[2(p_1\cdot E)(p_2\cdot E)-E^2(p_1\cdot p_2+m_e^2)]$. The model replaces $g$ by $g\,F_3$, with
$F_3(q^2)$ the current of \cref{sec:ff-3pi} in units of $g$ at photon virtuality $q^2$ and at the
two-pion invariants of \newinline{the final state}. The integrals $A_0$, $B_0$, $C$, $D$ and their tensor coefficients
are normalised as in \LoopTools~\cite{Hahn:1998yk} and \Collier~\cite{Denner:2016kdg},
$\int_\ell=\mu^{4-D}/(i\pi^{D/2}r_\Gamma)\int\mathrm{d}^D\ell$, with the arguments in their order and
the coefficients of Refs.~\cite{Passarino:1978jh,Denner:1991kt}, so that a loop with two powers of $e$
carries $\alpha/4\pi$. We use the 't~Hooft--Veltman (HV) scheme~\cite{tHooft:1972tcz} with the poles
$\Delta_{\rm UV}$ and $\Delta_{\rm IR}$ and finite parts at $\Delta_{\rm UV}=\Delta_{\rm IR}=0$ and
scale $\mu$, where a photon mass $\lambda$ replaces $\Delta_{\rm IR}$ by $\ln(\lambda^2/\mu^2)$.

\subsection*{Final state}
\label{app:3pi-fsr}

With a loop photon of complex squared mass $L$ in Feynman gauge, each class of
\cref{fig:qed-3pi-fsr}, with its charge conjugate and with F1 the field renormalisation of both
charged pions, is $(\alpha/4\pi)K_{Fc}(L)\,gE^\mu$ with
\begin{align}\label{eq:app-kernels}
	K_{F1}&=2B_0(m_\pi^2,L,m_\pi^2)+(4m_\pi^2-L)\,B_0'(m_\pi^2,L,m_\pi^2)\,,\nonumber\\
	K_{F2}&=\frac{A_0(L)-A_0(m_\pi^2)}{m_\pi^2}+\Big(2-\frac{L}{m_\pi^2}\Big)B_0(m_\pi^2,L,m_\pi^2)\nonumber\\
	&\quad+(4m_\pi^2-2s_{+-}-L)\,(C_0+2C_1)(s_{+-},m_\pi^2,m_\pi^2,m_\pi^2,m_\pi^2,L)\,,\nonumber\\
	K_{F3}&=-\frac{A_0(L)-A_0(m_\pi^2)}{m_\pi^2}-\Big(4-\frac{L}{m_\pi^2}\Big)B_0(m_\pi^2,L,m_\pi^2)\,,
\end{align}
\newinline{and $K_{F4}$ of \cref{eq:qed-3pi-kf4}}, with the photon as the last propagator of the $C$ functions. The first
three add up to the pion-pair kernel \newinline{of \cref{eq:qed-3pi-kpp}}.

In the \GVMD form the photon carries the form factors $F_A$ and $F_B$ of the vertices it joins, written
as in \cref{eq:qed-poles}. By partial fractions a kernel becomes
\begin{align}\label{eq:app-dress}
	\mathcal{D}_{AB}[K]&=c_{0,A}c_{0,B}K(0)+c_{0,A}\sum_wc_{B,w}\big[K(0)-K(L_{B,w})\big]\nonumber\\
	&\quad+c_{0,B}\sum_vc_{A,v}\big[K(0)-K(L_{A,v})\big]+\sum_{v,w}c_{A,v}c_{B,w}\,\mathcal{D}(L_{A,v},L_{B,w})\,,
\end{align}
\begin{equation}\label{eq:app-dpair}
	\mathcal{D}(L_1,L_2)=K(0)+\frac{L_2K(L_1)-L_1K(L_2)}{L_1-L_2}\,,\qquad
	\mathcal{D}(L,L)=K(0)-K(L)+L\,K'(L)\,,
\end{equation}
with $K'=\mathrm{d}K/\mathrm{d}L$.

\subsection*{Initial-final interference}
\label{app:3pi-ifi}

The tree amplitude of $\gamma^*(\ell_1,\alpha)\,\gamma^*(\ell_2,\beta)\to\pi^+\pi^-\pi^0$ with incoming
photons, $\ell_1+\ell_2=q$, is $eg\sum_dh^{(d)}_{\alpha\beta}$ with
\begin{align}\label{eq:app-h}
	h^{(1)}_{\alpha\beta}&=\frac{\epsilon_\alpha(p_+-\ell_2,p_-,p_0)\,(2p_+-\ell_2)_\beta}{(p_+-\ell_2)^2-m_\pi^2}\,,&
	h^{(2)}_{\alpha\beta}&=-\frac{\epsilon_\alpha(p_+,p_--\ell_2,p_0)\,(2p_--\ell_2)_\beta}{(p_--\ell_2)^2-m_\pi^2}\,,\nonumber\\
	h^{(3)}_{\alpha\beta}&=\frac{\epsilon_\beta(p_+-\ell_1,p_-,p_0)\,(2p_+-\ell_1)_\alpha}{(p_+-\ell_1)^2-m_\pi^2}\,,&
	h^{(4)}_{\alpha\beta}&=-\frac{\epsilon_\beta(p_+,p_--\ell_1,p_0)\,(2p_--\ell_1)_\alpha}{(p_--\ell_1)^2-m_\pi^2}\,,\nonumber\\
	h^{(5)}_{\alpha\beta}&=-\epsilon_{\alpha\beta\rho\sigma}(\ell_1-\ell_2)^\rho p_0^\sigma\,.
\end{align}
With $\ell_1=\ell$ next to $u(p_1)$ and $\ell_2=q-\ell$, relative to the dressed Born $F_3(s)\mathcal{M}_0$,
\begin{align}\label{eq:app-difi}
	\delta_{\rm IFI}&=-\frac{\alpha}{2\pi}\,\frac{s}{T_0}\,\Re\frac{1}{F_3(s)}\int_\ell
	\frac{\mathrm{Tr}\big[(\sla{p}_2-m_e)\gamma^\beta(\sla{p}_1-\sla{\ell}+m_e)\gamma^\alpha(\sla{p}_1+m_e)\sla{E}\big]}{(p_1-\ell)^2-m_e^2}
	\sum_{d=1}^5G_d\,h^{(d)}_{\alpha\beta}\,,\nonumber\\
	G_{1,2}&=\frac{F_3(\ell_1^2)\,F_\pi(\ell_2^2)}{\ell_1^2\,\ell_2^2}\,,\quad
	G_{3,4}=\frac{F_\pi(\ell_1^2)\,F_3(\ell_2^2)}{\ell_1^2\,\ell_2^2}\,,\quad
	G_5=\frac{G_1+G_3}{2}\,,
\end{align}
so each photon carries the form factor of the vertex it ends on, with
$F(\ell^2)/\ell^2=F(0)/\ell^2-\sum_vc_v/(\ell^2-L_v)$ and $F_\pi(0)=1$.

\section{Fits of the hadronic currents}
\label{app:fits}

The parameters of the currents of \cref{sec:ff} are fitted to the measured cross sections.
\Cref{app:fits-method} describes what the fits have in common, and the following subsections give, for each final state, the parameters, the data and their treatment, and the results.
\Cref{tab:fits-overview} summarises the fits.

\begin{table}[t]
	\centering
	\renewcommand{\arraystretch}{1.25}
	\begin{tabular}{l l r r r r}
		\hline
		Final state                       & Range [GeV] & Data sets & Points & Parameters & $\chi^2/n_\mathrm{dof}$ \\
		\hline
		$K^+K^-$, $K_SK_L$                & 0.99--3.0   & 19        & 561    & 34         & $880.6/535$ \\
		$\pi^+\pi^-\pi^0$                 & 0.62--3.0   & 14        & 858    & 32         & $604.0/826$ \\
		$2\pi^+2\pi^-$, $\pi^+\pi^-2\pi^0$ & 0.6--2.5    & 8         & 307    & 19         & $553.1/288$ \\
		$\eta\pi^+\pi^-$                  & 1.0--3.0    & 5         & 168    & 16         & $166.3/156$ \\
		$\pi^0\gamma$                     & 0.6--2.0    & 4         & 124    & 14         & $129.1/110$ \\
		$\eta\gamma$                      & 0.6--2.0    & 9         & 209    & 14         & $379.9/195$ \\
		\hline
	\end{tabular}
	\caption{The fits of this appendix: energy range, number of data sets, points and parameters, and $\chi^2$.
	The parameters do not include the normalisations of the data sets, which are balanced by their constraints, \cref{eq:app-chi2}. For the three-pion current they include the four parameters of the energy calibration.
	For the kaons and $\eta\pi^+\pi^-$, $n_\mathrm{dof}$ counts the priors on masses and widths as measurements.}
	\label{tab:fits-overview}
\end{table}

\subsection{Method}
\label{app:fits-method}

The measured cross sections have the initial-state radiation removed and, depending on the measurement, include the vacuum polarisation and the final-state radiation.
The fits compare the Born cross section of the model, computed with $\alpha(0)$, with each measurement in that measurement's own convention.
The model is multiplied by $1/|1-\Delta\alpha(s)|^2$, with the complex $\Delta\alpha$ of the Novosibirsk compilation (NSK, v2.9)~\cite{Ignatov:2008bfz,Ignatov:hvp} used in Ref.~\cite{Aliberti:2024fpq}, for every measurement that includes the vacuum polarisation, and is compared directly with those that quote the bare cross section.
Where the measured cross sections include final-state radiation, the model includes it as well, as described for each final state.
The model is averaged over the bins of the radiative-return measurements and, for the energy scans that are not corrected for it, over the beam-energy spread.
The fitted form factors are therefore bare, and the vacuum polarisation and the QED corrections of \cref{sec:qed} enter only once, in the simulation.

Except for the three-pion current, whose more detailed treatment of the uncertainties is described in \cref{app:3pi-fit}, the fits minimise
\begin{equation}\label{eq:app-chi2}
	\chi^2=\sum_k\left[\sum_{i\in k}\left(\frac{y_i-\nu_k\,m_i}{\sigma_i}\right)^2+\left(\frac{\nu_k-1}{\delta\nu_k}\right)^2\right]+\sum_j\left(\frac{p_j-\bar p_j}{\delta p_j}\right)^2\,,
\end{equation}
where $y_i$ are the measured cross sections of data set $k$ with their statistical errors $\sigma_i$ and $m_i$ is the model in the convention of the set.
Each set has one normalisation $\nu_k$, constrained by a Gaussian of width $\delta\nu_k$ that stands for its systematic error.
Where the masses and widths $p_j$ of established excited states are fitted, they are constrained by Gaussian priors with the averages $\bar p_j$ and errors $\delta p_j$ of the PDG~\cite{ParticleDataGroup:2024cfk}, \cref{tab:fits-priors}.
Additional states that the data require, like $\omega_x$ and $\omega_y$ in the three-pion current, have free masses and widths. They parametrise the cross sections and are not resonance determinations.
Each normalisation is balanced by its constraint, and $n_\mathrm{dof}$ is the number of points and prior terms minus the number of the other parameters.

\begin{table}[t]
	\centering
	\renewcommand{\arraystretch}{1.25}
	\begin{tabular}{l r r l}
		\hline
		State          & $M$ [MeV]        & $\Gamma$ [MeV]    & Fits \\
		\hline
		$\rho(1450)$   & $1465\,\pm\,25$  & $400\,\pm\,60$    & kaons, $\eta\pi^+\pi^-$ \\
		$\rho(1700)$   & $1720\,\pm\,20$  & $250\,\pm\,100$   & $\eta\pi^+\pi^-$ \\
		$\omega(1420)$ & $1410\,\pm\,60$  & $290\,\pm\,190$   & kaons \\
		$\omega(1650)$ & $1670\,\pm\,30$  & $315\,\pm\,35$    & kaons \\
		$\phi(1680)$   & $1680\,\pm\,20$  & $150\,\pm\,50$    & kaons \\
		\hline
	\end{tabular}
	\caption{Priors on the masses and widths of the excited states: the averages of the PDG~\cite{ParticleDataGroup:2024cfk}.}
	\label{tab:fits-priors}
\end{table}

\subsection{Kaon form factors}
\label{app:kaon-fit}
\label{app:neutral-fit-kskl}

\subsubsection*{The form factors}

The fit determines $F_{K^+}$ and $F_{K^0}$ together, in the form of \cref{eq:ff-kaon} with complex couplings $a_V$ and \newinline{one more} excited state in each family, $\rho'''$, $\omega'''$ and $\phi''$, near $2.2$~GeV.
The $\rho$ and $\phi$ states have the $P$-wave line shape
\begin{equation}\label{eq:app-kaon-pwave}
	\mathrm{BW}^P_V(s)=\frac{M_V^2}{M_V^2-s-iM_V\Gamma_V(s)}\,,\qquad
	\Gamma_V(s)=\Gamma_V\,\frac{M_V}{\sqrt{s}}\left(\frac{s-s_V}{M_V^2-s_V}\right)^{3/2}\theta(s-s_V)\,,
\end{equation}
with $s_V=4m_\pi^2$ for the $\rho$ states and $s_V=4m_K^2$, with the mass of the kaons produced, for the $\phi$ states.
The $\omega$ states have the constant width of \cref{eq:ff-bw}.
The factor $\eta_\phi$ multiplies the coupling of the $\phi$ in $F_{K^0}$ at all energies.
The couplings of $\rho$ and $\omega$ follow from $F_{K^+}(0)=1$ and $F_{K^0}(0)=0$, with every line shape at $s=0$,
\begin{equation}\label{eq:app-kaon-norm}
	\begin{aligned}
		\frac12\,S_\rho(0)+\frac16\,S_\omega(0)+\frac13\,S_\phi(0)                                                           & =1\,, \\
		-\frac12\,S_\rho(0)+\frac16\,S_\omega(0)+\frac13\,S_\phi(0)+\frac13\,(\eta_\phi-1)\,a_\phi\,\mathrm{BW}_\phi(0) & =0\,.
	\end{aligned}
\end{equation}
The $P$-wave line shapes are one at $s=0$, but the constant width leaves $\mathrm{BW}_V(0)=1/(1-i\Gamma_V/M_V)$ for the $\omega$ states.
Imposed on the sums of the couplings alone, as in Ref.~\cite{Bruch:2004py}, the conditions would leave $F_{K^+}(0)$ off by $2\%$ with the broad excited $\omega$ states of this fit.

The fit determines the mass, width and real coupling of the $\phi$, and $\eta_\phi$. \newinline{It also determines} the complex couplings of the excited states, the masses and widths of $\rho'$, $\omega'$, $\omega''$ and $\phi'$, with the priors of \cref{tab:fits-priors}, and the masses and widths of $\rho'''$, $\omega'''$ and $\phi''$ without priors, $34$ parameters in all.
The masses and widths of $\rho$ and $\omega$ are those of the PDG~\cite{ParticleDataGroup:2024cfk}\newinline{, for the
$\rho$ the mass of the neutral state from $e^+e^-$ and the width of the charged state from $\tau$ decays and $e^+e^-$}.
Those of the $\rho''$ are fixed at the PDG values as well: its coupling is small, and when they are free its width moves to the lower limit of $100$~MeV.

\subsubsection*{Data and conventions}

\begin{table}[t]
	\centering
	\renewcommand{\arraystretch}{1.25}
	\begin{tabular}{l r r r r}
		\hline
		State                   & $M$ [MeV]              & $\Gamma$ [MeV]       & $|a_V|$                & $\arg a_V$ [rad]      \\
		\hline
		$\rho$                  & $775.26$               & $149.1$              & $1.0525$               & $-0.113$              \\
		$\rho'$                 & $1472\,\pm\,17$        & $438\,\pm\,30$       & $0.144\,\pm\,0.010$    & $2.048\,\pm\,0.070$   \\
		$\rho''$                & $1720$                 & $250$                & $0.020\,\pm\,0.005$    & $0.23\,\pm\,0.37$     \\
		$\rho'''$               & $2187.8\,\pm\,5.7$     & $98.3\,\pm\,10.5$    & $0.0162\,\pm\,0.0017$  & $-1.115\,\pm\,0.040$  \\[3pt]
		$\omega$                & $782.66$               & $8.68$               & $1.2927$               & $-0.346$              \\
		$\omega'$               & $1452\,\pm\,50$        & $566\,\pm\,126$      & $0.564\,\pm\,0.178$    & $2.24\,\pm\,0.43$     \\
		$\omega''$              & $1793\,\pm\,15$        & $316\,\pm\,24$       & $0.514\,\pm\,0.097$    & $-0.76\,\pm\,0.24$    \\
		$\omega'''$             & $2315\,\pm\,14$        & $103\,\pm\,42$       & $0.017\,\pm\,0.006$    & $2.61\,\pm\,0.36$     \\[3pt]
		$\phi$                  & $1019.246\,\pm\,0.003$ & $4.217\,\pm\,0.006$  & $0.9756\,\pm\,0.0048$  & $0$                   \\
		$\phi'$                 & $1650\,\pm\,12$        & $256\,\pm\,30$       & $0.279\,\pm\,0.081$    & $1.84\,\pm\,0.29$     \\
		$\phi''$                & $2171.7\,\pm\,8.2$     & $109.8\,\pm\,16.9$   & $0.054\,\pm\,0.010$    & $-1.53\,\pm\,0.10$    \\
		\hline
		$\eta_\phi$             & \multicolumn{4}{l}{$1.0191\,\pm\,0.0060$}                                                         \\
		$\chi^2/n_\mathrm{dof}$ & \multicolumn{4}{l}{$880.6/535$}   \\
		\hline
	\end{tabular}
	\caption{Parameters of the kaon form factors of \cref{eq:ff-kaon}, used in \Sherpa.
		The masses and widths of $\rho$, $\omega$ and $\rho''$ are fixed at the PDG values~\cite{ParticleDataGroup:2024cfk}, and the couplings of $\rho$ and $\omega$ follow from \cref{eq:app-kaon-norm}.
		The coupling of the $\phi$ is real.
		The uncertainties are those of the fit, including the normalisations and the priors.}
	\label{tab:kaon-par}
\end{table}

\begin{table}[t]
	\centering
	\renewcommand{\arraystretch}{1.25}
	\begin{tabular}{l r r r r}
		\hline
		Data set                                                            & Points & $\chi^2$ & $\nu$ & $\delta\nu$ \\
		\hline
		\multicolumn{5}{l}{$K^+K^-$}                                                                                     \\
		\quad CMD-2 1995~\cite{Akhmetshin:1995vz}                           & 14     & 10.6     & 0.995 & 4.0\%       \\
		\quad SND 2001, two scans~\cite{Achasov:2000am}                     & 28     & 30.8     & 0.897 & 7.1\%       \\
		\quad CMD-2 2008, two scans~\cite{CMD-2:2008fsu}                    & 21     & 116.4    & 0.933 & 2.2\%       \\
		\quad BaBar 2013~\cite{BaBar:2013jqz}                               & 139    & 155.3    & 0.982 & 3.4\%       \\
		\quad BaBar 2015~\cite{BaBar:2015lgl}                               & 4      & 4.4      & 1.067 & 4.2\%       \\
		\quad SND 2016, 2011 scan~\cite{Achasov:2016lbc}                    & 40     & 45.5     & 1.008 & 1.4\%       \\
		\quad SND 2016, 2012 scan~\cite{Achasov:2016lbc}                    & 16     & 29.1     & 0.981 & 3.6\%       \\
		\quad CMD-3 2018~\cite{Kozyrev:2017agm}                             & 24     & 67.3     & 1.036 & 2.0\%       \\
		\quad BESIII 2019~\cite{BESIII:2018ldc}                             & 20     & 12.9     & 1.023 & 2.8\%       \\[3pt]
		\multicolumn{5}{l}{$K_SK_L$}                                                                                     \\
		\quad CMD-2 1995~\cite{Akhmetshin:1995vz}                           & 14     & 7.9      & 0.995 & 4.0\%       \\
		\quad CMD-2 1999, four scans~\cite{Akhmetshin:1999ym,CMD-2:2003gqi} & 44     & 54.7     & 1.000 & 1.7\%       \\
		\quad SND 2001, four tables~\cite{Achasov:2000am}                   & 60     & 88.5     & 1.031 & 4.1\%       \\
		\quad CMD-2 2003~\cite{Akhmetshin:2002vj}                           & 22     & 15.5     & 0.991 & 8.2\%       \\
		\quad SND 2006~\cite{Achasov:2006bv}                                & 22     & 15.7     & 0.945 & 3.0\%       \\
		\quad BaBar 2014~\cite{Lees:2014xsh}                                & 23     & 10.9     & 1.038 & 10.0\%      \\
		\quad CMD-3 2016~\cite{Kozyrev:2016raz}                             & 25     & 47.6     & 1.025 & 1.8\%       \\
		\quad BaBar 2020~\cite{BABAR:2019oes}                               & 13     & 18.0     & 1     & --          \\
		\quad BESIII 2021~\cite{BESIII:2021yam}                             & 14     & 12.7     & 1.065 & 9.2\%       \\
		\quad SND 2024~\cite{SND:2024kbi}                                   & 18     & 84.3     & 0.993 & 1.0\%       \\
		\hline
		Total                                                               & 561    & 828.1    &       &             \\
		\hline
	\end{tabular}
	\caption{Number of points, $\chi^2$ and normalisation $\nu$ of each data set in the kaon fit, and the constraint $\delta\nu$.
		The total $\chi^2$ of the fit, $880.6$ for $n_\mathrm{dof}=535$, adds $25.8$ from the normalisation constraints and $26.7$ from the priors.
		For BaBar~\cite{BABAR:2019oes} the systematic error is added to the statistical ones and $\nu$ is fixed.}
	\label{tab:kaon-sets}
\end{table}

The fit uses the $K^+K^-$ and $K_SK_L$ measurements of \cref{tab:kaon-sets} between $0.99$ and $3$~GeV.
The $K^+K^-$ cross section of SND~\cite{Achasov:2007kg} is not used: SND confirms its disagreement with BaBar~\cite{Achasov:2016lbc}, and in variants of the fit that include it, it contributes a $\chi^2$ of $350$ to $430$ for its $34$ points.
The $K^+K^-$ cross section of CMD-3 is taken from Table~1 of Ref.~\cite{Kozyrev:2017agm}, and the statistical errors of SND~\cite{Achasov:2016lbc} from its tables, since \newinline{the published table} holds only the systematic ones.
The bins of Ref.~\cite{Lees:2014xsh} between $1.98$ and $2.18$~GeV are left out, since Ref.~\cite{BABAR:2019oes} measures them again \newinline{from the same data}.
The cross sections of Ref.~\cite{BABAR:2019oes} are compatible with zero, so its negative values are kept, and its systematic error, which is absolute, is added to the statistical one, with $\nu$ fixed at one.
For the other sets $\delta\nu$ is the median of the relative systematic errors of the points, or the value that the measurement quotes: $4\%$ for Ref.~\cite{Akhmetshin:1995vz}, $4.1\%$ and $7.1\%$ for the $K_SK_L$ and $K^+K^-$ cross sections of Ref.~\cite{Achasov:2000am}, $1.8\%$ for Ref.~\cite{Kozyrev:2016raz} and $10\%$ for Ref.~\cite{Lees:2014xsh}.
The scans of one measurement share a normalisation, except the two scans of SND~\cite{Achasov:2016lbc}.

The cross sections of BaBar~\cite{BaBar:2013jqz} and BESIII~\cite{BESIII:2018ldc,BESIII:2021yam} are bare.
CMD-3~\cite{Kozyrev:2017agm}, BaBar~\cite{BaBar:2015lgl} and CMD-2~\cite{CMD-2:2003gqi,Akhmetshin:2002vj} state that theirs include the vacuum polarisation, and the other measurements are treated in the same way.
The $K^+K^-$ cross sections include the final-state radiation, as all measurements but CMD-2~\cite{Akhmetshin:1995vz} state, and the model includes it through the factor $1+\frac{\alpha}{\pi}\,\eta(s)$, the inclusive $\mathcal{O}(\alpha)$ correction for point-like scalars, with the Coulomb term~\cite{Schwinger:1989ix,Hoefer:2001mx}. It is $1.043$ at the $\phi$.
SND~\cite{Achasov:2000am} tabulates its cross sections without a correction for the beam-energy spread, $0.36$ to $0.50$~MeV, so the model is averaged over the spread of each point, while CMD-3~\cite{Kozyrev:2016raz,Kozyrev:2017agm} and SND~\cite{SND:2024kbi} correct their tables for it.
The model is averaged over the bins of Refs.~\cite{BaBar:2013jqz,BaBar:2015lgl,BABAR:2019oes}.

\subsubsection*{Results}

The fit is started from $154$ points, among them random ones and the results of earlier variants of the fit, and reaches the same minimum from both.
\Cref{tab:kaon-par} gives the parameters, with the uncertainties of the linearised fit at the minimum, and \cref{tab:kaon-sets} the $\chi^2$ and normalisation of each set.
\Cref{fig:kaon-fit} compares the result with the data.
The total $\chi^2$ of $880.6$ for $535$ degrees of freedom has $828.1$ from the points, $25.8$ from the normalisations and $26.7$ from the eight priors.
Most of the excess comes from the $\phi$ peak, where the measurements disagree beyond their errors: between $0.99$ and $1.03$~GeV, CMD-2~\cite{CMD-2:2008fsu} contributes $116$ for $20$ points, with $\nu=0.933$, three times its $\delta\nu$ below one, CMD-3~\cite{Kozyrev:2017agm} $58$ for $19$ and SND~\cite{SND:2024kbi} $79$ for $13$.
Above $2$~GeV the fit describes the BESIII measurements~\cite{BESIII:2018ldc,BESIII:2021yam}, with $\chi^2=12.9$ for $20$ and $12.7$ for $14$ points.
Of the priors, only the mass of the $\omega''$ and the width of the $\phi'$ move by more than two standard deviations, to $4.1$ and $2.1$ above the PDG averages.

$M_\phi$ and $\Gamma_\phi$ are parameters of the bare form factor.
The vacuum polarisation, which itself contains the $\phi$, moves the peak of the dressed cross sections $0.2$~MeV above that of the bare ones, and the fitted mass and width lie $0.2$ and $0.03$~MeV below the PDG averages~\cite{ParticleDataGroup:2024cfk}.

The complex couplings are essential.
With real couplings and the masses and widths of the excited states fixed, at the PDG values and, for $\rho'''$ and $\phi''$, at those of the structure that BESIII observes in $K^+K^-$~\cite{BESIII:2018ldc}, the fit gives $\chi^2=7229$ for $12$ parameters.
With real couplings and all excited masses and widths free, without priors, it gives $971$ for $28$ parameters.

\FloatBarrier

\subsection{Three-pion current}
\label{app:3pi-fit}
\subsubsection*{The current}
\label{app:3pi-current}

The fit determines the current of \cref{eq:ff-3pi,eq:ff-3pi-mixing} with the $\rho$ line shapes of \cref{sec:ff-3pi}: the real couplings $A$ to $F$ except $E$, the complex couplings $G$, $X$ and $X'$, the masses and widths of $\omega$, $\phi$, $\omega'$, $\omega''$, $\omega_x$ and $\omega_y$, and $\epsilon_\omega$.
The coupling $E$, which places the $\phi$ on the $\rho'$ term, is set to zero.
Fitting it lowers the $\chi^2$ by only $4.0$, through large $\rho(770)\pi$ and $\rho(1450)\pi$ amplitudes that cancel at the $\phi$ and would change its Dalitz distribution, which the cross sections do not test.
The measured distribution indicates decays through $\rho(770)\pi$~\cite{Akhmetshin:1998se}.
With $E=0$, Eq.~(10) of Ref.~\cite{Czyz:2005as} has no $\rho(1450)\pi$ term, whereas BESIII measures a $\rho(1450)\pi$ cross section between $2.0$ and $3.0$~GeV~\cite{BESIII:2024okl}, which the couplings $G$ and $X'$ describe.
The coupling $G$ places the $\omega''$ on the $\rho'$ term: SND finds a significant $\rho(1450)\pi$ contribution to $\omega(1650)\to\pi^+\pi^-\pi^0$, of the same order as the $\rho(770)\pi$ one~\cite{Achasov:2020van}, and BaBar uses this transition in a variant of its fit~\cite{BaBar:2021wch}.
The pole $\omega_x$ is broader than the structure at $2119$~MeV reported by BESIII~\cite{BESIII:2024okl}.

\begin{table}[t]
	\centering
	\renewcommand{\arraystretch}{1.25}
	\begin{tabular}{l l}
		\hline
		Parameter                                                & Best fit                                      \\
		\hline
		$A$ [GeV$^{-3}$]                                         & $16.984\,\pm\,0.070$                          \\
		$B$ [GeV$^{-3}$]                                         & $-1.0663\,\pm\,0.0046$                        \\
		$C$ [GeV$^{-3}$]                                         & $-2.39\,\pm\,0.85$                            \\
		$D$ [GeV$^{-3}$]                                         & $0.41\,\pm\,0.66$                             \\
		$E$ [GeV$^{-3}$]                                         & $0$ (fixed)                                   \\
		$F$ [GeV$^{-3}$]                                         & $-0.08\,\pm\,0.21$                            \\
		$|G|$ [GeV$^{-3}$], $\arg G$ [rad]                       & $1.05\,\pm\,0.62,\,-0.65\,\pm\,0.47$          \\[3pt]
		$M_\omega,\,\Gamma_\omega$ [MeV]                         & $782.47\,\pm\,0.04,\,8.62\,\pm\,0.04$         \\
		$M_\phi,\,\Gamma_\phi$ [MeV]                             & $1019.01\,\pm\,0.02,\,4.06\,\pm\,0.01$        \\
		$M_{\omega'},\,\Gamma_{\omega'}$ [GeV]                   & $1.303\,\pm\,0.024,\,0.514\,\pm\,0.084$       \\
		$M_{\omega''},\,\Gamma_{\omega''}$ [GeV]                 & $1.654\,\pm\,0.014,\,0.128\,\pm\,0.025$       \\
		$\epsilon_\omega$ [$10^{-3}$]                            & $2.00\,\pm\,0.20$                             \\[3pt]
		$M_x,\,\Gamma_x$ [GeV]                                   & $2.073\,\pm\,0.025,\,0.246\,\pm\,0.041$       \\
		$|X_x|$ [GeV$^{-3}$], $\arg X_x$ [rad]                   & $0.129\,\pm\,0.040,\,1.34\,\pm\,0.31$         \\
		$|X'_x|$ [GeV$^{-3}$], $\arg X'_x$ [rad]                 & $0.040\,\pm\,0.022,\,-0.36\,\pm\,0.87$        \\
		$M_y,\,\Gamma_y$ [GeV]                                   & $1.649\,\pm\,0.038,\,0.45\,\pm\,0.13$         \\
		$|X_y|$ [GeV$^{-3}$], $\arg X_y$ [rad]                   & $1.98\,\pm\,0.53,\,2.72\,\pm\,0.17$           \\
		$|X'_y|$ [GeV$^{-3}$], $\arg X'_y$ [rad]                 & $1.26\,\pm\,0.84,\,2.40\,\pm\,0.60$           \\[3pt]
		$M_\rho,\,\Gamma_\rho$ [GeV]                             & $0.770,\,0.1507$ (fixed)                      \\
		$M_{\rho'},\,\Gamma_{\rho'}$ [GeV]                       & $1.465,\,0.310$ (fixed)                       \\
		$M_{\rho''},\,\Gamma_{\rho''}(M_{\rho''}^2)$ [GeV]       & $1.700,\,0.167\,/\,0.187$ (fixed)             \\
		\hline
		$\chi^2/n_\mathrm{dof}$                                  & $604.0/826$                                   \\
		\hline
	\end{tabular}
	\caption{Parameters of the three-pion current of \cref{eq:ff-3pi,eq:ff-3pi-mixing}, used in \Sherpa.
		The couplings of $\omega_x$ and $\omega_y$ are $X$ on the $\rho$ term and $X'$ on the $\rho'$ term.
		The uncertainties are those of the fit with the scale factors of the errors.
		The $\rho$ parameters are the defaults of \Sherpa. For the $\rho''$ the widths at its mass of the neutral and the charged state are given, \cref{sec:ff-3pi}.}
	\label{tab:3pi-par}
\end{table}

\begin{table}[t]
	\centering
	\renewcommand{\arraystretch}{1.25}
	\begin{tabular}{l r r r r l}
		\hline
		Data set                                           & Points & $\chi^2$ & $\bar\nu$ & $\xi$ [$10^{-3}$]  & $\delta\nu$ ($\eta$) \\
		\hline
		Belle~II 2024~\cite{Belle-II:2024msd}              & 200    & 146.3    & --        & $-0.10\,\pm\,0.06$ & --                   \\
		BaBar 2021~\cite{BaBar:2021wch}                    & 181    & 131.7    & 0.969     & $1.97\,\pm\,0.28$  & 0.64\% ($-1.26$)     \\
		BESIII 2019~\cite{Ablikim:2019sjw}                 & 213    & 145.7    & 1.021     & $-0.43\,\pm\,0.09$ & 1--4\% ($+0.84$)     \\
		BESIII 2024~\cite{BESIII:2024okl}                  &        &          &           &                    &                      \\
		\quad total                                        & 17     & 9.7      & 0.957     & --                 & 3.0\% ($-1.45$)      \\
		\quad $\rho(770)\pi$                               & 17     & 1.3      & 0.957     & --                 & 3.0\% ($-1.45$)      \\
		\quad $\rho(1450)\pi$                              & 17     & 10.2     & 0.957     & --                 & 3.0\% ($-1.45$)      \\
		SND 2020, 2011 scan~\cite{Achasov:2020van}         & 40     & 21.8     & 1.021     & --                 & 3.95\% ($+0.52$)     \\
		SND 2020, 2012 scan~\cite{Achasov:2020van}         & 15     & 13.0     & 1.021     & --                 & 3.95\% ($+0.52$)     \\
		SND 2003~\cite{Achasov:2003ir}                     & 49     & 26.7     & 0.988     & --                 & 3.4\% ($-0.36$)      \\
		SND 2001, scans 1 and 2~\cite{Achasov:2000am}      & 22     & 19.2     & 1.054     & --                 & 5.0\% ($+1.07$)      \\
		SND 2002, other points~\cite{Achasov:2002ud}       & 45     & 13.5     & 1.033     & --                 & 5.4\% ($+0.61$)      \\
		CMD-2 2004~\cite{CMD-2:2003gqi}                    & 13     & 23.7     & 0.989     & --                 & 1.3\% ($-0.82$)      \\
		CMD-2 1998~\cite{Akhmetshin:1998se}                & 14     & 12.7     & 0.997     & --                 & 2.3\% ($-0.14$)      \\
		CMD-2 1995~\cite{Akhmetshin:1995vz}                & 15     & 18.0     & 1.019     & --                 & 4.6\% ($+0.41$)      \\
		\hline
		Total                                              & 858    & 593.6    &           &                    &                      \\
        \hline
	\end{tabular}
	\caption{Number of points, $\chi^2$ and mean normalisation $\bar{\nu} = \langle 1+\sum_k r_{ik}\eta_k\rangle_i$ of each data set in the fit, and the systematic errors $\delta\nu$ correlated between energies, with their fitted nuisance parameters $\eta_k$ in brackets.
		Belle~II enters with its published covariance matrix.
		The total $\chi^2$ of the fit, $604.0$ for $n_\mathrm{dof}=826$, adds $\sum_k\eta_k^2=10.4$ from the nuisance parameters.
		For BaBar, the $0.64\%$ (luminosity and radiative correction) applies at all energies, and further correlated errors of $1.1\%$ below and $2.3\%$ above $1.1$~GeV have $\eta = -1.76$ and $-0.42$.
		The energy calibration is $\sqrt{s}\to\sqrt{s} + \xi(\sqrt{s}-3m_\pi)$, with a further term $\xi_2(\sqrt{s}-3m_\pi)^2$ for BaBar, $\xi_2 =(-3.46\,\pm\,0.48)\times 10^{-3}\,\mathrm{GeV}^{-1}$.
		The normalisation errors of SND~\cite{Achasov:2000am,Achasov:2002ud} and CMD-2 are those of Ref.~\cite{Hoferichter:2019gzf}. That of SND~\cite{Achasov:2003ir} is its quoted systematic error.
		The table of Ref.~\cite{Achasov:2002ud} contains the points of Ref.~\cite{Achasov:2000am}, which enter the fit once.}
	\label{tab:3pi-sets}
\end{table}

\subsubsection*{Data and conventions}

The fit uses the measurements of \cref{tab:3pi-sets} between $0.62$ and $3$~GeV.
Since BESIII's separation of the $\rho(770)\pi$ and $\rho(1450)\pi$ cross sections~\cite{BESIII:2024okl} depends on its line shapes, $20\%$ of their values is added in quadrature to their errors.
The BaBar cross section is taken from Tables~IV and~V of Ref.~\cite{BaBar:2021wch}, dressed throughout, whereas the published table holds the bare cross section below $1.1$~GeV.
The systematic errors of SND~\cite{Achasov:2020van} are taken from its Tables~1 and~2, and both of its scans are used.
As in \cref{app:fits-method}, the model includes the vacuum polarisation, except for the two BESIII measurements, which quote bare cross sections, and is averaged over the beam-energy spread of the scans and over the bins of the radiative-return measurements.
It includes the final-state radiation through the factor $1+(\alpha/\pi)\,\eta_{3\pi}(s)$ of \cref{eq:qed-3pi-eta} for all sets but BESIII~\cite{Ablikim:2019sjw}, whose cross section had it removed.
The energies of BaBar, BESIII~\cite{Ablikim:2019sjw} and Belle~II are calibrated by $\sqrt{s}\to\sqrt{s}+\xi(\sqrt{s}-3m_\pi)$, with a further term $\xi_2(\sqrt{s}-3m_\pi)^2$ for BaBar.

\subsubsection*{Uncertainties}

For each set,
\begin{equation}
	\chi^2=(y-\tilde{m})^T\,C^{-1}(y-\tilde{m})+\sum_k\eta_k^2\,,\qquad
	\tilde{m}_i=m_i\Big(1+\sum_k r_{ik}\,\eta_k\Big)\,,
\end{equation}
with $m$ the model.
Each systematic error that the measurement quotes as correlated between energies, such as those of the luminosity and the efficiency, enters through a nuisance parameter $\eta_k$ with its relative size $r_{ik}$, \cref{tab:3pi-sets}.
The other errors form the covariance $C_{ij}=C^{\rm stat}_{ij}+R_{ij}\,m^0_i m^0_j$, with $R$ the relative point-to-point covariance, taken from the published covariances of Belle~II~\cite{Belle-II:2024msd} and, below $1.1$~GeV, of BaBar~\cite{BaBar:2021wch}.
Above $1.1$~GeV, BaBar's background-subtraction error is taken as correlated over $0.1$~GeV in $\sqrt{s}$, which the measurement does not specify.
The relative errors are applied to the model $m^0$ of the previous iteration of the fit rather than to the data, which avoids the bias of D'Agostini~\cite{DAGOSTINI1994306}, as in Ref.~\cite{Ball:2009qv}.
The part of a quoted error that does not scale with the measured value, such as BaBar's background subtraction in the dip above the $\phi$, keeps its quoted size.

Where the measurements disagree beyond their errors, the errors are scaled following the PDG prescription~\cite{ParticleDataGroup:2024cfk}, applied locally in $30$ windows in $\sqrt{s}$, as in evaluations of the hadronic vacuum polarisation~\cite{Keshavarzi:2018mgv}.
In each window the weighted means of data over model of the measurements, computed with their full covariances, give a $\chi^2$, and if $\chi^2/(N-1)>1$ all errors in the window are scaled by $S=\sqrt{\chi^2/(N-1)}$.
The windows keep the $\omega$ and $\phi$ peaks whole, since an energy-calibration offset between measurements would otherwise appear as normalisation differences of opposite sign on the two sides of a peak.
The largest factors are $S=4.1$ in the dip above the $\phi$, where BaBar and SND~\cite{Achasov:2002ud} differ, $3.0$ at the $\omega$ peak, where CMD-2~\cite{CMD-2:2003gqi} lies $6\%$ below and BESIII~\cite{Ablikim:2019sjw} $4\%$ above BaBar and SND, $2.6$ at the $\phi$ peak, where Belle~II lies $16\%$ below BaBar and SND, and $2.5$ between $1.2$ and $1.4$~GeV, where BESIII lies $25$--$30\%$ above them.
The model $m^0$ and the factors are iterated with the fit until $S$ changes by less than $0.05$.

\subsubsection*{Results}
\label{app:3pi-results}

The fit starts from the result of the previous iteration and $15$ random variations of the couplings, the phases, and the masses and widths of the additional poles.
It has $\chi^2/n_\mathrm{dof}=604.0/826$, below one because of the scale factors.
\Cref{tab:3pi-par,tab:3pi-sets} give the parameters and the $\chi^2$ and normalisation of each set, and \cref{fig:ff-3pi-data} compares the result with the data.

Eq.~(10) of Ref.~\cite{Czyz:2005as} alone, refitted to the same data, gives a $\chi^2$ larger by $518$ for $14$ fewer parameters, $344$ of it from the three BESIII cross sections above $2$~GeV~\cite{BESIII:2024okl}.
Without $G$ the $\chi^2$ rises by $9$ for $2$ fewer parameters, and $\omega_y$ moves onto the $\omega''$, so that only the sum of their couplings to $\rho(770)\pi$ is determined.
A single pole in place of $\omega_x$ and $\omega_y$ raises it by $69$ for $6$ fewer parameters, and a width of the $\omega''$ that grows with the three-pion phase space, which would break the pole form, lowers it by only about $1$.
Moving, halving or doubling the windows of the scale factors, and taking BaBar's background-subtraction error as uncorrelated or as correlated over $1$~GeV, change the cross section by at most $2.2\%$ and the parameters by at most $0.6$ standard deviations.
Two further minima, with $\chi^2$ larger by $1.6$ and $2.2$, differ from the best fit by up to $4\%$ near $2.7$~GeV and by up to $2.4\%$ in the dip above the $\phi$, respectively.

\FloatBarrier

\subsection{Four-pion currents}
\label{app:4pi}

The fit determines the thirteen weights of \cref{eq:ff-4pi-towers} and the masses and widths of the three towers. All other
parameters of the current keep the values of Ref.~\cite{Czyz:2008kw}.
Only the $F_k$ depend on the fitted parameters, so the Born cross section is
\begin{align}\label{eq:app-4pi-xs}
	\sigma(s)&=\sum_{k,k'}F_k(s)\,F_{k'}^*(s)\,W_{kk'}(s)\,,\nonumber\\
	W_{kk'}(s)&=\frac{8\pi^2\alpha^2}{3s^2S}\int\mathrm{d}\Phi_4\bigg[-K_k\cdot K_{k'}^*+\frac{(K_k\cdot q)(K_{k'}\cdot q)^*}{s}\bigg]\,,
\end{align}
where the bracket is the angular average of the massless lepton tensor, $\alpha=\alpha(0)$, and $S$ is the symmetry factor
of the final state, $4$ for $2\pi^+2\pi^-$ and $2$ for $\pi^+\pi^-2\pi^0$.
The matrix $W$ is computed once by Monte Carlo integration on a grid in $\sqrt s$, and reproduces the
Born cross section of \Sherpa to $1\%$.
For given masses and widths of the towers the cross section is a quadratic form in thirteen real weights, $c_k/(1+\sum_jb_{k,j})$
and $c_kb_{k,j}/(1+\sum_jb_{k,j})$ for $k=a_1,f_0,\omega$ and $c_{\rho\rho}$, and does not depend on their common sign, which we
fix by $c_{a_1}>0$.

The fit uses the BaBar, CMD-2 and SND measurements of both final states of \cref{tab:4pi-sets} between $0.6$ and $2.5$~GeV.
Each set has one normalisation $\nu$ of \cref{eq:app-chi2}, with $\delta\nu$ the overall systematic error of the CMD-2
measurements~\cite{Akhmetshin:1998df,Akhmetshin:1999ty,Akhmetshin:2000it}, the systematic errors that BaBar and SND quote above
$1.1$ and $1.15$~GeV~\cite{Lees:2012cr,Achasov:2001gp}, and the median of the systematic errors of the BaBar $\pi^+\pi^-2\pi^0$
cross section~\cite{TheBaBar:2017vzo}.
The systematic errors beyond $\delta\nu$, the larger ones that BaBar and SND quote below $1.1$ and $1.15$~GeV and that of the
BaBar $\pi^+\pi^-2\pi^0$ background subtraction below $1.2$~GeV, are added in quadrature to the statistical errors, as BaBar
suggests for its $2\pi^+2\pi^-$ cross section below $1.1$~GeV~\cite{Lees:2012cr}.
The BaBar cross sections include the vacuum polarisation~\cite{Lees:2012cr,TheBaBar:2017vzo}. The CMD-2 and SND papers do not say
whether theirs do, and they are treated in the same way.
The model is therefore dressed with the vacuum polarisation for all sets, \cref{app:fits-method}, so that the fitted couplings
are those of the bare cross section, and it is averaged over the bins of the BaBar measurements.
The weights, masses and widths of the towers are fitted together, with random signs and scales of the weights of each channel as
starting values.

\begin{table}[t]
	\centering
	\renewcommand{\arraystretch}{1.25}
	\begin{tabular}{l r r}
		\hline
		Parameter               & Best fit    & Ref.~\cite{Czyz:2008kw} \\
		\hline
		$c_{a_1}$               & $40.27$     & $112.389$               \\
		$b_{a_1,1}$             & $-0.1144$   & $-0.0660483$            \\
		$b_{a_1,2}$             & $-0.1122$   & $-0.0214853$            \\
		$b_{a_1,3}$             & $0.0093$    & $-0.00427493$           \\[3pt]
		$c_{f_0}$               & $-74.05$    & $21.4123$               \\
		$b_{f_0,1}$             & $3.76$      & $72691.6$               \\
		$b_{f_0,2}$             & $-1.194$    & $-2589.85$              \\
		$b_{f_0,3}$             & $0.097$     & $1956.4$                \\[3pt]
		$c_\omega$              & $1.823$     & $1.46988$               \\
		$b_{\omega,1}$          & $-0.487$    & $-0.331507$             \\
		$b_{\omega,2}$          & $0.298$     & $0.013199$              \\
		$b_{\omega,3}$          & $-0.083$    & $-0.00526864$           \\[3pt]
		$c_{\rho\rho}$          & $1.479$     & $2.46246$               \\[3pt]
		$M_1$ [GeV]             & $1.423$     & $1.437$                 \\
		$\Gamma_1$ [GeV]        & $0.690$     & $0.52$                  \\
		$M_2$ [GeV]             & $1.898$     & $1.73829$               \\
		$\Gamma_2$ [GeV]        & $0.767$     & $0.45$                  \\
		$M_3$ [GeV]             & $1.936$     & $2.12539$               \\
		$\Gamma_3$ [GeV]        & $0.287$     & $0.3$                   \\
		\hline
		$\chi^2/n_\mathrm{dof}$ & $553.1/288$ &                         \\
		\hline
	\end{tabular}
	\caption{Parameters of the four-pion current of \cref{eq:ff-4pi-towers}: \newinline{the best fit, used for the results of this paper, and the parameters of Ref.~\cite{Czyz:2008kw} with the couplings $c_k$ in the normalisation of Ref.~\cite{Campanario:2019mjh}, which differs from that of Ref.~\cite{Czyz:2008kw}. The latter are the defaults of \Sherpa.}}
	\label{tab:4pi-par}
\end{table}

\begin{table}[t]
	\centering
	\renewcommand{\arraystretch}{1.25}
	\begin{tabular}{l r r r r}
		\hline
		Data set                                               & Points & $\chi^2$ & $\nu$ & $\delta\nu$ \\
		\hline
		\multicolumn{5}{l}{$2\pi^+2\pi^-$} \\
		\quad BaBar 2012~\cite{Lees:2012cr}                    & 76     & 94.4     & 1.013 & 2.4\%       \\
		\quad CMD-2 1999~\cite{Akhmetshin:1998df}              & 19     & 108.3    & 0.769 & 15.0\%      \\
		\quad CMD-2 2000, below 1~GeV~\cite{Akhmetshin:1999ty} & 11     & 17.4     & 0.777 & 12.0\%      \\
		\quad CMD-2 2000, $\phi$~\cite{Akhmetshin:2000it}      & 16     & 7.8      & 0.776 & 12.8\%      \\
		\quad SND 2001~\cite{Achasov:2001gp}                   & 48     & 165.3    & 1.021 & 8.0\%       \\[3pt]
		\multicolumn{5}{l}{$\pi^+\pi^-2\pi^0$} \\
		\quad BaBar 2017~\cite{TheBaBar:2017vzo}               & 83     & 80.9     & 1.004 & 3.1\%       \\
		\quad CMD-2 1999~\cite{Akhmetshin:1998df}              & 19     & 46.9     & 0.853 & 15.0\%      \\
		\quad SND 2001~\cite{Achasov:2001gp}                   & 35     & 21.6     & 1.057 & 10.0\%      \\
		\hline
		Total                                                  & 307    & 542.6    &       &             \\
        \hline
	\end{tabular}
	\caption{Number of points, $\chi^2$ and normalisation $\nu$ of the best fit, and the constraint $\delta\nu$, for each data set.
		The total $\chi^2$ of the fit, $553.1$ for $n_\mathrm{dof}=288$, adds $10.5$ from the normalisation constraints.}
	\label{tab:4pi-sets}
\end{table}

\begin{figure}[t]
	\centering
	\includegraphics[width=0.49\textwidth]{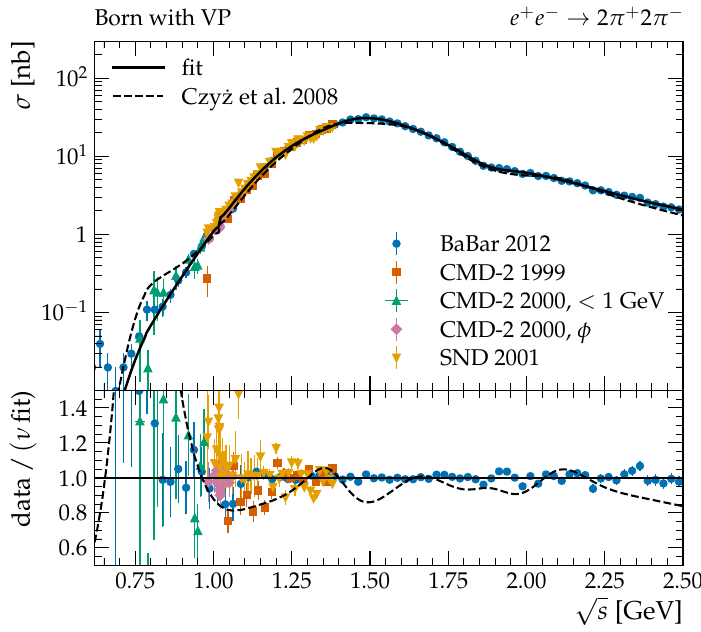}\hfill
	\includegraphics[width=0.49\textwidth]{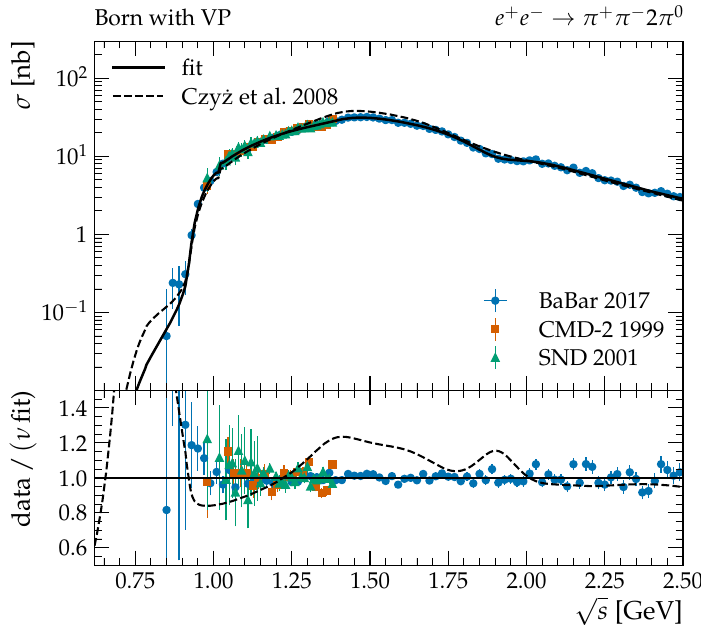}
	\caption{Born cross sections of $e^+e^-\to2\pi^+2\pi^-$ (left) and $e^+e^-\to\pi^+\pi^-2\pi^0$ (right) with vacuum
	polarisation, from the fitted current (solid) and with the parameters of Ref.~\cite{Czyz:2008kw} (dashed), compared
	with the data divided by their fitted normalisations. The lower panels show the ratios to the fit.}
	\label{fig:4pi-fit}
\end{figure}

\Cref{tab:4pi-par,tab:4pi-sets} give the parameters, and \cref{fig:4pi-fit} compares the result with the data.
Half of the $\chi^2$ of $553.1$ for $288$ degrees of freedom comes from the $2\pi^+2\pi^-$ scans of CMD-2~\cite{Akhmetshin:1998df} and SND~\cite{Achasov:2001gp}, $108$ for $19$ and $165$ for $48$ points.
The CMD-2 $2\pi^+2\pi^-$ sets lie $23\%$ below BaBar, more than their normalisation uncertainties of $12$--$15\%$, and the CMD-2 $\pi^+\pi^-2\pi^0$ set lies $15\%$ below, as much as its uncertainty.
The total cross sections do not determine the decomposition into channels.
Near threshold the channels interfere destructively, with the fitted weights as with those of Ref.~\cite{Czyz:2008kw}: at $0.8$~GeV their separate cross sections add up to $37$ and $49$ times the total for $\pi^+\pi^-2\pi^0$ and $2\pi^+2\pi^-$.

\subsection{The \texorpdfstring{$\eta\pi^+\pi^-$}{eta pi+ pi-} current}
\label{app:etapipi-fit}

\subsubsection*{The current}

The fit determines the current of \cref{eq:ff-currents,eq:ff-etapipi-cgk}: the complex weights $w_i$ and the masses and widths of four excited states, $\rho'$, $\rho''$, and two further states $\rho'''$ and $\rho''''$, which describe structures in the data at $1.87$ and $2.3$~GeV.
The normalisation is that of the chiral anomaly and is not fitted.

\begin{table}[t]
	\centering
	\renewcommand{\arraystretch}{1.25}
	\begin{tabular}{l r r r r}
		\hline
		State      & $M$ [MeV]        & $\Gamma$ [MeV]  & $\mathrm{Re}\,w$          & $\mathrm{Im}\,w$ \\
		\hline
		\multicolumn{5}{l}{CGK form, \cref{eq:ff-etapipi-cgk}} \\
		$\rho'$    & $1547\,\pm\,11$  & $371\,\pm\,21$  & $-0.333\,\pm\,0.017$      & $-0.198\,\pm\,0.035$ \\
		$\rho''$   & $1727\,\pm\,17$  & $195\,\pm\,59$  & $-0.023\,\pm\,0.012$      & $0.013\,\pm\,0.015$ \\
		$\rho'''$  & $1866\,\pm\,13$  & $79\,\pm\,23$   & $0.0039\,\pm\,0.0025$     & $0.0035\,\pm\,0.0018$ \\
		$\rho''''$ & $2294\,\pm\,25$  & $80\,\pm\,44$   & $-0.0018\,\pm\,0.0007$    & $0.0005\,\pm\,0.0009$ \\
		$\chi^2/n_\mathrm{dof}$ & \multicolumn{4}{l}{$166.3/156$} \\
		\hline
		           &                  &                 & $g_V$ [GeV$^{-1}$]        & \\
		\hline
		\multicolumn{5}{l}{BaBar form, \cref{eq:app-etapipi-babar}} \\
		$\rho$     & $775.26$         & $149.1$         & $1.248\,\pm\,0.115$       & \\
		$\rho'$    & $1498\,\pm\,5$   & $303\,\pm\,14$  & $-0.423\,\pm\,0.031$      & \\
		$\rho''$   & $1767\,\pm\,15$  & $327\,\pm\,49$  & $-0.062\,\pm\,0.022$      & \\
		$\rho'''$  & $1851\,\pm\,4$   & $75\,\pm\,21$   & $0.0085\,\pm\,0.0030$     & \\
		$\rho''''$ & $2315\,\pm\,14$  & $93\,\pm\,48$   & $-0.0028\,\pm\,0.0012$    & \\
		$\chi^2/n_\mathrm{dof}$ & \multicolumn{4}{l}{$174.5/159$} \\
		\hline
	\end{tabular}
	\caption{Parameters of the $\eta\pi^+\pi^-$ current in the CGK form, used in \Sherpa, and in the BaBar form.
	The $\rho(770)$ has the PDG mass \newinline{of the neutral state} and \newinline{the PDG width of the charged state}~\cite{ParticleDataGroup:2024cfk}.
	The uncertainties are those of the fit, including the normalisations and the priors.}
	\label{tab:etapipi-par}
\end{table}

\begin{table}[t]
	\centering
	\renewcommand{\arraystretch}{1.25}
	\begin{tabular}{l r r r r r r}
		\hline
		                                    &        & \multicolumn{2}{c}{CGK form} & \multicolumn{2}{c}{BaBar form} & \\
		Data set                            & Points & $\chi^2$ & $\nu$             & $\chi^2$ & $\nu$               & $\delta\nu$ \\
		\hline
		ND 1991~\cite{Dolinsky:1991vq}      & 5      & 0.7      & 1                 & 0.6      & 1                   & --    \\
		BaBar 2007~\cite{BaBar:2007qju}     & 40     & 50.9     & 0.954             & 50.7     & 0.955               & 8.0\%       \\
		BaBar 2018~\cite{BaBar:2018erh}     & 52     & 54.8     & 0.974             & 56.4     & 0.976               & 4.5\%       \\
		SND 2018~\cite{Achasov:2017kqm}     & 39     & 27.4     & 0.999             & 32.7     & 0.996               & 6.0\%       \\
		CMD-3 2019~\cite{Gribanov:2019qgw}  & 32     & 19.1     & 1.073             & 21.7     & 1.071               & 6.0\%       \\
		\hline
		Total                               & 168    & 152.8    &                   & 162.2    &                     &       \\
		\hline
	\end{tabular}
	\caption{Number of points, $\chi^2$ and normalisation $\nu$ of each data set in the two fits of the $\eta\pi^+\pi^-$ current, and the constraint $\delta\nu$.
	The total $\chi^2$ of the fits adds $2.2$ and $2.0$ from the normalisation constraints and $11.3$ and $10.3$ from the priors.}
	\label{tab:etapipi-sets}
\end{table}

\begin{figure}[t]
	\centering
	\includegraphics[width=0.49\textwidth]{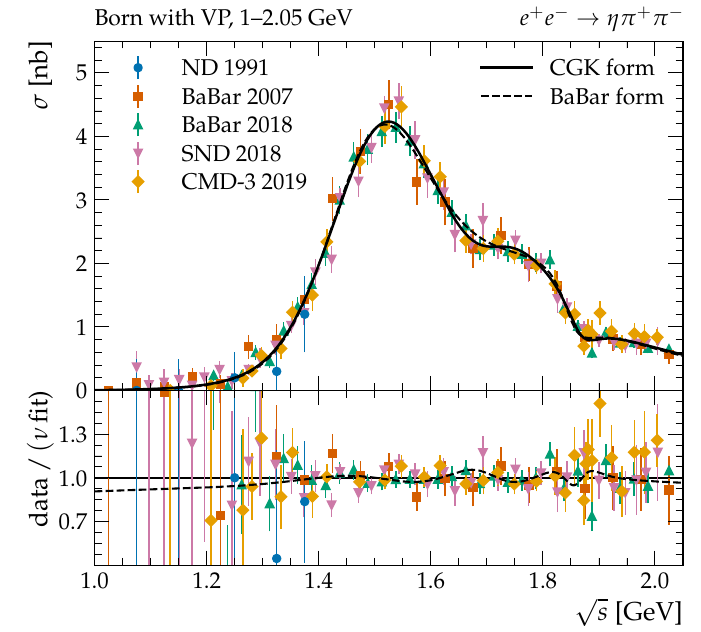}\hfill
	\includegraphics[width=0.49\textwidth]{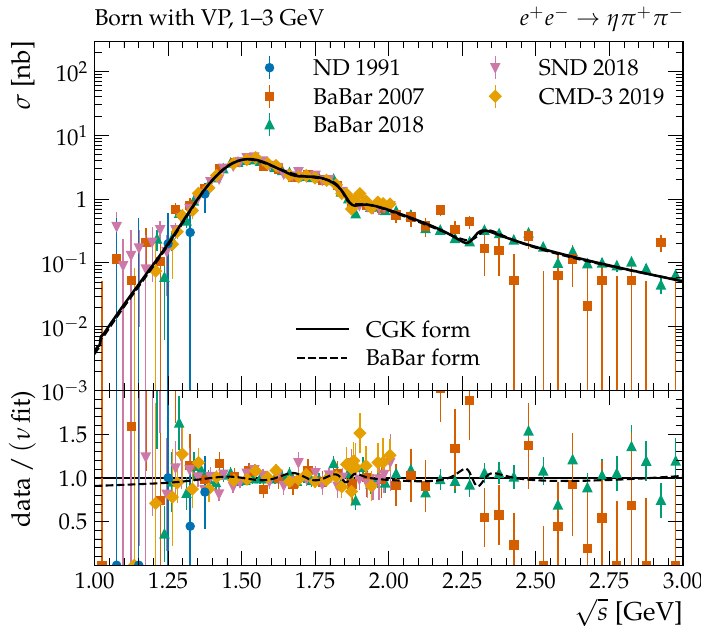}
	\caption{Born cross section of $e^+e^-\to\eta\pi^+\pi^-$ with vacuum polarisation, from the fit in the CGK form (solid) and in the BaBar form (dashed), compared with the data divided by their normalisations in the CGK fit, up to $2.05$~GeV (left) and to $3$~GeV (right).
	The lower panels show the data over the model of each set, which includes its normalisation and its bin average, and the BaBar form over the CGK form (dashed).
	The error bars are statistical.}
	\label{fig:etapipi-fit}
\end{figure}

The Born cross section follows from \cref{eq:ff-currents} as~\cite{BaBar:2018erh}
\begin{equation}\label{eq:app-etapipi-sigma}
	\sigma(s)=\frac{4\alpha^2}{3s^{3/2}}\,|F(s)|^2\,G(s)\,,\qquad
	G(s)=\int_{4m_\pi^2}^{(\sqrt{s}-m_\eta)^2}\mathrm{d}q^2\,\frac{M_\rho\Gamma_\rho(q^2)\,p_\eta^3(s,q^2)}{(q^2-M_\rho^2)^2+M_\rho^2\Gamma_\rho^2(q^2)}\,,
\end{equation}
with $\Gamma_\rho(q^2)$ the $P$-wave width of \cref{eq:app-kaon-pwave}, $p_\eta$ the momentum of the $\eta$ in the centre-of-mass frame and $F(s)=A_\mathrm{WZW}M_\rho^2N(s)/(2g_{\rho\pi\pi})$ for the CGK form, $g_{\rho\pi\pi}^2=6\pi M_\rho^2\Gamma_\rho/p_\pi^3(M_\rho^2)$.
The alternative form of BaBar~\cite{BaBar:2018erh} writes
\begin{equation}\label{eq:app-etapipi-babar}
	F(s)=-\sum_V g_V\,\mathrm{BW}_V(s)\,,
\end{equation}
with the $P$-wave line shape for the $\rho(770)$, $\mathrm{BW}_V(s)=M_V^2/(M_V^2-s-i\sqrt{s}\,\Gamma_V)$ with constant widths for the excited states, and real couplings $g_V$, so that the states interfere with relative signs only.
Its normalisation is free, and the amplitude at $s=s_{+-}=0$ follows from the fit.

\subsubsection*{Data and conventions}

The fit uses the measurements of BaBar~\cite{BaBar:2007qju,BaBar:2018erh}, SND~\cite{Achasov:2017kqm}, CMD-3~\cite{Gribanov:2019qgw} and ND~\cite{Dolinsky:1991vq} between $1.0$ and $3.0$~GeV, \cref{tab:etapipi-sets}.
The BaBar measurements are independent, with the $\eta$ decaying to $\pi^+\pi^-\pi^0$~\cite{BaBar:2007qju} and to $\gamma\gamma$~\cite{BaBar:2018erh}.
The SND cross section is the combination of its $\eta\to3\pi^0$ and $\eta\to\gamma\gamma$ measurements~\cite{Achasov:2017kqm}, which includes \newinline{the data} of Ref.~\cite{SND:2014rfi}, so that the latter is not used.
Using instead Ref.~\cite{SND:2014rfi} and the $\eta\to3\pi^0$ cross section of Ref.~\cite{Achasov:2017kqm} moves the masses and widths by at most $5$~MeV.
The CMD-3 cross section is that of Table~II of Ref.~\cite{Gribanov:2019qgw}.
The DM2 measurement~\cite{DM2:1988uai} is not used: in every variant of the fit it contributes a $\chi^2$ of about $48$ for its $19$ points, and the content of its errors is not stated.
For ND~\cite{Dolinsky:1991vq} the content of the errors is not stated either, and its normalisation is fixed at one.
For the other sets, $\delta\nu$ is the systematic error that the measurement quotes for the peak region, between $1.45$ and $1.8$~GeV.

BaBar states that its cross section of Ref.~\cite{BaBar:2007qju} includes the vacuum polarisation, and the other measurements correct only for the initial-state radiation or do not say. All sets are compared with the model with vacuum polarisation.
None of the measurements describes a removal of the final-state radiation, and the model does not include it, so that the fitted form factor contains it.
For a point-like pion pair at the $\rho(770)$ mass the inclusive correction~\cite{Schwinger:1989ix,Hoefer:2001mx} is $0.8\%$, well below the normalisation uncertainties of the data.
The model is averaged over the bins of the BaBar measurements.

\subsubsection*{Results}

\Cref{tab:etapipi-par} gives the parameters of both forms, with the priors of \cref{tab:fits-priors} on the masses and widths of $\rho'$ and $\rho''$, and \cref{tab:etapipi-sets} the $\chi^2$ and normalisation of each set.
\Cref{fig:etapipi-fit} compares both with the data.
\Sherpa uses the CGK form, with $\chi^2/n_\mathrm{dof}=166.3/156$, including $11.3$ from the priors. The BaBar form has $174.5/159$, with $|A(0,0)|/A_\mathrm{WZW}=0.82$.
The two forms differ by at most $6\%$ between $1.3$ and $2$~GeV.
Below $1.2$~GeV, where the errors of the data exceed $60\%$, the BaBar form lies $7$ to $9\%$ below the CGK form, and near $2.26$~GeV, where the errors of BaBar~\cite{BaBar:2018erh} are $15\%$, the two differ by up to $10\%$.
In the CGK form the $\rho'$ lies $3.3$ standard deviations above the PDG mass, and in the BaBar form, with constant widths, $1.3$.

The $\rho'''$, with a mass of $1866\pm13$~MeV and a width of $79\pm23$~MeV, describes the change of slope of the cross section near $1.9$~GeV.
BaBar attributes it either to a further resonance or to the opening of the nucleon--antinucleon channel~\cite{BaBar:2018erh}, as for similar structures in $e^+e^-\to3(\pi^+\pi^-)$~\cite{CMD-3:2013nph} and $2(\pi^+\pi^-)$~\cite{Lees:2012cr} and in $J/\psi\to\gamma\eta'\pi^+\pi^-$~\cite{BESIII:2016fbr}, which Ref.~\cite{Haidenbauer:2015yka} relates to the $N\bar N$ interaction.
The $\rho''''$ describes the cross section above $2.3$~GeV, where the fits of Ref.~\cite{BaBar:2018erh} lie below the data.
Without the $\rho''''$ the $\chi^2$ rises by $21$ for $4$ fewer parameters.

\FloatBarrier

\subsection{Transition form factors}
\label{app:neutral-fit}
\label{app:neutral-fit-tff}

\begin{table}[t]
	\centering
	\renewcommand{\arraystretch}{1.25}
	\begin{tabular}{l r r}
		\hline
		Parameter                   & $\pi^0\gamma$ & $\eta\gamma$ \\
		\hline
				$a_\omega$                  & $1.021$       & $0.1016$     \\
		$\varphi_\omega$ [rad]      & $0.192$       & $0.176$      \\
		$M_\omega$ [MeV]            & $782.46$      & $782.03$     \\
		$\Gamma_\omega$ [MeV]       & $8.62$        & $9.49$       \\[3pt]
		$a_\phi$                    & $0.0664$      & $0.1726$     \\
		$\varphi_\phi$ [rad]        & $2.77$        & $-2.611$     \\
		$M_\phi$ [MeV]              & $1019.00$     & $1018.91$    \\
		$\Gamma_\phi$ [MeV]         & $4.01$        & $4.131$      \\[3pt]
		$a_{\rho'}$                 & $0.50$        & $0.243$      \\
		$\varphi_{\rho'}$ [rad]     & $-0.13$       & $1.30$       \\
		$a_{\omega'}$               & $0.47$        & $0.368$      \\
		$\varphi_{\omega'}$ [rad]   & $2.82$        & $-1.854$     \\
		$a_{\phi'}$                 & $0.033$       & $0.033$      \\
		$\varphi_{\phi'}$ [rad]     & $2.06$        & $3.13$       \\
		\hline
		$\chi^2/n_\mathrm{dof}$     & $129.1/110$   & $379.9/195$  \\
		\hline
	\end{tabular}
	\caption{Parameters of the transition form factors of \cref{eq:ff-tff} at the best fits: weights $w_V=a_Ve^{i\varphi_V}$, with $w_\rho=1$, masses and widths.
		The $\rho$ keeps $M_\rho=775.26$~MeV and $\Gamma_\rho=147.4$~MeV\newinline{, the PDG values of the neutral state from
$e^+e^-$~\cite{ParticleDataGroup:2024cfk}}.
		Before the fit the $\omega$ and $\phi$ have their PDG masses and widths and the weights of \cref{sec:ff-pgamma}, and the excited states have zero weight.
		The $\pi^0\gamma$ amplitudes of the excited states are limited to $0.5$.}
	\label{tab:neutral-tff}
\end{table}

\begin{table}[t]
	\centering
	\renewcommand{\arraystretch}{1.25}
	\begin{tabular}{l r r r r}
		\hline
		Data set                                                     & Points & $\chi^2$ & $\nu$ & $\delta\nu$ \\
		\hline
		\multicolumn{5}{l}{$\pi^0\gamma$} \\
		\quad SND 2000~\cite{Achasov:2000zd}                         & 12     & 11.0     & 1.011 & 4.0\% \\
		\quad SND 2016~\cite{Achasov:2016bfr}                        & 60     & 52.0     & 0.998 & 1.6\% \\
		\quad SND 2018~\cite{Achasov:2018ujw}                        & 7      & 1.5      & 1.002 & 4.3\% \\
		\quad CMD-2 2005~\cite{Akhmetshin:2004gw}                    & 45     & 64.4     & 1.017 & 6.0\% \\
		\hline
		Total                                                        & 124    & 128.9    &       &       \\
		\hline
		\multicolumn{5}{l}{$\eta\gamma$} \\
		\quad CMD-2 1995~\cite{Akhmetshin:1995vz}                    & 14     & 18.0     & 0.946 & 4.0\% \\
		\quad SND 2000~\cite{Achasov:2000zd}                         & 14     & 26.1     & 0.972 & 4.0\% \\
		\quad CMD-2 1999~\cite{Akhmetshin:1999zv}                    & 18     & 17.9     & 0.901 & 4.8\% \\
		\quad SND 2006, table 1~\cite{Achasov:2006dv}                & 52     & 39.3     & 0.970 & 4.0\% \\
		\quad SND 2006, table 2~\cite{Achasov:2006dv}                & 26     & 16.8     & 0.971 & 4.0\% \\
		\quad CMD-2 2001~\cite{Akhmetshin:2001hm}                    & 45     & 45.3     & 0.927 & 4.0\% \\
		\quad SND 2023~\cite{SND:2023sur}                            & 11     & 2.4      & 0.996 & 7.7\% \\
		\quad SND 2025, table 1~\cite{SND:2025jrb}                   & 21     & 103.7    & 1.016 & 1.3\% \\
		\quad SND 2025, table 2~\cite{SND:2025jrb}                   & 8      & 97.2     & 1.010 & 1.2\% \\
		\hline
		Total                                                        & 209    & 366.6    &       &       \\
		\hline
	\end{tabular}
	\caption{Number of points, $\chi^2$ and normalisation $\nu$ of the best fits of the transition form factors, and the constraint $\delta\nu$, for each data set.
		The total $\chi^2$ of the fits, $129.1$ for $n_\mathrm{dof}=110$ and $379.9$ for $n_\mathrm{dof}=195$, adds $0.2$ and $13.2$ from the normalisation constraints.}
	\label{tab:neutral-sets}
\end{table}

The fits of the $\pi^0$ and $\eta$ transition form factors of eq.~\eqref{eq:ff-tff} compare the Born cross sections of \Sherpa with the measurements of \cref{tab:neutral-sets}, with the $\chi^2$ of \cref{eq:app-chi2} without priors.
They add the excited states $\rho'=\rho(1450)$, $\omega'=\omega(1420)$ and $\phi'=\phi(1680)$ to $\rho$, $\omega$ and $\phi$, with the masses and widths $1465$ and $400$~MeV, $1410$ and $290$~MeV, and $1680$ and $150$~MeV.
Free are the weights, masses and widths of $\omega$ and $\phi$ and the weights of the excited states.
For $\pi^0\gamma$ the excited amplitudes are limited to half that of the $\rho$: without the limit, $a_{\rho'}=2.4$ and $a_{\omega'}=1.8$ cancel to a near zero of the cross section at $1.46$~GeV, where the data of Ref.~\cite{Achasov:2018ujw} are compatible with zero, and lower the $\chi^2$ by only $1.2$.
The fits use the SND and CMD-2 measurements of \cref{tab:neutral-sets} between $0.6$ and $2$~GeV, without the $\eta\gamma$ cross section of Ref.~\cite{Akhmetshin:2004gw}, which is given multiplied by $\mathcal{B}(\eta\to\gamma\gamma)$, without that of Ref.~\cite{Achasov:2013eli}, whose data Ref.~\cite{SND:2023sur} includes and supersedes, and without the eleven points with zero or negative cross sections in Refs.~\cite{Achasov:2000zd,Achasov:2016bfr,Achasov:2018ujw,SND:2023sur}.
Each table has its own normalisation, with $\delta\nu$ the median of the systematic errors of its points or, where \newinline{the published table} gives none, $4\%$.
CMD-2~\cite{Akhmetshin:2004gw} states that its cross sections include the vacuum polarisation, as the model assumes for all sets.
The cross sections of Ref.~\cite{Achasov:2000zd} are already corrected for the beam energy spread, and no set is averaged over it.
\Cref{tab:neutral-tff,tab:neutral-sets} give the results.
The data determine the cross sections but not all the weights.
For $\eta\gamma$, minima with a $\chi^2$ within $0.1$ of the best, among them one with $a_\phi=0.181$ and $\varphi_\phi=-3.02$, give cross sections within $5\%$ of that of \cref{tab:neutral-tff} between $0.6$ and $1.55$~GeV, but differ by more than an order of magnitude in the dip near $1.72$~GeV.
The dip lies in the $1.72$--$1.80$~GeV bin of Ref.~\cite{SND:2023sur}, which measures a cross section of $0^{+1.5}$~pb, and the fit of Ref.~\cite{SND:2023sur} itself falls to near zero there.
For $\pi^0\gamma$, minima with a $\chi^2$ within $1$ of the best give cross sections within $3\%$ of it below $1.05$~GeV, but differ by up to a factor of $4.5$ near $1.5$~GeV.
\Cref{tab:neutral-tff} gives the minima with the lowest $\chi^2$.
\newinline{About half of the $\chi^2$ of the $\eta\gamma$ fit comes from the two tables of Ref.~\cite{SND:2025jrb}, the
most precise data of the fit, which the model describes less well than their errors, \cref{tab:neutral-sets}.}

\FloatBarrier

\bibliographystyle{JHEP}
\bibliography{ref}

\providecommand{\href}[2]{#2}\begingroup\raggedright\begin{thebibliography}{100}

\bibitem{Actis2010}
S.~Actis et~al., \emph{{Quest for precision in hadronic cross sections at low
  energy: Monte Carlo tools vs. experimental data}},
  \href{https://doi.org/10.1140/epjc/s10052-010-1251-4}{\emph{Eur. Phys. J. C}
  {\bfseries 66} (2010) 585} [\href{https://arxiv.org/abs/0912.0749}{{\ttfamily
  0912.0749}}].

\bibitem{Bruch:2004py}
C.~Bruch, A.~Khodjamirian and J.H.~Kuhn, \emph{{Modeling the pion and kaon form
  factors in the timelike region}},
  \href{https://doi.org/10.1140/epjc/s2004-02064-3}{\emph{Eur. Phys. J. C}
  {\bfseries 39} (2005) 41}
  [\href{https://arxiv.org/abs/hep-ph/0409080}{{\ttfamily hep-ph/0409080}}].

\bibitem{Hoferichter:2019gzf}
M.~Hoferichter, B.-L.~Hoid and B.~Kubis, \emph{{Three-pion contribution to
  hadronic vacuum polarization}},
  \href{https://doi.org/10.1007/JHEP08(2019)137}{\emph{JHEP} {\bfseries 08}
  (2019) 137} [\href{https://arxiv.org/abs/1907.01556}{{\ttfamily
  1907.01556}}].

\bibitem{Aoyama2020}
T.~Aoyama et~al., \emph{{The anomalous magnetic moment of the muon in the
  Standard Model}}, {\emph{Phys. Rept.} {\bfseries 887} (2020) 1}
  [\href{https://arxiv.org/abs/2006.04822}{{\ttfamily 2006.04822}}].

\bibitem{Aliberti:2025beg}
R.~Aliberti et~al., \emph{{The anomalous magnetic moment of the muon in the
  Standard Model: an update}},
  \href{https://doi.org/10.1016/j.physrep.2025.08.002}{\emph{Phys. Rept.}
  {\bfseries 1143} (2025) 1}
  [\href{https://arxiv.org/abs/2505.21476}{{\ttfamily 2505.21476}}].

\bibitem{Keshavarzi:2018mgv}
A.~Keshavarzi, D.~Nomura and T.~Teubner, \emph{{Muon $g-2$ and $\alpha(M_Z^2)$:
  a new data-based analysis}},
  \href{https://doi.org/10.1103/PhysRevD.97.114025}{\emph{Phys. Rev. D}
  {\bfseries 97} (2018) 114025}
  [\href{https://arxiv.org/abs/1802.02995}{{\ttfamily 1802.02995}}].

\bibitem{Davier2020}
M.~Davier, A.~Hoecker, B.~Malaescu and Z.~Zhang, \emph{{A new evaluation of the
  hadronic vacuum polarisation contributions to the muon anomalous magnetic
  moment and to $\alpha(m_Z^2)$}},
  \href{https://doi.org/10.1140/epjc/s10052-020-7792-2}{\emph{Eur. Phys. J. C}
  {\bfseries 80} (2020) 241}
  [\href{https://arxiv.org/abs/1908.00921}{{\ttfamily 1908.00921}}].

\bibitem{Keshavarzi2020}
A.~Keshavarzi, W.J.~Marciano, M.~Passera and A.~Sirlin, \emph{{The muon $g-2$
  and $\Delta\alpha$ connection}},
  \href{https://arxiv.org/abs/2006.12666}{{\ttfamily 2006.12666}}.

\bibitem{RBC:2018dos}
{\scshape RBC, UKQCD} collaboration, \emph{{Calculation of the hadronic vacuum
  polarization contribution to the muon anomalous magnetic moment}},
  \href{https://doi.org/10.1103/PhysRevLett.121.022003}{\emph{Phys. Rev. Lett.}
  {\bfseries 121} (2018) 022003}
  [\href{https://arxiv.org/abs/1801.07224}{{\ttfamily 1801.07224}}].

\bibitem{Giusti:2019xct}
D.~Giusti, V.~Lubicz, G.~Martinelli, F.~Sanfilippo and S.~Simula,
  \emph{{Electromagnetic and strong isospin-breaking corrections to the muon $g
  - 2$ from Lattice QCD+QED}},
  \href{https://doi.org/10.1103/PhysRevD.99.114502}{\emph{Phys. Rev. D}
  {\bfseries 99} (2019) 114502}
  [\href{https://arxiv.org/abs/1901.10462}{{\ttfamily 1901.10462}}].

\bibitem{Borsanyi:2020mff}
S.~Borsanyi et~al., \emph{{Leading hadronic contribution to the muon magnetic
  moment from lattice QCD}},
  \href{https://doi.org/10.1038/s41586-021-03418-1}{\emph{Nature} {\bfseries
  593} (2021) 51} [\href{https://arxiv.org/abs/2002.12347}{{\ttfamily
  2002.12347}}].

\bibitem{Lehner:2020crt}
C.~Lehner and A.S.~Meyer, \emph{{Consistency of hadronic vacuum polarization
  between lattice QCD and the R-ratio}},
  \href{https://doi.org/10.1103/PhysRevD.101.074515}{\emph{Phys. Rev. D}
  {\bfseries 101} (2020) 074515}
  [\href{https://arxiv.org/abs/2003.04177}{{\ttfamily 2003.04177}}].

\bibitem{Wang:2022lkq}
{\scshape chiQCD} collaboration, \emph{{Muon g-2 with overlap valence
  fermions}}, \href{https://doi.org/10.1103/PhysRevD.107.034513}{\emph{Phys.
  Rev. D} {\bfseries 107} (2023) 034513}
  [\href{https://arxiv.org/abs/2204.01280}{{\ttfamily 2204.01280}}].

\bibitem{Aubin:2022hgm}
C.~Aubin, T.~Blum, M.~Golterman and S.~Peris, \emph{{Muon anomalous magnetic
  moment with staggered fermions: Is the lattice spacing small enough?}},
  \href{https://doi.org/10.1103/PhysRevD.106.054503}{\emph{Phys. Rev. D}
  {\bfseries 106} (2022) 054503}
  [\href{https://arxiv.org/abs/2204.12256}{{\ttfamily 2204.12256}}].

\bibitem{Ce:2022kxy}
M.~C{\`e} et~al., \emph{{Window observable for the hadronic vacuum polarization
  contribution to the muon g-2 from lattice QCD}},
  \href{https://doi.org/10.1103/PhysRevD.106.114502}{\emph{Phys. Rev. D}
  {\bfseries 106} (2022) 114502}
  [\href{https://arxiv.org/abs/2206.06582}{{\ttfamily 2206.06582}}].

\bibitem{ExtendedTwistedMass:2022jpw}
{\scshape Extended Twisted Mass} collaboration, \emph{{Lattice calculation of
  the short and intermediate time-distance hadronic vacuum polarization
  contributions to the muon magnetic moment using twisted-mass fermions}},
  \href{https://doi.org/10.1103/PhysRevD.107.074506}{\emph{Phys. Rev. D}
  {\bfseries 107} (2023) 074506}
  [\href{https://arxiv.org/abs/2206.15084}{{\ttfamily 2206.15084}}].

\bibitem{RBC:2023pvn}
{\scshape RBC, UKQCD} collaboration, \emph{{Update of Euclidean windows of the
  hadronic vacuum polarization}},
  \href{https://doi.org/10.1103/PhysRevD.108.054507}{\emph{Phys. Rev. D}
  {\bfseries 108} (2023) 054507}
  [\href{https://arxiv.org/abs/2301.08696}{{\ttfamily 2301.08696}}].

\bibitem{Kuberski:2024bcj}
S.~Kuberski, M.~C{\`e}, G.~von Hippel, H.B.~Meyer, K.~Ottnad, A.~Risch et~al.,
  \emph{{Hadronic vacuum polarization in the muon g {\ensuremath{-}} 2: the
  short-distance contribution from lattice QCD}},
  \href{https://doi.org/10.1007/JHEP03(2024)172}{\emph{JHEP} {\bfseries 03}
  (2024) 172} [\href{https://arxiv.org/abs/2401.11895}{{\ttfamily
  2401.11895}}].

\bibitem{Boccaletti:2024guq}
A.~Boccaletti et~al., \emph{{Hybrid calculation of hadronic vacuum polarization
  in muon g {\ensuremath{-}} 2 to 0.48{\%}}},
  \href{https://doi.org/10.1038/s41586-026-10449-z}{\emph{Nature} {\bfseries
  653} (2026) 373} [\href{https://arxiv.org/abs/2407.10913}{{\ttfamily
  2407.10913}}].

\bibitem{Spiegel:2024dec}
S.~Spiegel and C.~Lehner, \emph{{High-precision continuum limit study of the
  HVP short-distance window}},
  \href{https://doi.org/10.1103/mj3d-yq87}{\emph{Phys. Rev. D} {\bfseries 111}
  (2025) 114517} [\href{https://arxiv.org/abs/2410.17053}{{\ttfamily
  2410.17053}}].

\bibitem{RBC:2024fic}
{\scshape RBC, UKQCD} collaboration, \emph{{Long-Distance Window of the
  Hadronic Vacuum Polarization for the Muon g-2}},
  \href{https://doi.org/10.1103/PhysRevLett.134.201901}{\emph{Phys. Rev. Lett.}
  {\bfseries 134} (2025) 201901}
  [\href{https://arxiv.org/abs/2410.20590}{{\ttfamily 2410.20590}}].

\bibitem{Djukanovic:2024cmq}
D.~Djukanovic, G.~von Hippel, S.~Kuberski, H.B.~Meyer, N.~Miller, K.~Ottnad
  et~al., \emph{{The hadronic vacuum polarization contribution to the muon g
  {\ensuremath{-}} 2 at long distances}},
  \href{https://doi.org/10.1007/JHEP04(2025)098}{\emph{JHEP} {\bfseries 04}
  (2025) 098} [\href{https://arxiv.org/abs/2411.07969}{{\ttfamily
  2411.07969}}].

\bibitem{ExtendedTwistedMass:2024nyi}
{\scshape Extended Twisted Mass} collaboration, \emph{{Strange and charm quark
  contributions to the muon anomalous magnetic moment in lattice QCD with
  twisted-mass fermions}},
  \href{https://doi.org/10.1103/PhysRevD.111.054502}{\emph{Phys. Rev. D}
  {\bfseries 111} (2025) 054502}
  [\href{https://arxiv.org/abs/2411.08852}{{\ttfamily 2411.08852}}].

\bibitem{MILC:2024ryz}
{\scshape MILC, Fermilab Lattice, HPQCD} collaboration, \emph{{Hadronic vacuum
  polarization for the muon g-2 from lattice QCD: Complete short and
  intermediate windows}},
  \href{https://doi.org/10.1103/PhysRevD.111.094508}{\emph{Phys. Rev. D}
  {\bfseries 111} (2025) 094508}
  [\href{https://arxiv.org/abs/2411.09656}{{\ttfamily 2411.09656}}].

\bibitem{FermilabLatticeHPQCD:2024ppc}
{\scshape Fermilab Lattice, HPQCD,, MILC} collaboration, \emph{{Hadronic Vacuum
  Polarization for the Muon g-2 from Lattice QCD: Long-Distance and Full
  Light-Quark Connected Contribution}},
  \href{https://doi.org/10.1103/d583-yhfs}{\emph{Phys. Rev. Lett.} {\bfseries
  135} (2025) 011901} [\href{https://arxiv.org/abs/2412.18491}{{\ttfamily
  2412.18491}}].

\bibitem{ExtendedTwistedMass:2026nbv}
{\scshape Extended Twisted Mass} collaboration, \emph{{The
  hadronic-vacuum-polarization contribution to the muon anomalous magnetic
  moment in isospin-symmetric lattice QCD with twisted-mass fermions}},
  \href{https://arxiv.org/abs/2610.22224}{{\ttfamily 2610.22224}}.

\bibitem{CMD-3:2023alj}
{\scshape CMD-3} collaboration, \emph{{Measurement of the
  e+e-{\textrightarrow}{\ensuremath{\pi}}+{\ensuremath{\pi}}- cross section
  from threshold to 1.2~GeV with the CMD-3 detector}},
  \href{https://doi.org/10.1103/PhysRevD.109.112002}{\emph{Phys. Rev. D}
  {\bfseries 109} (2024) 112002}
  [\href{https://arxiv.org/abs/2302.08834}{{\ttfamily 2302.08834}}].

\bibitem{BaBar:2026pic}
{\scshape BaBar} collaboration, \emph{{A New Precise Measurement of the
  $e^+e^-\to\pi^+\pi^-(\gamma)$ Cross Section with the Initial-State Radiation
  Method at BaBar}},  \href{https://arxiv.org/abs/2611.04621}{{\ttfamily
  2611.04621}}.

\bibitem{BaBar:2026jzp}
{\scshape BaBar} collaboration, \emph{{A New Precise Measurement of the
  $e^+e^-\to\pi^+\pi^-(\gamma)$ Cross Section with the Initial-State Radiation
  Method at BaBar}},  \href{https://arxiv.org/abs/2611.04596}{{\ttfamily
  2611.04596}}.

\bibitem{Baier:1965skb}
V.N.~Baier and V.A.~Khoze, \emph{{Photon Emission in Muon-pair Production by
  Electron-positron Collision}}, {\emph{Sov. Phys. JETP} {\bfseries 21} (1965)
  629}.

\bibitem{Baier:1965jz}
V.N.~Baier and V.A.~Khoze, \emph{{Radiation accompanying two particle
  annihilation of an electron - positron pair}}, {\emph{Sov. Phys. JETP}
  {\bfseries 21} (1965) 1145}.

\bibitem{Arbuzov:1998te}
A.B.~Arbuzov, E.A.~Kuraev, N.P.~Merenkov and L.~Trentadue, \emph{{Hadronic
  cross-sections in electron - positron annihilation with tagged photon}},
  \href{https://doi.org/10.1088/1126-6708/1998/12/009}{\emph{JHEP} {\bfseries
  12} (1998) 009} [\href{https://arxiv.org/abs/hep-ph/9804430}{{\ttfamily
  hep-ph/9804430}}].

\bibitem{Binner:1999bt}
S.~Binner, J.H.~Kuhn and K.~Melnikov, \emph{{Measuring sigma(e+ e-
  ---{\ensuremath{>}} hadrons) using tagged photon}},
  \href{https://doi.org/10.1016/S0370-2693(99)00658-9}{\emph{Phys. Lett. B}
  {\bfseries 459} (1999) 279}
  [\href{https://arxiv.org/abs/hep-ph/9902399}{{\ttfamily hep-ph/9902399}}].

\bibitem{BESIII:2024okl}
{\scshape BESIII} collaboration, \emph{{Study of
  e+e-{\textrightarrow}{\ensuremath{\pi}}+{\ensuremath{\pi}}-{\ensuremath{\pi}}0
  at s from 2.00 to 3.08~GeV at BESIII}},
  \href{https://doi.org/10.1103/PhysRevD.110.032005}{\emph{Phys. Rev. D}
  {\bfseries 110} (2024) 032005}
  [\href{https://arxiv.org/abs/2401.14711}{{\ttfamily 2401.14711}}].

\bibitem{Achasov:2020van}
{\scshape SND} collaboration, \emph{{Study of dynamics of the process
  $e^+e^-\to \pi^+\pi^-\pi^0$ in the energy range 1.15--2.00 GeV}},
  \href{https://arxiv.org/abs/2007.14595}{{\ttfamily 2007.14595}}.

\bibitem{Kozyrev:2016raz}
{\scshape CMD-3} collaboration, \emph{{Study of the process $e^+ e^- \to
  K^0_{S}K^0_{L}$ in the center-of-mass energy range 1004--1060 MeV with the
  CMD-3 detector at the VEPP-2000 $e^+ e^-$ collider}},
  \href{https://doi.org/10.1016/j.physletb.2016.07.003}{\emph{Phys. Lett.}
  {\bfseries B760} (2016) 314}
  [\href{https://arxiv.org/abs/1604.02981}{{\ttfamily 1604.02981}}].

\bibitem{Kozyrev:2017agm}
{\scshape CMD-3} collaboration, \emph{{Study of the process $e^+e^-\to K^+K^-$
  in the center-of-mass energy range 1010--1060~MeV with the CMD-3 detector}},
  \href{https://doi.org/10.1016/j.physletb.2018.01.079}{\emph{Phys. Lett. B}
  {\bfseries 779} (2018) 64}
  [\href{https://arxiv.org/abs/1710.02989}{{\ttfamily 1710.02989}}].

\bibitem{BaBar:2021wch}
{\scshape BaBar} collaboration, \emph{{Study of the process $e^+e^-\to
  \pi^+\pi^-\pi^0$ using initial state radiation with BABAR}},
  \href{https://arxiv.org/abs/2110.00520}{{\ttfamily 2110.00520}}.

\bibitem{Ablikim:2019sjw}
{\scshape BESIII} collaboration, \emph{{Measurement of the
  $e^+e^-\to\pi^+\pi^-\pi^0$ cross section from 0.7 GeV to 3.0 GeV via
  initial-state radiation}},
  \href{https://arxiv.org/abs/1912.11208}{{\ttfamily 1912.11208}}.

\bibitem{Belle-II:2024msd}
{\scshape Belle-II} collaboration, \emph{{Measurement of the
  e+e-\textrightarrow{}\ensuremath{\pi}+\ensuremath{\pi}-\ensuremath{\pi}0
  cross section in the energy range 0.62\textendash{}3.50~GeV at Belle II}},
  \href{https://doi.org/10.1103/PhysRevD.110.112005}{\emph{Phys. Rev. D}
  {\bfseries 110} (2024) 112005}
  [\href{https://arxiv.org/abs/2404.04915}{{\ttfamily 2404.04915}}].

\bibitem{Lees:2012cr}
{\scshape BaBar} collaboration, \emph{{Initial-State Radiation Measurement of
  the $e^+e^-\to\pi^+\pi^-\pi^+\pi^-$ Cross Section}},
  \href{https://doi.org/10.1103/PhysRevD.85.112009}{\emph{Phys. Rev. D}
  {\bfseries 85} (2012) 112009}
  [\href{https://arxiv.org/abs/1201.5677}{{\ttfamily 1201.5677}}].

\bibitem{TheBaBar:2017vzo}
{\scshape BaBar} collaboration, \emph{{Measurement of the
  $e^+e^-\to\pi^+\pi^-\pi^0\pi^0$ cross section using initial-state radiation
  at BABAR}}, \href{https://doi.org/10.1103/PhysRevD.96.092009}{\emph{Phys.
  Rev. D} {\bfseries 96} (2017) 092009}
  [\href{https://arxiv.org/abs/1709.01171}{{\ttfamily 1709.01171}}].

\bibitem{Aliberti:2024fpq}
R.~Aliberti et~al., \emph{{Radiative corrections and Monte Carlo tools for
  low-energy hadronic cross sections in $e^+ e^-$ collisions}},
  \href{https://arxiv.org/abs/2410.22882}{{\ttfamily 2410.22882}}.

\bibitem{Campanario:2019mjh}
F.~Campanario, H.~Czy{\.z}, J.~Gluza, T.~Jeli{\'n}ski, G.~Rodrigo, S.~Tracz
  et~al., \emph{{Standard model radiative corrections in the pion form factor
  measurements do not explain the $a_\mu$ anomaly}},
  \href{https://doi.org/10.1103/PhysRevD.100.076004}{\emph{Phys. Rev. D}
  {\bfseries 100} (2019) 076004}
  [\href{https://arxiv.org/abs/1903.10197}{{\ttfamily 1903.10197}}].

\bibitem{Hoferichter:2023bjm}
M.~Hoferichter, B.-L.~Hoid, B.~Kubis and D.~Schuh, \emph{{Isospin-breaking
  effects in the three-pion contribution to hadronic vacuum polarization}},
  \href{https://doi.org/10.1007/JHEP08(2023)208}{\emph{JHEP} {\bfseries 08}
  (2023) 208} [\href{https://arxiv.org/abs/2307.02546}{{\ttfamily
  2307.02546}}].

\bibitem{Buckley:2011ms}
A.~Buckley et~al., \emph{{General-purpose event generators for LHC physics}},
  \href{https://doi.org/10.1016/j.physrep.2011.03.005}{\emph{Phys. Rept.}
  {\bfseries 504} (2011) 145}
  [\href{https://arxiv.org/abs/1101.2599}{{\ttfamily 1101.2599}}].

\bibitem{Campbell:2022qmc}
J.M.~Campbell et~al., \emph{{Event generators for high-energy physics
  experiments}},
  \href{https://doi.org/10.21468/SciPostPhys.16.5.130}{\emph{SciPost Phys.}
  {\bfseries 16} (2024) 130}
  [\href{https://arxiv.org/abs/2203.11110}{{\ttfamily 2203.11110}}].

\bibitem{Sherpa22}
{Sherpa Collaboration}, \emph{{Event generation with Sherpa 2.2}},
  \href{https://doi.org/10.21468/SciPostPhys.7.3.034}{\emph{SciPost Phys.}
  {\bfseries 7} (2019) 034} [\href{https://arxiv.org/abs/1905.09127}{{\ttfamily
  1905.09127}}].

\bibitem{Sherpa:2024mfk}
{\scshape Sherpa} collaboration, \emph{{Event generation with Sherpa 3}},
  \href{https://doi.org/10.1007/JHEP12(2024)156}{\emph{JHEP} {\bfseries 12}
  (2024) 156} [\href{https://arxiv.org/abs/2410.22148}{{\ttfamily
  2410.22148}}].

\bibitem{Gounaris:1968mw}
G.J.~Gounaris and J.J.~Sakurai, \emph{{Finite width corrections to the vector
  meson dominance prediction for $\rho \to e^+ e^-$}},
  \href{https://doi.org/10.1103/PhysRevLett.21.244}{\emph{Phys. Rev. Lett.}
  {\bfseries 21} (1968) 244}.

\bibitem{Czyz:2005as}
H.~Czyz, A.~Grzelinska, J.H.~Kuhn and G.~Rodrigo, \emph{{Electron-positron
  annihilation into three pions and the radiative return}},
  \href{https://doi.org/10.1140/epjc/s2006-02614-7}{\emph{Eur. Phys. J. C}
  {\bfseries 47} (2006) 617}
  [\href{https://arxiv.org/abs/hep-ph/0512180}{{\ttfamily hep-ph/0512180}}].

\bibitem{Czyz:2000wh}
H.~Czyz and J.H.~Kuhn, \emph{{Four pion final states with tagged photons at
  electron positron colliders}},
  \href{https://doi.org/10.1007/s100520000553}{\emph{Eur. Phys. J. C}
  {\bfseries 18} (2001) 497}
  [\href{https://arxiv.org/abs/hep-ph/0008262}{{\ttfamily hep-ph/0008262}}].

\bibitem{Czyz:2008kw}
H.~Czyz, J.H.~Kuhn and A.~Wapienik, \emph{{Four-pion production in tau decays
  and e+e- annihilation: An Update}},
  \href{https://doi.org/10.1103/PhysRevD.77.114005}{\emph{Phys. Rev. D}
  {\bfseries 77} (2008) 114005}
  [\href{https://arxiv.org/abs/0804.0359}{{\ttfamily 0804.0359}}].

\bibitem{Czyz:2017veo}
H.~Czy{\.z}, P.~Kisza and S.~Tracz, \emph{{Modeling interactions of photons
  with pseudoscalar and vector mesons}},
  \href{https://doi.org/10.1103/PhysRevD.97.016006}{\emph{Phys. Rev. D}
  {\bfseries 97} (2018) 016006}
  [\href{https://arxiv.org/abs/1711.00820}{{\ttfamily 1711.00820}}].

\bibitem{Akhmetshin:2000ca}
{\scshape CMD-2} collaboration, \emph{{Measurement of $\omega$ meson parameters
  in $\pi^+\pi^-\pi^0$ decay mode with CMD-2}},
  \href{https://doi.org/10.1016/S0370-2693(00)00123-4}{\emph{Phys. Lett. B}
  {\bfseries 476} (2000) 33}
  [\href{https://arxiv.org/abs/hep-ex/0002017}{{\ttfamily hep-ex/0002017}}].

\bibitem{SND:2026svo}
{\scshape SND} collaboration, \emph{{Measurement of the
  $e^+e^-\to\pi^+\pi^-\pi^0$ cross section in the energy region from 0.56 to
  1.1~GeV with the SND detector}},
  \href{https://doi.org/10.1103/2ljn-2ld1}{\emph{Phys. Rev. D} {\bfseries 114}
  (2026) 052009} [\href{https://arxiv.org/abs/2603.01635}{{\ttfamily
  2603.01635}}].

\bibitem{Achasov:2016bfr}
{\scshape SND} collaboration, \emph{{Study of the reaction $e^+e^- \to
  \pi^0\gamma$ with the SND detector at the VEPP-2M collider}},
  \href{https://doi.org/10.1103/PhysRevD.93.092001}{\emph{Phys. Rev.}
  {\bfseries D93} (2016) 092001}
  [\href{https://arxiv.org/abs/1601.08061}{{\ttfamily 1601.08061}}].

\bibitem{Kuraev:1985hb}
E.A.~Kuraev and V.S.~Fadin, \emph{{On Radiative Corrections to e+ e- Single
  Photon Annihilation at High-Energy}}, {\emph{Sov. J. Nucl. Phys.} {\bfseries
  41} (1985) 466}.

\bibitem{Czyz:2010hj}
H.~Czyz, A.~Grzelinska and J.H.~Kuhn, \emph{{Narrow resonances studies with the
  radiative return method}},
  \href{https://doi.org/10.1103/PhysRevD.81.094014}{\emph{Phys. Rev. D}
  {\bfseries 81} (2010) 094014}
  [\href{https://arxiv.org/abs/1002.0279}{{\ttfamily 1002.0279}}].

\bibitem{Budassi:2024whw}
E.~Budassi, C.M.~Carloni~Calame, M.~Ghilardi, A.~Gurgone, G.~Montagna,
  M.~Moretti et~al., \emph{{Pion pair production in $e^{+}$e$^{-}$ annihilation
  at next-to-leading order matched to Parton Shower}},
  \href{https://doi.org/10.1007/JHEP05(2025)196}{\emph{JHEP} {\bfseries 05}
  (2025) 196} [\href{https://arxiv.org/abs/2409.03469}{{\ttfamily
  2409.03469}}].

\bibitem{Colangelo:2022lzg}
G.~Colangelo, M.~Hoferichter, J.~Monnard and J.~Ruiz~de Elvira,
  \emph{{Radiative corrections to the forward-backward asymmetry in
  e$^{+}$e$^{-}$ {\textrightarrow}
  {\ensuremath{\pi}}$^{+}${\ensuremath{\pi}}$^{-}$}},
  \href{https://doi.org/10.1007/JHEP08(2022)295}{\emph{JHEP} {\bfseries 08}
  (2022) 295} [\href{https://arxiv.org/abs/2207.03495}{{\ttfamily
  2207.03495}}].

\bibitem{Ignatov:2022iou}
F.~Ignatov and R.N.~Lee, \emph{{Charge asymmetry in e+e{\ensuremath{-}}
  {\textrightarrow} {\ensuremath{\pi}}+{\ensuremath{\pi}}{\ensuremath{-}}
  process}}, \href{https://doi.org/10.1016/j.physletb.2022.137283}{\emph{Phys.
  Lett. B} {\bfseries 833} (2022) 137283}
  [\href{https://arxiv.org/abs/2204.12235}{{\ttfamily 2204.12235}}].

\bibitem{Fang:2026naz}
Y.~Fang, S.~Kollatzsch, A.~Signer and M.~Zoller, \emph{{Radiative pion-pair
  production in disperon QED}},
  \href{https://arxiv.org/abs/2609.00912}{{\ttfamily 2609.00912}}.

\bibitem{Yennie:1961ad}
D.R.~Yennie, S.C.~Frautschi and H.~Suura, \emph{{The infrared divergence
  phenomena and high-energy processes}},
  \href{https://doi.org/10.1016/0003-4916(61)90151-8}{\emph{Annals Phys.}
  {\bfseries 13} (1961) 379}.

\bibitem{Krauss:2022ajk}
F.~Krauss, A.~Price and M.~Sch{\"o}nherr, \emph{{YFS Resummation for Future
  Lepton-Lepton Colliders in SHERPA}},
  \href{https://doi.org/10.21468/SciPostPhys.13.2.026}{\emph{SciPost Phys.}
  {\bfseries 13} (2022) 026}
  [\href{https://arxiv.org/abs/2203.10948}{{\ttfamily 2203.10948}}].

\bibitem{Rodrigo:2001kf}
G.~Rodrigo, H.~Czyz, J.H.~Kuhn and M.~Szopa, \emph{{Radiative return at NLO and
  the measurement of the hadronic cross-section in electron positron
  annihilation}}, \href{https://doi.org/10.1007/s100520200912}{\emph{Eur. Phys.
  J. C} {\bfseries 24} (2002) 71}
  [\href{https://arxiv.org/abs/hep-ph/0112184}{{\ttfamily hep-ph/0112184}}].

\bibitem{BaBar:2012bdw}
{\scshape BaBar} collaboration, \emph{{Precise Measurement of the $e^+ e^- \to
  \pi^+\pi^- (\gamma)$ Cross Section with the Initial-State Radiation Method at
  BABAR}}, \href{https://doi.org/10.1103/PhysRevD.86.032013}{\emph{Phys. Rev.
  D} {\bfseries 86} (2012) 032013}
  [\href{https://arxiv.org/abs/1205.2228}{{\ttfamily 1205.2228}}].

\bibitem{Arbuzov:2005pt}
A.B.~Arbuzov, G.V.~Fedotovich, F.V.~Ignatov, E.A.~Kuraev and A.L.~Sibidanov,
  \emph{{Monte-Carlo generator for e+e- annihilation into lepton and hadron
  pairs with precise radiative corrections}},
  \href{https://doi.org/10.1140/epjc/s2006-02532-8}{\emph{Eur. Phys. J. C}
  {\bfseries 46} (2006) 689}
  [\href{https://arxiv.org/abs/hep-ph/0504233}{{\ttfamily hep-ph/0504233}}].

\bibitem{Balossini:2006wc}
G.~Balossini, C.M.~Carloni~Calame, G.~Montagna, O.~Nicrosini and F.~Piccinini,
  \emph{{Matching perturbative and parton shower corrections to Bhabha process
  at flavour factories}},
  \href{https://doi.org/10.1016/j.nuclphysb.2006.09.022}{\emph{Nucl. Phys. B}
  {\bfseries 758} (2006) 227}
  [\href{https://arxiv.org/abs/hep-ph/0607181}{{\ttfamily hep-ph/0607181}}].

\bibitem{Jadach:1999vf}
S.~Jadach, B.F.L.~Ward and Z.~Was, \emph{{The Precision Monte Carlo event
  generator K K for two fermion final states in e+ e- collisions}},
  \href{https://doi.org/10.1016/S0010-4655(00)00048-5}{\emph{Comput. Phys.
  Commun.} {\bfseries 130} (2000) 260}
  [\href{https://arxiv.org/abs/hep-ph/9912214}{{\ttfamily hep-ph/9912214}}].

\bibitem{Jadach:2022mbe}
S.~Jadach, B.F.L.~Ward, Z.~Was, S.A.~Yost and A.~Siodmok, \emph{{Multi-photon
  Monte Carlo event generator KKMCee for lepton and quark pair production in
  lepton colliders}},
  \href{https://doi.org/10.1016/j.cpc.2022.108556}{\emph{Comput. Phys. Commun.}
  {\bfseries 283} (2023) 108556}
  [\href{https://arxiv.org/abs/2204.11949}{{\ttfamily 2204.11949}}].

\bibitem{Banerjee:2020rww}
P.~Banerjee, T.~Engel, A.~Signer and Y.~Ulrich, \emph{{QED at NNLO with
  McMule}}, \href{https://doi.org/10.21468/SciPostPhys.9.2.027}{\emph{SciPost
  Phys.} {\bfseries 9} (2020) 027}
  [\href{https://arxiv.org/abs/2007.01654}{{\ttfamily 2007.01654}}].

\bibitem{Delorme:2026qbm}
S.~Delorme, C.~Earnshaw, F.~Krauss, A.~Price, N.~Salone and A.~Si{\'o}dmok,
  \emph{{QED corrections to $e^+e^-\to\pi^+\pi^-(\gamma)$ with amplitude-level
  resummation}},  \href{https://arxiv.org/abs/2611.07067}{{\ttfamily
  2611.07067}}.

\bibitem{Price:2026qop}
A.~Price, \emph{{Automation of amplitude-level QED resummation with ACRAIC}},
  \href{https://arxiv.org/abs/2610.28283}{{\ttfamily 2610.28283}}.

\bibitem{Gleisberg:2008fv}
T.~Gleisberg and S.~Hoeche, \emph{{Comix, a new matrix element generator}},
  \href{https://doi.org/10.1088/1126-6708/2008/12/039}{\emph{JHEP} {\bfseries
  12} (2008) 039} [\href{https://arxiv.org/abs/0808.3674}{{\ttfamily
  0808.3674}}].

\bibitem{Wess:1971yu}
J.~Wess and B.~Zumino, \emph{{Consequences of anomalous Ward identities}},
  \href{https://doi.org/10.1016/0370-2693(71)90582-X}{\emph{Phys. Lett. B}
  {\bfseries 37} (1971) 95}.

\bibitem{Witten:1983tw}
E.~Witten, \emph{{Global Aspects of Current Algebra}},
  \href{https://doi.org/10.1016/0550-3213(83)90063-9}{\emph{Nucl. Phys. B}
  {\bfseries 223} (1983) 422}.

\bibitem{Ametller:2001yk}
L.~Ametller, M.~Knecht and P.~Talavera, \emph{{Electromagnetic corrections to
  gamma pi+- ---{\ensuremath{>}} pi0 pi+-}},
  \href{https://doi.org/10.1103/PhysRevD.64.094009}{\emph{Phys. Rev. D}
  {\bfseries 64} (2001) 094009}
  [\href{https://arxiv.org/abs/hep-ph/0107127}{{\ttfamily hep-ph/0107127}}].

\bibitem{Ahmedov:2002tg}
A.I.~Ahmedov, G.V.~Fedotovich, E.A.~Kuraev and Z.K.~Silagadze, \emph{{Near
  threshold radiative 3 pi production in e+e- annihilation}},
  \href{https://doi.org/10.1134/1.1755389}{\emph{JHEP} {\bfseries 09} (2002)
  008} [\href{https://arxiv.org/abs/hep-ph/0201157}{{\ttfamily
  hep-ph/0201157}}].

\bibitem{Bakmaev:2005sg}
S.~Bakmaev, Y.M.~Bystritskiy and E.A.~Kuraev, \emph{{Process e+ e-
  ---{\ensuremath{>}} 3 pi (gamma) with final state radiative corrections}},
  \href{https://doi.org/10.1103/PhysRevD.73.034010}{\emph{Phys. Rev. D}
  {\bfseries 73} (2006) 034010}
  [\href{https://arxiv.org/abs/hep-ph/0507219}{{\ttfamily hep-ph/0507219}}].

\bibitem{Hahn:2000kx}
T.~Hahn, \emph{{Generating Feynman diagrams and amplitudes with FeynArts 3}},
  \href{https://doi.org/10.1016/S0010-4655(01)00290-9}{\emph{Comput. Phys.
  Commun.} {\bfseries 140} (2001) 418}
  [\href{https://arxiv.org/abs/hep-ph/0012260}{{\ttfamily hep-ph/0012260}}].

\bibitem{Mertig:1990an}
R.~Mertig, M.~B{\"o}hm and A.~Denner, \emph{{FEYN CALC: Computer algebraic
  calculation of Feynman amplitudes}},
  \href{https://doi.org/10.1016/0010-4655(91)90130-D}{\emph{Comput. Phys.
  Commun.} {\bfseries 64} (1991) 345}.

\bibitem{Shtabovenko:2023idz}
V.~Shtabovenko, R.~Mertig and F.~Orellana, \emph{{FeynCalc 10: Do multiloop
  integrals dream of computer codes?}},
  \href{https://doi.org/10.1016/j.cpc.2024.109357}{\emph{Comput. Phys. Commun.}
  {\bfseries 306} (2025) 109357}
  [\href{https://arxiv.org/abs/2312.14089}{{\ttfamily 2312.14089}}].

\bibitem{Denner:1991kt}
A.~Denner, \emph{{Techniques for calculation of electroweak radiative
  corrections at the one loop level and results for W physics at LEP-200}},
  \href{https://doi.org/10.1002/prop.2190410402}{\emph{Fortsch. Phys.}
  {\bfseries 41} (1993) 307} [\href{https://arxiv.org/abs/0709.1075}{{\ttfamily
  0709.1075}}].

\bibitem{Passarino:1978jh}
G.~Passarino and M.J.G.~Veltman, \emph{{One Loop Corrections for e+ e-
  Annihilation Into mu+ mu- in the Weinberg Model}},
  \href{https://doi.org/10.1016/0550-3213(79)90234-7}{\emph{Nucl. Phys. B}
  {\bfseries 160} (1979) 151}.

\bibitem{Czyz:2002np}
H.~Czyz, A.~Grzelinska, J.H.~Kuhn and G.~Rodrigo, \emph{{The Radiative return
  at phi and B factories: Small angle photon emission at next-to-leading
  order}}, \href{https://doi.org/10.1140/epjc/s2003-01134-4}{\emph{Eur. Phys.
  J. C} {\bfseries 27} (2003) 563}
  [\href{https://arxiv.org/abs/hep-ph/0212225}{{\ttfamily hep-ph/0212225}}].

\bibitem{Gell-Mann:1961jim}
M.~Gell-Mann and F.~Zachariasen, \emph{{Form-factors and vector mesons}},
  \href{https://doi.org/10.1103/PhysRev.124.953}{\emph{Phys. Rev.} {\bfseries
  124} (1961) 953}.

\bibitem{Sakurai:1960ju}
J.J.~Sakurai, \emph{{Theory of strong interactions}},
  \href{https://doi.org/10.1016/0003-4916(60)90126-3}{\emph{Annals Phys.}
  {\bfseries 11} (1960) 1}.

\bibitem{Ecker:1988te}
G.~Ecker, J.~Gasser, A.~Pich and E.~de~Rafael, \emph{{The Role of Resonances in
  Chiral Perturbation Theory}},
  \href{https://doi.org/10.1016/0550-3213(89)90346-5}{\emph{Nucl. Phys. B}
  {\bfseries 321} (1989) 311}.

\bibitem{Muong-2:2025xyk}
{\scshape Muon g-2} collaboration, \emph{{Measurement of the Positive Muon
  Anomalous Magnetic Moment to 127~ppb}},
  \href{https://doi.org/10.1103/7clf-sm2v}{\emph{Phys. Rev. Lett.} {\bfseries
  135} (2025) 101802} [\href{https://arxiv.org/abs/2506.03069}{{\ttfamily
  2506.03069}}].

\bibitem{Colangelo:2018mtw}
G.~Colangelo, M.~Hoferichter and P.~Stoffer, \emph{{Two-pion contribution to
  hadronic vacuum polarization}},
  \href{https://doi.org/10.1007/JHEP02(2019)006}{\emph{JHEP} {\bfseries 02}
  (2019) 006} [\href{https://arxiv.org/abs/1810.00007}{{\ttfamily
  1810.00007}}].

\bibitem{Akhmetshin:1998se}
R.R.~Akhmetshin et~al., \emph{{Study of dynamics of $\phi\to\pi^+\pi^-\pi^0$
  decay with CMD-2 detector}},
  \href{https://doi.org/10.1016/S0370-2693(98)00826-0}{\emph{Phys. Lett. B}
  {\bfseries 434} (1998) 426}.

\bibitem{Bijnens:1989ff}
J.~Bijnens, A.~Bramon and F.~Cornet, \emph{{Three Pseudoscalar Photon
  Interactions in Chiral Perturbation Theory}},
  \href{https://doi.org/10.1016/0370-2693(90)91212-T}{\emph{Phys. Lett. B}
  {\bfseries 237} (1990) 488}.

\bibitem{Hoferichter:2012pm}
M.~Hoferichter, B.~Kubis and D.~Sakkas, \emph{{Extracting the chiral anomaly
  from gamma pi --{\ensuremath{>}} pi pi}},
  \href{https://doi.org/10.1103/PhysRevD.86.116009}{\emph{Phys. Rev. D}
  {\bfseries 86} (2012) 116009}
  [\href{https://arxiv.org/abs/1210.6793}{{\ttfamily 1210.6793}}].

\bibitem{Czyz:2013xga}
H.~Czy{\.z}, M.~Gunia and J.H.~K{\"u}hn, \emph{{Simulation of electron-positron
  annihilation into hadrons with the event generator PHOKHARA}},
  \href{https://doi.org/10.1007/JHEP08(2013)110}{\emph{JHEP} {\bfseries 08}
  (2013) 110} [\href{https://arxiv.org/abs/1306.1985}{{\ttfamily 1306.1985}}].

\bibitem{ParticleDataGroup:2024cfk}
{\scshape Particle Data Group} collaboration, \emph{{Review of particle
  physics}}, \href{https://doi.org/10.1103/PhysRevD.110.030001}{\emph{Phys.
  Rev. D} {\bfseries 110} (2024) 030001}.

\bibitem{Schonherr:2008av}
M.~Schonherr and F.~Krauss, \emph{{Soft Photon Radiation in Particle Decays in
  SHERPA}}, \href{https://doi.org/10.1088/1126-6708/2008/12/018}{\emph{JHEP}
  {\bfseries 12} (2008) 018} [\href{https://arxiv.org/abs/0810.5071}{{\ttfamily
  0810.5071}}].

\bibitem{Krauss:2018djz}
F.~Krauss, J.M.~Lindert, R.~Linten and M.~Sch{\"o}nherr, \emph{{Accurate
  simulation of W, Z and Higgs boson decays in Sherpa}},
  \href{https://doi.org/10.1140/epjc/s10052-019-6614-x}{\emph{Eur. Phys. J. C}
  {\bfseries 79} (2019) 143}
  [\href{https://arxiv.org/abs/1809.10650}{{\ttfamily 1809.10650}}].

\bibitem{Jadach:2000ir}
S.~Jadach, B.F.L.~Ward and Z.~Was, \emph{{Coherent exclusive exponentiation for
  precision Monte Carlo calculations}},
  \href{https://doi.org/10.1103/PhysRevD.63.113009}{\emph{Phys. Rev. D}
  {\bfseries 63} (2001) 113009}
  [\href{https://arxiv.org/abs/hep-ph/0006359}{{\ttfamily hep-ph/0006359}}].

\bibitem{Dave:2026cqi}
T.~Dave, L.~Flower, J.~Paltrinieri and W.J.~Torres~Bobadilla,
  \emph{{Soft-photon resummation for low-energy $e^+e^-$ colliders}},
  \href{https://arxiv.org/abs/2611.27883}{{\ttfamily 2611.27883}}.

\bibitem{Penin:2005eh}
A.A.~Penin, \emph{{Two-loop photonic corrections to massive Bhabha
  scattering}},
  \href{https://doi.org/10.1016/j.nuclphysb.2005.11.016}{\emph{Nucl. Phys. B}
  {\bfseries 734} (2006) 185}
  [\href{https://arxiv.org/abs/hep-ph/0508127}{{\ttfamily hep-ph/0508127}}].

\bibitem{Rodrigo:2001jr}
G.~Rodrigo, A.~Gehrmann-De~Ridder, M.~Guilleaume and J.H.~Kuhn, \emph{{NLO QED
  corrections to ISR in e+ e- annihilation and the measurement of sigma(e+ e-
  ---{\ensuremath{>}} hadrons) using tagged photons}},
  \href{https://doi.org/10.1007/s100520100784}{\emph{Eur. Phys. J. C}
  {\bfseries 22} (2001) 81}
  [\href{https://arxiv.org/abs/hep-ph/0106132}{{\ttfamily hep-ph/0106132}}].

\bibitem{Kuhn:2002xg}
J.H.~Kuhn and G.~Rodrigo, \emph{{The Radiative return at small angles: Virtual
  corrections}}, \href{https://doi.org/10.1007/s10052-002-0999-6}{\emph{Eur.
  Phys. J. C} {\bfseries 25} (2002) 215}
  [\href{https://arxiv.org/abs/hep-ph/0204283}{{\ttfamily hep-ph/0204283}}].

\bibitem{Sommerfeld:1931qaf}
A.~Sommerfeld, \emph{{{\"U}ber die Beugung und Bremsung der Elektronen}},
  \href{https://doi.org/10.1002/andp.19314030302}{\emph{Annalen Phys.}
  {\bfseries 403} (1931) 257}.

\bibitem{Sakharov:1948plh}
A.D.~Sakharov, \emph{{Interaction of an Electron and Positron in Pair
  Production}},
  \href{https://doi.org/10.1070/PU1991v034n05ABEH002492}{\emph{Zh. Eksp. Teor.
  Fiz.} {\bfseries 18} (1948) 631}.

\bibitem{Fang:2025mhn}
Y.~Fang, S.~Kollatzsch, M.~Rocco, A.~Signer, Y.~Ulrich and M.~Zoller,
  \emph{{Disperon QED}},
  \href{https://doi.org/10.21468/SciPostPhys.20.4.116}{\emph{SciPost Phys.}
  {\bfseries 20} (2026) 116}
  [\href{https://arxiv.org/abs/2512.10709}{{\ttfamily 2512.10709}}].

\bibitem{Denner:2005fg}
A.~Denner, S.~Dittmaier, M.~Roth and L.H.~Wieders, \emph{{Electroweak
  corrections to charged-current e+ e- ---{\ensuremath{>}} 4 fermion processes:
  Technical details and further results}},
  \href{https://doi.org/10.1016/j.nuclphysb.2011.09.001}{\emph{Nucl. Phys. B}
  {\bfseries 724} (2005) 247}
  [\href{https://arxiv.org/abs/hep-ph/0505042}{{\ttfamily hep-ph/0505042}}].

\bibitem{Bredenstein:2006rh}
A.~Bredenstein, A.~Denner, S.~Dittmaier and M.M.~Weber, \emph{{Precise
  predictions for the Higgs-boson decay H ---{\ensuremath{>}} WW/ZZ
  ---{\ensuremath{>}} 4 leptons}},
  \href{https://doi.org/10.1103/PhysRevD.74.013004}{\emph{Phys. Rev. D}
  {\bfseries 74} (2006) 013004}
  [\href{https://arxiv.org/abs/hep-ph/0604011}{{\ttfamily hep-ph/0604011}}].

\bibitem{Denner:2016kdg}
A.~Denner, S.~Dittmaier and L.~Hofer, \emph{{Collier: a fortran-based Complex
  One-Loop LIbrary in Extended Regularizations}},
  \href{https://doi.org/10.1016/j.cpc.2016.10.013}{\emph{Comput. Phys. Commun.}
  {\bfseries 212} (2017) 220}
  [\href{https://arxiv.org/abs/1604.06792}{{\ttfamily 1604.06792}}].

\bibitem{Ignatov:2008bfz}
F.V.~Ignatov, \emph{{Measurement of the pion form factor in the energy range
  1.04--1.38 GeV with the CMD-2 detector}}, Ph.D. thesis, Novosibirsk State U.,
  2008.

\bibitem{Ignatov:hvp}
F.~Ignatov, ``{Vacuum polarization}.''
  \url{http://cmd.inp.nsk.su/~ignatov/vpl/}, 2022.

\bibitem{CarloniCalame:2015obs}
C.M.~Carloni~Calame, M.~Passera, L.~Trentadue and G.~Venanzoni, \emph{{A new
  approach to evaluate the leading hadronic corrections to the muon $g$-2}},
  \href{https://doi.org/10.1016/j.physletb.2015.05.020}{\emph{Phys. Lett. B}
  {\bfseries 746} (2015) 325}
  [\href{https://arxiv.org/abs/1504.02228}{{\ttfamily 1504.02228}}].

\bibitem{MUonE:2016hru}
{\scshape MUonE} collaboration, \emph{{Measuring the leading hadronic
  contribution to the muon g-2 via $\mu e$ scattering}},
  \href{https://doi.org/10.1140/epjc/s10052-017-4633-z}{\emph{Eur. Phys. J. C}
  {\bfseries 77} (2017) 139}
  [\href{https://arxiv.org/abs/1609.08987}{{\ttfamily 1609.08987}}].

\bibitem{Budassi:2022kqs}
E.~Budassi, C.M.~Carloni~Calame, C.L.~Del~Pio and F.~Piccinini, \emph{{Single
  {\ensuremath{\pi}}0 production in {\ensuremath{\mu}}e scattering at MUonE}},
  \href{https://doi.org/10.1016/j.physletb.2022.137138}{\emph{Phys. Lett. B}
  {\bfseries 829} (2022) 137138}
  [\href{https://arxiv.org/abs/2203.01639}{{\ttfamily 2203.01639}}].

\bibitem{KLOE-2:2016zfv}
{\scshape KLOE-2} collaboration, \emph{{Precision measurement of the
  $\eta\to\pi^+\pi^-\pi^0$ Dalitz plot distribution with the KLOE detector}},
  \href{https://doi.org/10.1007/JHEP05(2016)019}{\emph{JHEP} {\bfseries 05}
  (2016) 019} [\href{https://arxiv.org/abs/1601.06985}{{\ttfamily
  1601.06985}}].

\bibitem{Kroll:1955zu}
N.M.~Kroll and W.~Wada, \emph{{Internal pair production associated with the
  emission of high-energy gamma rays}},
  \href{https://doi.org/10.1103/PhysRev.98.1355}{\emph{Phys. Rev.} {\bfseries
  98} (1955) 1355}.

\bibitem{Adlarson:2016hpp}
P.~Adlarson et~al., \emph{{Measurement of the $\omega \to \pi^0 e^+e^-$ and
  $\eta \to e^+e^- \gamma$ Dalitz decays with the A2 setup at MAMI}},
  \href{https://doi.org/10.1103/PhysRevC.95.035208}{\emph{Phys. Rev. C}
  {\bfseries 95} (2017) 035208}
  [\href{https://arxiv.org/abs/1609.04503}{{\ttfamily 1609.04503}}].

\bibitem{NA60:2016nad}
{\scshape NA60} collaboration, \emph{{Precision study of the
  $\eta\to\mu^+\mu^-\gamma$ and $\omega\to\mu^+\mu^-\pi^0$ electromagnetic
  transition form-factors and of the $\rho\to\mu^+\mu^-$ line shape in NA60}},
  \href{https://doi.org/10.1016/j.physletb.2016.04.013}{\emph{Phys. Lett. B}
  {\bfseries 757} (2016) 437}
  [\href{https://arxiv.org/abs/1608.07898}{{\ttfamily 1608.07898}}].

\bibitem{Stollenwerk:2011zz}
F.~Stollenwerk, C.~Hanhart, A.~Kupsc, U.G.~Meissner and A.~Wirzba,
  \emph{{Model-independent approach to eta -{\ensuremath{>}} pi+ pi- gamma and
  eta' -{\ensuremath{>}} pi+ pi- gamma}},
  \href{https://doi.org/10.1016/j.physletb.2011.12.008}{\emph{Phys. Lett. B}
  {\bfseries 707} (2012) 184}
  [\href{https://arxiv.org/abs/1108.2419}{{\ttfamily 1108.2419}}].

\bibitem{KLOE:2012rfx}
{\scshape KLOE} collaboration, \emph{{Measurement of $\Gamma(\eta \to
  \pi^+\pi^-\gamma)/\Gamma(\eta \to \pi^+\pi^-\pi^0)$ with the KLOE Detector}},
  \href{https://doi.org/10.1016/j.physletb.2012.11.032}{\emph{Phys. Lett. B}
  {\bfseries 718} (2013) 910}
  [\href{https://arxiv.org/abs/1209.4611}{{\ttfamily 1209.4611}}].

\bibitem{Bierlich:2024vqo}
C.~Bierlich, A.~Buckley, J.M.~Butterworth, C.~Gutschow, L.~Lonnblad, T.~Procter
  et~al., \emph{{Robust independent validation of experiment and theory: Rivet
  version 4 release note}},
  \href{https://doi.org/10.21468/SciPostPhysCodeb.36}{\emph{SciPost Phys.
  Codeb.} {\bfseries 36} (2024) 1}
  [\href{https://arxiv.org/abs/2404.15984}{{\ttfamily 2404.15984}}].

\bibitem{A2:2016sjm}
{\scshape A2} collaboration, \emph{{Measurement of the $\pi^{0}\to
  e^{+}e^{-}\gamma$ Dalitz decay at the Mainz Microtron}},
  \href{https://doi.org/10.1103/PhysRevC.95.025202}{\emph{Phys. Rev. C}
  {\bfseries 95} (2017) 025202}
  [\href{https://arxiv.org/abs/1611.04739}{{\ttfamily 1611.04739}}].

\bibitem{Belle:2016uaq}
{\scshape Belle} collaboration, \emph{{Search for a dark vector gauge boson
  decaying to $\pi^+ \pi^-$ using $\eta \rightarrow \pi^+\pi^- \gamma$
  decays}}, \href{https://doi.org/10.1103/PhysRevD.94.092006}{\emph{Phys. Rev.
  D} {\bfseries 94} (2016) 092006}
  [\href{https://arxiv.org/abs/1609.05599}{{\ttfamily 1609.05599}}].

\bibitem{BESIII:2023edk}
{\scshape BESIII} collaboration, \emph{{Precision measurement of the matrix
  elements for
  {\ensuremath{\eta}}{\textrightarrow}{\ensuremath{\pi}}+{\ensuremath{\pi}}-{\ensuremath{\pi}}0
  and
  {\ensuremath{\eta}}{\textrightarrow}{\ensuremath{\pi}}0{\ensuremath{\pi}}0{\ensuremath{\pi}}0
  decays}}, \href{https://doi.org/10.1103/PhysRevD.107.092007}{\emph{Phys. Rev.
  D} {\bfseries 107} (2023) 092007}
  [\href{https://arxiv.org/abs/2302.08282}{{\ttfamily 2302.08282}}].

\bibitem{Hahn:1998yk}
T.~Hahn and M.~Perez-Victoria, \emph{{Automatized one loop calculations in
  four-dimensions and D-dimensions}},
  \href{https://doi.org/10.1016/S0010-4655(98)00173-8}{\emph{Comput. Phys.
  Commun.} {\bfseries 118} (1999) 153}
  [\href{https://arxiv.org/abs/hep-ph/9807565}{{\ttfamily hep-ph/9807565}}].

\bibitem{tHooft:1972tcz}
G.~'t~Hooft and M.J.G.~Veltman, \emph{{Regularization and Renormalization of
  Gauge Fields}},
  \href{https://doi.org/10.1016/0550-3213(72)90279-9}{\emph{Nucl. Phys. B}
  {\bfseries 44} (1972) 189}.

\bibitem{Akhmetshin:1995vz}
R.R.~Akhmetshin et~al., \emph{{Measurement of $\phi$ meson parameters with
  CMD-2 detector at VEPP-2M collider}},
  \href{https://doi.org/10.1016/0370-2693(95)01394-6}{\emph{Phys. Lett. B}
  {\bfseries 364} (1995) 199}.

\bibitem{Achasov:2000am}
M.N.~Achasov et~al., \emph{{Measurements of the parameters of the $\phi(1020)$
  resonance through studies of the processes $e^+e^-\to K^+K^-$, $K_SK_L$, and
  $\pi^+\pi^-\pi^0$}},
  \href{https://doi.org/10.1103/PhysRevD.63.072002}{\emph{Phys. Rev. D}
  {\bfseries 63} (2001) 072002}
  [\href{https://arxiv.org/abs/hep-ex/0009036}{{\ttfamily hep-ex/0009036}}].

\bibitem{CMD-2:2008fsu}
{\scshape CMD-2} collaboration, \emph{{Measurement of $e^+e^- \to \phi \to
  K^+K^-$ cross section with the CMD-2 detector at VEPP-2M Collider}},
  \href{https://doi.org/10.1016/j.physletb.2008.09.053}{\emph{Phys. Lett. B}
  {\bfseries 669} (2008) 217}
  [\href{https://arxiv.org/abs/0804.0178}{{\ttfamily 0804.0178}}].

\bibitem{BaBar:2013jqz}
{\scshape BaBar} collaboration, \emph{{Precision measurement of the $e^+e^- \to
  K^+K^-(\gamma)$ cross section with the initial-state radiation method at
  BABAR}}, \href{https://doi.org/10.1103/PhysRevD.88.032013}{\emph{Phys. Rev.
  D} {\bfseries 88} (2013) 032013}
  [\href{https://arxiv.org/abs/1306.3600}{{\ttfamily 1306.3600}}].

\bibitem{BaBar:2015lgl}
{\scshape BaBar} collaboration, \emph{{Study of the $e^+e^-\to K^+K^-$ reaction
  in the energy range from 2.6 to 8.0 GeV}},
  \href{https://doi.org/10.1103/PhysRevD.92.072008}{\emph{Phys. Rev. D}
  {\bfseries 92} (2015) 072008}
  [\href{https://arxiv.org/abs/1507.04638}{{\ttfamily 1507.04638}}].

\bibitem{Achasov:2016lbc}
M.N.~Achasov et~al., \emph{{Measurement of the $\mathbf{e^+e^-\to K^+K^-}$
  cross section in the energy range $\mathbf{\sqrt{s}=1.05-2.0}$ GeV}},
  \href{https://doi.org/10.1103/PhysRevD.94.112006}{\emph{Phys. Rev. D}
  {\bfseries 94} (2016) 112006}
  [\href{https://arxiv.org/abs/1608.08757}{{\ttfamily 1608.08757}}].

\bibitem{BESIII:2018ldc}
{\scshape BESIII} collaboration, \emph{{Measurement of $e^{+} e^{-} \rightarrow
  K^{+} K^{-}$ cross section at $\sqrt{s} = 2.00 - 3.08$ GeV}},
  \href{https://doi.org/10.1103/PhysRevD.99.032001}{\emph{Phys. Rev. D}
  {\bfseries 99} (2019) 032001}
  [\href{https://arxiv.org/abs/1811.08742}{{\ttfamily 1811.08742}}].

\bibitem{Akhmetshin:1999ym}
{\scshape CMD-2} collaboration, \emph{{Measurement of $\phi$ meson parameters
  in K$^0_L$ K$^0_S$ decay mode with CMD-2}},
  \href{https://doi.org/10.1016/S0370-2693(99)00973-9,
  10.1016/S0370-2693(01)00511-1}{\emph{Phys. Lett.} {\bfseries B466} (1999)
  385} [\href{https://arxiv.org/abs/hep-ex/9906032}{{\ttfamily
  hep-ex/9906032}}].

\bibitem{CMD-2:2003gqi}
{\scshape CMD-2} collaboration, \emph{{Reanalysis of hadronic cross-section
  measurements at CMD-2}},
  \href{https://doi.org/10.1016/j.physletb.2003.10.108}{\emph{Phys. Lett. B}
  {\bfseries 578} (2004) 285}
  [\href{https://arxiv.org/abs/hep-ex/0308008}{{\ttfamily hep-ex/0308008}}].

\bibitem{Akhmetshin:2002vj}
R.R.~Akhmetshin et~al., \emph{{Study of the process e+ e- $\to$ K0(L) K0(S) in
  the CM energy range 1.05-GeV to 1.38-GeV with CMD-2}},
  \href{https://doi.org/10.1016/S0370-2693(02)02985-4}{\emph{Phys. Lett.}
  {\bfseries B551} (2003) 27}
  [\href{https://arxiv.org/abs/hep-ex/0211004}{{\ttfamily hep-ex/0211004}}].

\bibitem{Achasov:2006bv}
M.N.~Achasov et~al., \emph{{Experimental study of the reaction e+ d- $\to$
  K(S)K(L) in the energy range s**(1/2) = 1.04-GeV divided by 1.38-GeV}},
  \href{https://doi.org/10.1134/S1063776106110070}{\emph{J. Exp. Theor. Phys.}
  {\bfseries 103} (2006) 720}
  [\href{https://arxiv.org/abs/hep-ex/0606057}{{\ttfamily hep-ex/0606057}}].

\bibitem{Lees:2014xsh}
{\scshape BaBar} collaboration, \emph{{Cross sections for the reactions $e^+
  e^-\to K_S^0 K_L^0$, $K_S^0 K_L^0 \pi^+\pi^-$, $K_S^0 K_S^0 \pi^+\pi^-$, and
  $K_S^0 K_S^0 K^+K^-$ from events with initial-state radiation}},
  \href{https://doi.org/10.1103/PhysRevD.89.092002}{\emph{Phys. Rev.}
  {\bfseries D89} (2014) 092002}
  [\href{https://arxiv.org/abs/1403.7593}{{\ttfamily 1403.7593}}].

\bibitem{BABAR:2019oes}
{\scshape BaBar} collaboration, \emph{{Resonances in $e^+e^-$ annihilation near
  2.2~GeV}}, \href{https://doi.org/10.1103/PhysRevD.101.012011}{\emph{Phys.
  Rev.} {\bfseries D101} (2020) 012011}
  [\href{https://arxiv.org/abs/1912.04512}{{\ttfamily 1912.04512}}].

\bibitem{BESIII:2021yam}
{\scshape BESIII} collaboration, \emph{{Cross section measurement of
  $e^{+}e^{-} \to K_{S}^{0}K_{L}^{0}$ at $\sqrt{s}=2.00-3.08~{GeV}$}},
  \href{https://doi.org/10.1103/PhysRevD.104.092014}{\emph{Phys. Rev. D}
  {\bfseries 104} (2021) 092014}
  [\href{https://arxiv.org/abs/2105.13597}{{\ttfamily 2105.13597}}].

\bibitem{SND:2024kbi}
{\scshape SND} collaboration, \emph{{Measurement of the $e^+e^-\to K_SK_L$
  cross section near the $\phi(1020)$ resonance with the SND detector}},
  \href{https://arxiv.org/abs/2407.15140}{{\ttfamily 2407.15140}}.

\bibitem{Achasov:2007kg}
M.N.~Achasov et~al., \emph{{Measurement of the e+e- -{\ensuremath{>}} K+K-
  process cross-section in the energy range s**(1/2) = 1.04 - 1.38 GeV with the
  SND detector in the experiment at VEPP-2M e+e- collider}},
  \href{https://doi.org/10.1103/PhysRevD.76.072012}{\emph{Phys. Rev. D}
  {\bfseries 76} (2007) 072012}
  [\href{https://arxiv.org/abs/0707.2279}{{\ttfamily 0707.2279}}].

\bibitem{Schwinger:1989ix}
J.S.~Schwinger, \emph{{Particles, Sources, and Fields. Vol. 3}},
  Addison-Wesley, Redwood City (1989).

\bibitem{Hoefer:2001mx}
A.~Hoefer, J.~Gluza and F.~Jegerlehner, \emph{{Pion pair production with higher
  order radiative corrections in low energy e+ e- collisions}},
  \href{https://doi.org/10.1007/s100520200916}{\emph{Eur. Phys. J. C}
  {\bfseries 24} (2002) 51}
  [\href{https://arxiv.org/abs/hep-ph/0107154}{{\ttfamily hep-ph/0107154}}].

\bibitem{Achasov:2003ir}
M.N.~Achasov et~al., \emph{{Study of the process $e^+e^-\to\pi^+\pi^-\pi^0$ in
  the energy region $\sqrt s$ below 0.98-GeV}},
  \href{https://doi.org/10.1103/PhysRevD.68.052006}{\emph{Phys. Rev. D}
  {\bfseries 68} (2003) 052006}
  [\href{https://arxiv.org/abs/hep-ex/0305049}{{\ttfamily hep-ex/0305049}}].

\bibitem{Achasov:2002ud}
M.N.~Achasov et~al., \emph{{Study of the process e+ e- $\to$ pi+ pi- pi0 in the
  energy region s**(1/2) from 0.98-GeV to 1.38-GeV}},
  \href{https://doi.org/10.1103/PhysRevD.66.032001}{\emph{Phys. Rev.}
  {\bfseries D66} (2002) 032001}
  [\href{https://arxiv.org/abs/hep-ex/0201040}{{\ttfamily hep-ex/0201040}}].

\bibitem{DAGOSTINI1994306}
G.~D'Agostini, \emph{On the use of the covariance matrix to fit correlated
  data},
  \href{https://doi.org/https://doi.org/10.1016/0168-9002(94)90719-6}{\emph{Nuclear
  Instruments and Methods in Physics Research Section A: Accelerators,
  Spectrometers, Detectors and Associated Equipment} {\bfseries 346} (1994)
  306}.

\bibitem{Ball:2009qv}
{\scshape NNPDF} collaboration, \emph{{Fitting Parton Distribution Data with
  Multiplicative Normalization Uncertainties}},
  \href{https://doi.org/10.1007/JHEP05(2010)075}{\emph{JHEP} {\bfseries 05}
  (2010) 075} [\href{https://arxiv.org/abs/0912.2276}{{\ttfamily 0912.2276}}].

\bibitem{Akhmetshin:1998df}
{\scshape CMD-2} collaboration, \emph{{$a_1(1260)\pi$ dominance in the process
  $e^+e^-\to4\pi$ at energies 1.05-GeV - 1.38-GeV}},
  \href{https://doi.org/10.1016/S0370-2693(99)01080-1}{\emph{Phys. Lett. B}
  {\bfseries 466} (1999) 392}
  [\href{https://arxiv.org/abs/hep-ex/9904024}{{\ttfamily hep-ex/9904024}}].

\bibitem{Akhmetshin:1999ty}
{\scshape CMD-2} collaboration, \emph{{Cross-section of the reaction
  $e^+e^-\to\pi^+\pi^-\pi^+\pi^-$ below 1-GeV at CMD-2}},
  \href{https://doi.org/10.1016/S0370-2693(00)00043-5}{\emph{Phys. Lett. B}
  {\bfseries 475} (2000) 190}
  [\href{https://arxiv.org/abs/hep-ex/9912020}{{\ttfamily hep-ex/9912020}}].

\bibitem{Akhmetshin:2000it}
{\scshape CMD-2} collaboration, \emph{{Observation of the
  $\phi\to\pi^+\pi^-\pi^+\pi^-$ decay}},
  \href{https://doi.org/10.1016/S0370-2693(00)01001-7}{\emph{Phys. Lett. B}
  {\bfseries 491} (2000) 81}
  [\href{https://arxiv.org/abs/hep-ex/0008019}{{\ttfamily hep-ex/0008019}}].

\bibitem{Achasov:2001gp}
{\scshape SND} collaboration, \emph{{$e^+e^-\to4\pi$ processes investigation in
  the energy range 0.98-GeV to 1.38-GeV with SND detector}},  Tech. Rep.
  BUDKER-INP-2001-34, Budker Institute of Nuclear Physics, Novosibirsk (2001).

\bibitem{Dolinsky:1991vq}
S.I.~Dolinsky et~al., \emph{{Summary of experiments with the neutral detector
  at the e+ e- storage ring VEPP-2M}},
  \href{https://doi.org/10.1016/0370-1573(91)90127-8}{\emph{Phys. Rept.}
  {\bfseries 202} (1991) 99}.

\bibitem{BaBar:2007qju}
{\scshape BaBar} collaboration, \emph{{The e+ e- ---{\ensuremath{>}} 2(pi+ pi-)
  pi0, 2(pi+ pi-) eta, K+ K- pi+ pi- pi0 and K+ K- pi+ pi- eta Cross Sections
  Measured with Initial-State Radiation}},
  \href{https://doi.org/10.1103/PhysRevD.76.092005}{\emph{Phys. Rev. D}
  {\bfseries 76} (2007) 092005}
  [\href{https://arxiv.org/abs/0708.2461}{{\ttfamily 0708.2461}}].

\bibitem{BaBar:2018erh}
{\scshape BaBar} collaboration, \emph{{Study of the process $e^+e^- \to
  \pi^+\pi^-\eta $ using initial state radiation}},
  \href{https://doi.org/10.1103/PhysRevD.97.052007}{\emph{Phys. Rev. D}
  {\bfseries 97} (2018) 052007}
  [\href{https://arxiv.org/abs/1801.02960}{{\ttfamily 1801.02960}}].

\bibitem{Achasov:2017kqm}
M.N.~Achasov et~al., \emph{{Measurement of the $e^+e^- \to \eta\pi^+\pi^-$
  cross section with the SND detector at the VEPP-2000 collider}},
  \href{https://doi.org/10.1103/PhysRevD.97.012008}{\emph{Phys. Rev. D}
  {\bfseries 97} (2018) 012008}
  [\href{https://arxiv.org/abs/1711.08862}{{\ttfamily 1711.08862}}].

\bibitem{Gribanov:2019qgw}
S.S.~Gribanov et~al., \emph{{Measurement of the
  $e^{+}e^{-}\rightarrow\eta\pi^{+}\pi^{-}$ cross section with the CMD-3
  detector at the VEPP-2000 collider}},
  \href{https://doi.org/10.1007/JHEP01(2020)112}{\emph{JHEP} {\bfseries 01}
  (2020) 112} [\href{https://arxiv.org/abs/1907.08002}{{\ttfamily
  1907.08002}}].

\bibitem{SND:2014rfi}
{\scshape SND} collaboration, \emph{{Measurement of the $e^+e^- \to
  \eta\pi^+\pi^-$ cross section in the center-of-mass energy range 1.22-2.00
  GeV with the SND detector at the VEPP-2000 collider}},
  \href{https://doi.org/10.1103/PhysRevD.91.052013}{\emph{Phys. Rev. D}
  {\bfseries 91} (2015) 052013}
  [\href{https://arxiv.org/abs/1412.1971}{{\ttfamily 1412.1971}}].

\bibitem{DM2:1988uai}
{\scshape DM2} collaboration, \emph{{Measurement of the Reaction $e^+ e^- \to
  \eta \pi^+ \pi^-$ in the Center-of-mass Energy Interval 1350-{MeV} to
  2400-{MeV}}}, \href{https://doi.org/10.1016/0370-2693(88)91250-6}{\emph{Phys.
  Lett. B} {\bfseries 212} (1988) 133}.

\bibitem{CMD-3:2013nph}
{\scshape CMD-3} collaboration, \emph{{Study of the process $e^+e^-\to
  3(\pi^+\pi^-)$ in the c.m.energy range 1.5--2.0 {GeV} with the {CMD-3}
  detector}}, \href{https://doi.org/10.1016/j.physletb.2013.04.065}{\emph{Phys.
  Lett. B} {\bfseries 723} (2013) 82}
  [\href{https://arxiv.org/abs/1302.0053}{{\ttfamily 1302.0053}}].

\bibitem{BESIII:2016fbr}
{\scshape BESIII} collaboration, \emph{{Observation of an anomalous line shape
  of the $\eta^{\prime}\pi^{+}\pi^{-}$ mass spectrum near the $p\bar{p}$ mass
  threshold in $J/\psi\rightarrow\gamma\eta^{\prime}\pi^{+}\pi^{-}$}},
  \href{https://doi.org/10.1103/PhysRevLett.117.042002}{\emph{Phys. Rev. Lett.}
  {\bfseries 117} (2016) 042002}
  [\href{https://arxiv.org/abs/1603.09653}{{\ttfamily 1603.09653}}].

\bibitem{Haidenbauer:2015yka}
J.~Haidenbauer, C.~Hanhart, X.-W.~Kang and U.-G.~Mei{\ss}ner, \emph{{Origin of
  the structures observed in $e^+e^-$ annihilation into multipion states around
  the $\bar pp$ threshold}},
  \href{https://doi.org/10.1103/PhysRevD.92.054032}{\emph{Phys. Rev. D}
  {\bfseries 92} (2015) 054032}
  [\href{https://arxiv.org/abs/1506.08120}{{\ttfamily 1506.08120}}].

\bibitem{Achasov:2000zd}
M.N.~Achasov et~al., \emph{{Experimental study of the processes e+ e- $\to$ phi
  $\to$ eta gamma, pi0 gamma at VEPP-2M}},
  \href{https://doi.org/10.1007/s100529900222}{\emph{Eur. Phys. J.} {\bfseries
  C12} (2000) 25}.

\bibitem{Achasov:2018ujw}
M.N.~Achasov et~al., \emph{{Measurement of the $e^+e^- \to \pi^0\gamma$ cross
  section in the energy range 1.075--2 GeV at SND}},
  \href{https://arxiv.org/abs/1809.07631}{{\ttfamily 1809.07631}}.

\bibitem{Akhmetshin:2004gw}
{\scshape CMD-2} collaboration, \emph{{Study of the processes e+ e- $\to$ eta
  gamma, pi0 gamma $\to$ 3 gamma in the c.m. energy range 600-MeV to 1380-MeV
  at CMD-2}}, \href{https://doi.org/10.1016/j.physletb.2004.11.020}{\emph{Phys.
  Lett.} {\bfseries B605} (2005) 26}
  [\href{https://arxiv.org/abs/hep-ex/0409030}{{\ttfamily hep-ex/0409030}}].

\bibitem{Akhmetshin:1999zv}
{\scshape CMD-2} collaboration, \emph{{Study of the radiative decay phi $\to$
  eta gamma with CMD-2 detector}},
  \href{https://doi.org/10.1016/S0370-2693(99)00748-0}{\emph{Phys. Lett.}
  {\bfseries B460} (1999) 242}
  [\href{https://arxiv.org/abs/hep-ex/9907003}{{\ttfamily hep-ex/9907003}}].

\bibitem{Achasov:2006dv}
M.N.~Achasov et~al., \emph{{Study of the e+ e- $\to$ eta gamma process with SND
  detector at the VEPP-2M e+ e- collider}},
  \href{https://doi.org/10.1103/PhysRevD.74.014016}{\emph{Phys. Rev.}
  {\bfseries D74} (2006) 014016}
  [\href{https://arxiv.org/abs/hep-ex/0605109}{{\ttfamily hep-ex/0605109}}].

\bibitem{Akhmetshin:2001hm}
{\scshape CMD-2} collaboration, \emph{{Study of the process e+ e- $\to$ eta
  gamma in center-of-mass energy range 600-MeV to 1380-MeV at CMD-2}},
  \href{https://doi.org/10.1016/S0370-2693(01)00567-6}{\emph{Phys. Lett.}
  {\bfseries B509} (2001) 217}
  [\href{https://arxiv.org/abs/hep-ex/0103043}{{\ttfamily hep-ex/0103043}}].

\bibitem{SND:2023sur}
{\scshape SND} collaboration, \emph{{Study of the process
  $e^+e^-\to\eta\gamma\to 7\gamma$ in the energy range $\sqrt{s}$ = 1.07 -- 2
  GeV}},  \href{https://arxiv.org/abs/2306.12734}{{\ttfamily 2306.12734}}.

\bibitem{SND:2025jrb}
{\scshape SND} collaboration, \emph{{Measurement of the
  e+e-{\textrightarrow}{\ensuremath{\eta}}{\ensuremath{\gamma}} cross section
  near the {\ensuremath{\phi}}(1020) resonance with the SND detector}},
  \href{https://doi.org/10.1103/r45q-js3w}{\emph{Phys. Rev. D} {\bfseries 113}
  (2026) 052003} [\href{https://arxiv.org/abs/2510.09019}{{\ttfamily
  2510.09019}}].

\bibitem{Achasov:2013eli}
M.N.~Achasov et~al., \emph{{Study of the process $e^+e^-\to\eta\gamma$ in the
  center-of-mass energy range 1.07--2.00 GeV}},
  \href{https://doi.org/10.1103/PhysRevD.90.032002}{\emph{Phys. Rev.}
  {\bfseries D90} (2014) 032002}
  [\href{https://arxiv.org/abs/1312.7078}{{\ttfamily 1312.7078}}].

\end{thebibliography}\endgroup

\end{document}